\documentclass[11pt, a4paper]{article} 
\usepackage{float}
\usepackage{jheppub}

\usepackage[T1]{fontenc}
\usepackage{lmodern}

\usepackage{
  amsmath,
  amssymb,
  amsfonts,
  amsbsy,
  amsthm,
  mathtools,
  mathrsfs
}

\usepackage{graphicx}
\usepackage{graphbox}
\usepackage{wrapfig}

\usepackage{tikz}
\usetikzlibrary{
  arrows.meta,
  decorations.markings
}

\usepackage{dynkin-diagrams}

\usepackage{enumitem}

\usepackage{framed}
\usepackage{mdframed}
\usepackage{tcolorbox}

\newtheoremstyle{mathsfplain}
  {\topsep}                       
  {\topsep}                       
  {\itshape}                      
  {}                              
  {\normalfont}                   
  {.}                             
  {5pt plus1pt minus1pt}           
  {%
    \thmname{\ensuremath{\mathsf{#1}}}%
    \thmnumber{ \ensuremath{\mathsf{#2}}}%
    \thmnote{ {\normalfont(#3)}}%
  }

\theoremstyle{mathsfplain}

\newcommand{\relu}[1]{%
  \big\lceil\!\big|\, {#1} \,\big|\!\big\rceil
}

\usepackage{orcidlink}

\makeatletter
\gdef\@OrigHeightRecip{0.005}
\makeatother

\title{Complete prepotential via tropical curve}
\author[a]{Jiarun Li, \orcidlink{0009-0000-5053-0227}}
\author[a]{Futoshi Yagi, \orcidlink{0000-0002-6217-5151}}

\affiliation[a]{School of Science, Huzhou Normal University,\\
No. 759, East 2nd Road, Huzhou, Zhejiang 313000, China}

\emailAdd{2025071328@stu.huznu.edu.cn}
\emailAdd{60714@huznu.edu.cn}

\abstract{We provide a systematic method to obtain complete prepotentials from the 5d decompactification limit of Seiberg--Witten curves, which is identified as the tropical limit of the defining polynomial. We also discuss how to obtain physical Coulomb moduli, on which the complete prepotential is defined.
With this method, we can compute the area of the compact face of the associated 5-brane web diagram in a unified manner that covers all the parameter regions instead of considering different phases related by a flop transition one by one. We apply this construction to the 5-brane web diagram of five-dimensional $\mathcal{N}=1$ SU($N$) gauge theory with $2N$ fundamental hypermultiplets with vanishing Chern--Simons level. The resulting complete prepotential reproduces the known proposal for this theory. 
By decoupling fundamental hypermultiplets, we further obtain explicit expressions for the complete prepotentials of SU($N$) gauge theories with fewer flavors and, for $N\geq3$, various Chern--Simons levels.}

\begin{document}
\maketitle

\section{Introduction}
\label{sec:introduction}

Five-dimensional $\mathcal{N}=1$ supersymmetric gauge theories provide a rich setting for exploring the non-perturbative dynamics of quantum field theories. Although their gauge couplings have negative mass dimension, many of these theories have ultraviolet (UV) fixed points, where interacting superconformal field theories (SCFTs) are realized \cite{Seiberg:1996bd, Intriligator:1997pq}. These fixed points can exhibit enhanced global symmetries that are not manifest in the perturbative gauge theory description, with instanton sectors playing an essential role \cite{Kim:2012gu, Tachikawa:2015mha, Yonekura:2015ksa}. Moreover, distinct gauge theories can arise as different deformations of the same UV fixed point. Understanding these phenomena has motivated extensive investigations using both field-theoretic methods and string-theoretic constructions \cite{DeWolfe:1999hj, Bergman:2013aca, Zafrir:2014ywa, Mitev:2014jza, Gaiotto:2015una, Closset:2018bjz, Bhardwaj:2019ngx}.

A useful quantity in this context is the prepotential, which determines the low-energy effective action on the Coulomb branch. Its first derivatives with respect to the Coulomb branch parameters give monopole string tensions, while its second derivatives determine the effective gauge couplings and the Coulomb branch metric. The foundational works \cite{Seiberg:1996bd, Intriligator:1997pq} established an explicit expression in terms of the classical couplings and one-loop contributions from vector and hypermultiplets, which is determined from the gauge groups, the CS levels (if any), and the hypermultiplet content. This perturbative prepotential, which we call the Intriligator--Morrison--Seiberg (IMS) prepotential, is one-loop exact and piecewise cubic. This expression is valid in the parameter regime in which the original gauge theory description is available. 

However, if we hope to study different gauge theories arising from the same UV fixed point, we need to enlarge the domain of the parameter regime. String theory provides geometric descriptions in which all the different phases that can be obtained by the deformation of the UV fixed point can be studied within a common framework. A large class of five-dimensional theories can be engineered by webs of $(p,q)$ 5-branes in Type IIB string theory \cite{Aharony:1997ju, Aharony:1997bh}. In this description, Coulomb branch deformations change the sizes of compact faces, while masses and gauge couplings are encoded in the asymptotic configuration. Monopole strings are realized by D3-branes stretched over compact faces, so their tensions are given by the corresponding areas \cite{Aharony:1997bh}. The web therefore provides a geometric means of reconstructing the prepotential by integrating these tensions with respect to the Coulomb branch parameters. 

The web construction also provides a geometric explanation for dualities between different gauge theory descriptions. Type IIB S-duality exchanges D5- and NS5-branes and can lead to a different gauge theory realization of the same underlying five-dimensional fixed point \cite{Aharony:1997bh, Bao:2011rc, Bergman:2013aca, Bergman:2014kza}. In geometric engineering, this operation is realized as an exchange of base and fiber, whose role in relating distinct gauge theories was already recognized in \cite{Katz:1997eq}. A representative example is the duality between SU$(N)^{M-1}$ and SU$(M)^{N-1}$ linear quivers with appropriate fundamental matter, for which explicit parameter maps were obtained by comparing Seiberg--Witten curves and Nekrasov partition functions \cite{Bao:2011rc}. Fiber-base duality also relates the global symmetries visible in different gauge theory descriptions and helps uncover the enhanced symmetry of the UV fixed point \cite{Mitev:2014jza}. 

For theories admitting a toric Calabi--Yau realization, the web description is related to M-theory geometric engineering through the correspondence between 5-brane configurations and toric geometry \cite{Leung:1997tw}. In the M-theory description, the prepotential is determined by triple-intersection numbers, while monopole string tensions are volumes of compact divisors. These relations, together with the identification of geometric and gauge theory parameters, were studied extensively in \cite{Closset:2018bjz}. They provide detailed comparisons between geometric quantities and gauge theory prepotentials in the chambers admitting gauge theory descriptions. This correspondence supplies an important foundation for extracting prepotentials from web geometry and motivates extending such calculations systematically across the different physical phases.

An essential aspect of this extension is the identification of the physical domain of the Coulomb branch. The full Weyl chamber of a gauge theory does not necessarily parameterize physically admissible vacua of its UV completion. The importance of restricting to a physical Coulomb branch was emphasized in \cite{Jefferson:2017ahm}, where positivity of BPS particle masses, monopole string tensions, and the Coulomb branch metric plays a central role. Its boundaries can involve non-perturbative states becoming massless or strings becoming tensionless. Thus, a description of the deformed UV theory requires both the prepotential and an appropriate specification of its physical domain.

The complete prepotential was introduced in \cite{Hayashi:2019jvx} to extend the IMS description across the parameter regions of a deformed SCFT. An important ingredient is the use of Coulomb branch parameters invariant under the enhanced UV symmetry, whose utility was demonstrated in the study of fiber-base duality and Nekrasov partition functions \cite{Mitev:2014jza}. Expressed in these variables, the complete prepotential makes the enhanced symmetry manifest and reproduces the IMS prepotentials of different gauge theory realizations in their respective regimes. Here, completeness concerns the physical phases accessible by deformation; it does not require interpreting arbitrary values of the Coulomb branch coordinates as physical vacua. Identifying the physical Coulomb moduli is consequently an integral part of using the complete prepotential.

Explicit calculations nevertheless become increasingly involved at higher rank, where many states and transitions between chambers must be accounted for. The examples worked out in \cite{Hayashi:2019jvx} were of rank one and two. An important higher-rank extension was proposed in \cite{Mignosa:2023bbt}, including the UV fixed points of SU$(N)_0$ gauge theories with $2N$ fundamental hypermultiplets. The proposed expressions are supported by checks involving UV dualities and flavor decoupling. An independent derivation would further establish these results and provide a systematic means of obtaining complete prepotentials beyond low-rank examples.

Seiberg--Witten curves offer a natural starting point for such a derivation. Upon compactification of a five-dimensional theory on a circle, the 5-brane construction admits an M-theory description in terms of an M5-brane wrapping a holomorphic curve \cite{Kol:1997fv, Brandhuber:1997ua, Aharony:1997bh}. The relation between the curve and the web becomes particularly transparent in the decompactification limit, in which the circle radius is taken to infinity. In suitable logarithmic coordinates, the curve develops a piecewise-linear description that captures the 5-brane web. The connection between the large-radius limit and tropical geometry was studied explicitly in \cite{Maeda:2006we}. Decompactification limits of Seiberg--Witten curves have also been used to investigate web configurations and their strong-coupling phases \cite{Hayashi:2017btw}.

In this paper, we develop this geometric approach into a systematic method for deriving complete prepotentials. Starting from the Seiberg--Witten curve of a five-dimensional theory on $S^1$, we apply tropical geometry methods to its decompactification limit. The resulting piecewise-linear description allows us to calculate the areas of compact faces of the associated 5-brane web and reconstruct the prepotential by integrating the corresponding monopole string tensions. Throughout the analysis, we keep track of the physical Coulomb moduli on which the resulting expressions describe admissible vacua. As a concrete application, we derive the complete prepotential for SU$(N)_0$ gauge theory with $2N$ fundamental hypermultiplets, reproducing the expression proposed in \cite{Mignosa:2023bbt}. This provides an independent derivation of the higher-rank proposal and a framework for systematic calculations across different physical parameter regions.

This paper is organized as follows. In section~\ref{sec:tropical}, we describe a systematic procedure for determining the physical Coulomb moduli, computing the areas of compact faces, and reconstructing the complete prepotential from the tropical limit of the Seiberg--Witten curve. In section~\ref{sec:complete}, we apply this procedure to five-dimensional $\mathcal{N}=1$ SU($N$) gauge theory with $2N$ fundamental hypermultiplets and compare the resulting complete prepotential with the conjecture of \cite{Mignosa:2023bbt}. We then take flavor-decoupling limits to obtain the complete prepotentials of SU($N$) gauge theories with fewer flavors and, for $N\geq3$, various Chern--Simons levels. Section~\ref{sec:conclusion} contains our conclusions and discussion. In appendix~\ref{app:electric-periods}, we compute the electric periods of the Seiberg--Witten curve in the tropical limit to establish the relation between the Coulomb moduli and the tropical roots.

\section{Tropical curve and complete prepotential}
\label{sec:tropical}

In this section, we provide a systematic method for obtaining the complete prepotential from a tropical curve. The tropical curve is identified with the 5-brane web diagram and can be obtained from the tropical limit of the Seiberg--Witten curve. After reviewing the relation between 5-brane web and Seiberg--Witten curve in section \ref{eq:5-brane-SW}, we review the tropical curve in section \ref{eq:rev-trop}. 
In section \ref{sec:physical-coulomb-moduli}, we discuss the {\it physical Coulomb moduli} based on the tropical curve. This imposes non-trivial constraints on the Coulomb branch parameters and finally turns out to give the domain of our complete prepotential. In section \ref{eq:fac-trop}, we discuss the factorization property of the tropical polynomial under the conditions of the physical Coulomb moduli. Based on these preparations, in section \ref{eq:area-prep}, we discuss how to compute the area of the faces in the 5-brane web diagram for all the parameter regions in a unified manner, without considering different phases one by one. By integrating the areas with respect to the Coulomb moduli, we finally obtain the complete prepotential.

Throughout this section, we consider curves constructed by all lattice points of their convex Newton polygon $\Delta$, which we denote $A=\Delta\cap\mathbb Z^2$.

\subsection{Review of 5-brane web and Seiberg--Witten curve}\label{eq:5-brane-SW}

In this subsection, we provide a brief review of 5-brane web and Seiberg--Witten curve.

\subsubsection*{Introduction to 5-brane web}
For a given supersymmetric gauge theory with eight supercharges, one of the methods to realize it in string theory is to use the Hanany--Witten brane setup \cite{Hanany:1996ie}. For example, the 4d SU($N$) gauge theory is realized on the world volume of $N$ D$4$-branes suspended between two NS5-branes \cite{Witten:1997sc}. This construction is generalized to quiver gauge theories by introducing more NS5-branes. 

In particular, for the case of five-dimensional theories, the Hanany--Witten brane setup is generalized to a 5-brane web diagram \cite{Aharony:1997ju, Aharony:1997bh}, where not only NS5-branes and D5-branes but also $(p,q)$ 5-branes should be introduced. A $(p,q)$ 5-brane can be understood as a composite of $p$ D5-branes and $q$ NS5-branes. 
The configurations of 5-branes are given in Table \ref{table:5-brane-config}. 

\begin{table}[htbp]
    \centering
    \renewcommand{\arraystretch}{1.3}
    \setlength{\tabcolsep}{6pt}
    \begin{tabular}{|c|ccccc|cc|ccc|}
        \hline
        5-brane & 0 & 1 & 2 & 3 & 4 & 5 & 6 & 7 & 8 & 9 \\
        \hline
        NS5 $(0,1)$
        & $\times$ & $\times$ & $\times$ & $\times$ & $\times$
        & $\times$ & & & & \\
        D5 $(1,0)$
        & $\times$ & $\times$ & $\times$ & $\times$ & $\times$
        & & $\times$ & & & \\
        $(p,q)$
        & $\times$ & $\times$ & $\times$ & $\times$ & $\times$
        & $\theta$ & $\theta$ & & & \\
         \hline
    \end{tabular}
    \caption{Brane configuration for 5-brane web. $(p,q)$ 5-branes are tilted in the $(x_5, x_6)$ space depending on their $(p,q)$-charges, which we denote as $\theta$.}
    \label{table:5-brane-config}
\end{table}

\subsubsection*{From 5-brane web to Seiberg--Witten curve}
Once a 5-brane web diagram is given, we can construct the corresponding Seiberg--Witten curve as discussed in \cite{Kol:1997fv, Brandhuber:1997ua, Aharony:1997bh}. 
By compactifying the type IIB $x_4$ direction on a circle of radius $R_B$
and T-dualizing along the circle, we obtain the type IIA NS5--D4 brane
configuration shown in table \ref{table:M5}. 

\begin{table}[htbp]
\begin{center}
\renewcommand{\arraystretch}{1.3}
\begin{tabular}{|l|cccc|ccc|ccc|c|}
  \hline
  & $0$ & $1$ & $2$ & $3$ & $4$ & $5$ & $6$ & $7$ & $8$ & $9$ & $(11)$ \\
  \hline
  $\mathrm{NS5} \to \mathrm{M5}$
  & $\times$ & $\times$ & $\times$ & $\times$
  & $\times$ & $\times$ &          & & & &          \\
  $\mathrm{D4} \to \mathrm{M5}$
  & $\times$ & $\times$ & $\times$ & $\times$
  &          &          & $\times$ & & & & $\times$ \\
  \hline
\end{tabular}
\end{center}
\caption{Brane configuration in type IIA string theory and M-theory.}
    \label{table:M5}
\end{table}

By further uplifting to M-theory, both NS5-branes and D4-branes are uplifted to M5-branes. A $(p,q)$ 5-brane is mapped to an M5-brane that wraps $x_{11}$ direction $p$ times and $x_{4}$ direction $q$ times. These branes combine into a single M5-brane, whose configuration is identified with the Seiberg--Witten curve \cite{Witten:1997sc}. We assume that the type IIB axion vanishes. The radius of the T-dual circle is $R_A=\alpha'/R_B$, and the radius of the M-theory circle is $R_M=g_{\mathrm{IIB}}R_A$, where $g_{\mathrm{IIB}}$ is the type IIB string coupling \cite{Brandhuber:1997ua}. Their periodicities give the complex coordinates
\begin{align}
w = \exp \left(\frac{x_5+ix_{4}}{R_A} \right), 
\qquad
t = \exp \left(\frac{x_6+ix_{11}}{R_M} \right).
\end{align}
With these coordinates, the Seiberg--Witten curve is given in the following form:
\begin{align} \label{eq:method-sw-curve}
 \mathsf{F}(t,w)=\sum_{(m,n)\in A}C_{m,n}t^m w^n=0.
\end{align}
Each coefficient $C_{m,n}$ depends on the Coulomb moduli, flavor masses $m_f$, and inverse-coupling parameter $m_0$. This is one of the ways to obtain the Seiberg--Witten curve for a given 5-brane web diagram. The Seiberg--Witten 1-form is given as
\begin{align}\label{eq:SW1-form}
\lambda_{\mathrm{SW}} = \frac{1}{2 \pi i} \log w \, d\log t. 
\end{align}

\subsubsection*{From Seiberg--Witten curve to 5-brane web}
Conversely, the web can be recovered from the Seiberg--Witten curve
\cite{Aharony:1997bh,Feng:2005gw,Maeda:2006we,Arias-Tamargo:2024fjt}.
For the curve \eqref{eq:method-sw-curve}, its amoeba is the image under
the logarithmic projection \cite{GKZ}
\begin{align}
 (t,w)\longmapsto(\log|t|,\log|w|)
 =\left(\frac{x_6}{R_M},\frac{x_5}{R_A}\right).
\end{align}
This projection removes the phases associated with $x_{11}$ and $x_4$.

To take the five-dimensional decompactification limit, let
$\beta=2\pi R_B$ be the circumference of the original type IIB circle
and introduce the rescaled coordinates
\begin{align} \label{eq:web-log-coordinates}
 (s,v)=\frac{1}{\beta}\bigl(\log|t|,\log|w|\bigr)
      =\left(\frac{x_6}{\beta R_M},\frac{x_5}{\beta R_A}\right).
\end{align}
At fixed $\alpha'$ and $g_{\mathrm{IIB}}$, the products
$\beta R_A=2\pi\alpha'$ and $\beta R_M=2\pi g_{\mathrm{IIB}}\alpha'$
are constant. Thus taking $R_B\to\infty$ at fixed $(s,v)$ keeps the
position in the web plane fixed. 
The coefficients $C_{m,n}$ of the Seiberg--Witten curve may also
depend on $\beta$. We assume that their logarithmic growth rates
have finite limits and write
\begin{align} \label{eq:tropical-coefficients}
 d_{m,n}=\lim_{\beta\to\infty}\frac{1}{\beta}\log|C_{m,n}|
 \in\mathbb R,\qquad (m,n)\in A .
\end{align}
With this scaling, the rescaled amoeba approaches the 5-brane web,
as illustrated in table~\ref{table:SW-amoeba-5brane}.
In the next subsection we compute
this limit directly from the coefficients of the curve.

\begin{table}
\begin{center}
\begingroup

\def\swAmoebaBoundary{%
  (-2.65,1.65)
  .. controls (-0.75,0.72) and (0.75,0.72) .. (2.65,1.65)
  -- (2.88,1.25)
  .. controls (2.27,0.65) and (2.27,-0.65) .. (2.72,-1.25)
  -- (2.65,-1.65)
  .. controls (0.75,-0.72) and (-0.75,-0.72) .. (-2.65,-1.65)
  -- (-2.88,-1.25)
  .. controls (-2.27,-0.65) and (-2.27,0.65) .. (-2.72,1.25)
  -- cycle
}

\def\swAmoebaOutline{%
  \draw (-2.65,1.65)
    .. controls (-0.75,0.72) and (0.75,0.72) .. (2.65,1.65);
  \draw (2.88,1.25)
    .. controls (2.27,0.65) and (2.27,-0.65) .. (2.72,-1.25);
  \draw (2.65,-1.65)
    .. controls (0.75,-0.72) and (-0.75,-0.72) .. (-2.65,-1.65);
  \draw (-2.88,-1.25)
    .. controls (-2.27,-0.65) and (-2.27,0.65) .. (-2.72,1.25);
  \draw (0,0) ellipse[x radius=0.78,y radius=0.39];
}

\def\swPanelAxes{%
  \draw[sw axis] (-3.18,-2.05) -- (3.38,-2.05)
    node[anchor=west,inner sep=1pt] {$x^6$};
  \draw[sw axis] (-3.18,-2.05) -- (-3.18,2.00)
    node[anchor=south,inner sep=1pt] {$x^5$};
}

\def\swToricDiagram{%
  \draw[line width=0.65pt]
    (0,1) -- (1,0) -- (0,-1) -- (-1,0) -- cycle;
  \draw[line width=0.65pt] (-1,0) -- (1,0);
  \draw[line width=0.65pt] (0,-1) -- (0,1);
  \foreach \vertex in {(0,1),(1,0),(0,-1),(-1,0),(0,0)}
    \fill \vertex circle[radius=1.2pt];
}

\resizebox{\linewidth}{!}{%
\begin{tikzpicture}[
  x=1mm,y=1mm,
  line cap=round,line join=round,
  font=\fontsize{9}{11}\selectfont,
  sw axis/.style={
    line width=0.4pt,
    -{Stealth[length=2.5pt,width=2.4pt]}
  },
  sw cell/.style={align=center,inner sep=0pt},
  sw formula/.style={
    sw cell,font=\fontsize{9}{11.5}\selectfont
  },
  sw outline/.style={draw=black,line width=0.5pt}
]

\path[use as bounding box] (0,0) rectangle (151.2,114);
\fill[white] (0,0) rectangle (151.2,114);

\draw[black!65,line width=0.5pt] (0,114) -- (151.2,114);
\draw[black!65,line width=0.5pt] (0,0) -- (151.2,0);

\foreach \level in {38,76}
  \draw[black!40,line width=0.35pt]
    (0,\level) -- (151.2,\level);

\foreach \column in {0,25,69,133,151.2}
  \draw[black!28,line width=0.3pt]
    (\column,0) -- (\column,114);

\node[sw cell,text width=24mm] at (12.5,95)
  {Seiberg--Witten\\curve};
\node[sw cell,text width=24mm] at (12.5,57)
  {Amoeba};
\node[sw cell,text width=24mm] at (12.5,19)
  {Tropical curve\\$=$5-brane web};

\begin{scope}[
  shift={(47,95)},
  x=5.4mm,y=5.4mm,
  font=\fontsize{8}{9.5}\selectfont
]
  \shade[
    top color=black!7,
    middle color=black!2,
    bottom color=black!15
  ]
    (-2.55,1.60)
    .. controls (-0.70,0.68) and (0.70,0.68) .. (2.55,1.60)
    -- (2.55,0.80)
    .. controls (2.03,0.25) and (2.03,-0.25) .. (2.55,-0.80)
    -- (2.55,-1.60)
    .. controls (0.70,-0.68) and (-0.70,-0.68) .. (-2.55,-1.60)
    -- (-2.55,-0.80)
    .. controls (-2.03,-0.25) and (-2.03,0.25) .. (-2.55,0.80)
    -- cycle;

  \draw[sw outline] (-2.55,1.60)
    .. controls (-0.70,0.68) and (0.70,0.68) .. (2.55,1.60);
  \draw[sw outline] (-2.55,-1.60)
    .. controls (-0.70,-0.68) and (0.70,-0.68) .. (2.55,-1.60);
  \draw[sw outline] (-2.55,0.80)
    .. controls (-2.03,0.25) and (-2.03,-0.25) .. (-2.55,-0.80);
  \draw[sw outline] (2.55,0.80)
    .. controls (2.03,0.25) and (2.03,-0.25) .. (2.55,-0.80);

  \fill[black!15]
    (0,-0.045) ellipse[x radius=0.85,y radius=0.43];
  \filldraw[fill=white,draw=black,line width=0.5pt]
    (0,0) ellipse[x radius=0.78,y radius=0.38];

  \foreach \mouth in {
    (-2.55,1.20),(2.55,1.20),
    (-2.55,-1.20),(2.55,-1.20)
  } {
    \shade[left color=black!16,right color=black!2]
      \mouth ellipse[x radius=0.23,y radius=0.40];
    \draw[sw outline]
      \mouth ellipse[x radius=0.23,y radius=0.40];
  }

  \swPanelAxes

  \draw[
    black!65,line width=0.45pt,
    -{Stealth[length=2.5pt,width=2.4pt]}
  ]
    (-3.52,0.76)
    .. controls (-3.85,0.18) and (-2.57,0.17) .. (-2.86,0.76);

  \node[anchor=south east,inner sep=0pt,text=black!70]
    at (-3.32,0.80) {$x^4$};

  \draw[
    black!65,line width=0.45pt,
    -{Stealth[length=2.5pt,width=2.4pt]}
  ]
    (2.50,-1.78)
    .. controls (1.82,-1.18) and (1.67,-2.69) .. (2.48,-2.43);

  \node[anchor=east,inner sep=0pt,text=black!70]
    at (1.94,-2.56) {$x^{11}$};
\end{scope}

\begin{scope}[
  shift={(47,57)},
  x=5.4mm,y=5.4mm,
  font=\fontsize{8}{9.5}\selectfont
]
  \shade[
    top color=black!6,
    middle color=black!10,
    bottom color=black!17
  ] \swAmoebaBoundary;

  \fill[white]
    (0,0) ellipse[x radius=0.78,y radius=0.39];

  \begin{scope}[sw outline]
    \swAmoebaOutline
  \end{scope}

  \swPanelAxes
\end{scope}

\begin{scope}[
  shift={(47,19)},
  x=5.4mm,y=5.4mm,
  font=\fontsize{8}{9.5}\selectfont
]
  \begin{scope}[
    draw=black!45,
    line width=0.4pt,
    dash pattern=on 1.5pt off 1.5pt
  ]
    \swAmoebaOutline
  \end{scope}

  \draw[black,line width=0.9pt]
    (-1.08,-0.62) -- (1.08,-0.62) -- (1.08,0.62)
    -- (-1.08,0.62) -- cycle;

  \draw[black,line width=0.9pt]
    (-1.08,0.62) -- (-2.72,1.46);
  \draw[black,line width=0.9pt]
    (1.08,0.62) -- (2.72,1.46);
  \draw[black,line width=0.9pt]
    (-1.08,-0.62) -- (-2.72,-1.46);
  \draw[black,line width=0.9pt]
    (1.08,-0.62) -- (2.72,-1.46);

  \swPanelAxes
\end{scope}

\node[sw formula] at (101,95) {$\displaystyle
  \begin{gathered}
    \mathsf{F}=\sum_{m,n} C_{m,n}t^m w^n\\[7pt]
    \bigl\{(t,w)\mid\mathsf{F}=0\bigr\}
  \end{gathered}
$};

\node[sw formula] at (101,57) {$\displaystyle
  \begin{gathered}
    \mathsf{F}=\sum_{m,n} C_{m,n}t^m w^n\\[7pt]
    \bigl\{(\log|t|,\log|w|)\mid\mathsf{F}=0\bigr\}
  \end{gathered}
$};

\node[sw formula] at (101,19) {$\displaystyle
  \begin{gathered}
    \mathsf{F}=\sum_{m,n} C_{m,n}t^m w^n\\[7pt]
    \lim_{\beta \to \infty} \bigl\{\frac{1}{\beta} (\log|t|,\log|w|)\mid\mathsf{F}=0\bigr\} \\
\biggl( \text{keeping } \lim_{\beta\to\infty}\frac1\beta\log|C_{m,n}| \text{ finite} \biggr)
  \end{gathered}
$};

\foreach \level in {95,57,19} {
  \begin{scope}[
    shift={(142.1,\level)},
    x=5.2mm,y=5.2mm
  ]
    \swToricDiagram
  \end{scope}
}

\begin{scope}[shift={(142.1,57)},x=5.2mm,y=5.2mm]
  \draw[line width=0.55pt] (-1.24,1.47)
    .. controls (-1.73,0.77) and (-1.73,-0.77) .. (-1.24,-1.47);
  \draw[line width=0.55pt] (1.24,1.47)
    .. controls (1.73,0.77) and (1.73,-0.77) .. (1.24,-1.47);
\end{scope}

\end{tikzpicture}%
}

\endgroup
\end{center}
\caption{Seiberg--Witten curve, amoeba, and 5-brane web.}
\label{table:SW-amoeba-5brane}
\end{table}

\subsection{Tropical geometry and tropical limit}\label{eq:rev-trop}

We now determine the limiting web from the defining equation
\eqref{eq:method-sw-curve}. From \eqref{eq:web-log-coordinates} and \eqref{eq:tropical-coefficients}, 
the logarithmic growth rate of each monomial
at fixed $(s,v)$ is
\begin{align}\label{eq:dsv}
 \lim_{\beta\to\infty}\frac{1}{\beta}\log|C_{m,n}t^m w^n|
 =d_{m,n}+ms+nv.
\end{align}

Suppose one growth rate $d_{m,n}+ms+nv$ is strictly larger than all the others at $(s,v)$. For large enough $\beta$, the magnitude of the corresponding monomial $C_{m,n}t^m w^n$ exceeds the sum of the magnitudes of all the
others. No choice of the phases of $t$
and $w$ can then make $\mathsf F(t,w)$ vanish there. Thus, at least two monomials must have maximal growth rate at each point of the limiting amoeba.

This observation motivates us to introduce the operation of choosing the maximum among the growth rates of the
terms in a sum. Also, within each monomial, the
growth rates of its factors are summed as in \eqref{eq:dsv}. These two observations motivate the max-plus
convention for tropical addition and multiplication.

In the max-plus convention, the tropical semiring is
$\mathbb{T}=\mathbb{R}\cup\{-\infty\}$ with operations
\begin{align}\label{eq:def-tropical}
 x\oplus y=\max\{x,y\},\qquad x\odot y=x+y .
\end{align}
The additive identity is $-\infty$, the multiplicative identity is $0$,
and $x\odot(-\infty)=-\infty$. 
The tropical polynomial $f$ is obtained by replacing $C_{m,n}$, $t$, and $w$ in the defining polynomial $\mathsf F$ in \eqref{eq:method-sw-curve} by $d_{m,n}$, $s$, and $v$, respectively, and by replacing the summation and multiplication by tropical summation and tropical multiplication defined in \eqref{eq:def-tropical}, respectively. That is,
\begin{align} \label{eq:method-tropical-curve}
 f(s,v)
=\bigoplus_{(m,n)\in A}d_{m,n}\odot s^{\odot m}\odot v^{\odot n}
 =\max_{(m,n)\in A}\bigl\{d_{m,n}+ms+nv\bigr\}.
 \end{align}
Here $s^{\odot m}=ms$ for real $s$ and integer $m$, and likewise for $v$.
Thus $f$ is a convex piecewise-linear function on the web plane.

The \emph{tropical curve} defined by $f$ is the location where at least two distinct monomials give the maximum:
\begin{align}
 \Gamma_f=
 \bigcup_{\substack{(m,n),(p,q)\in A\\
 (m,n)\ne(p,q)}}
 \left\{(s,v)\in\mathbb R^2 \;\middle|\;
 d_{m,n}+ms+nv=d_{p,q}+ps+qv=f(s,v)\right\}.
 \label{eq:tropical-corner-locus}
\end{align}
Away from $\Gamma_f$, a unique monomial dominates and
$\lim_{\beta\to\infty}\beta^{-1}\log|\mathsf F(t,w)|=f(s,v)$.
On $\Gamma_f$, cancellation between leading terms can affect this
limit, while \eqref{eq:method-tropical-curve} still defines $f$. Note that changing the tropical polynomial by a tropical monomial does not change the tropical curve. That is,
\begin{align}\label{eq:trop-ambig}
\Gamma_{f} = \Gamma_{f'}, 
\qquad
f'(s,v) = f(s,v) + (a s + b v + c).
\end{align}

Tropical geometry associates such polyhedral objects to degenerations of
algebraic varieties. In the present case, the rescaled amoeba of the
Seiberg--Witten curve converges to $\Gamma_f$ in the five-dimensional
decompactification limit \cite{Mikhalkin:2004amoebas}. The tropical curve $\Gamma_f$ is identified as the 5-brane web in the $(s,v)$-plane \cite{Aharony:1997bh,Maeda:2006we}.

In the next subsection, we use the regions where individual terms attain the maximum to specify the physical Coulomb moduli.

\subsection{Physical Coulomb moduli}
\label{sec:physical-coulomb-moduli}

Consider a 5-brane web with fixed external parameters, and fix the
origin of the $(s,v)$-plane and the overall normalization of the curve.
Each interior lattice point of the Newton polygon corresponds to a
possible compact face of the web. Opening such a face is a local
deformation that leaves the asymptotic branes fixed. The number of
independent Coulomb moduli is accordingly the number of interior
lattice points \cite{Aharony:1997bh}. The corresponding coefficients $d_{m,n}$ in \eqref{eq:method-tropical-curve} are natural
coordinates for these deformations. If they are allowed to vary freely,
however, several choices of coefficients can describe the same web.

To see how this redundancy arises, consider the 5-brane web of five-dimensional pure SU(2) gauge theory with vanishing discrete theta angle. Its Newton polygon has vertices $(\pm1,0)$ and $(0,\pm1)$ and a single interior lattice point $(0,0)$. In suitable coordinates, the tropical polynomial takes the form
\begin{align}
 f_u(s,v)=\max\{s+h,\,-s+h,\,v,\,-v,\,u\},
 \label{eq:physical-rectangle-example}
\end{align}
where $u$ is the interior coefficient and $h=-m_0/4$. We fix $m_0<0$, so that $h>0$.

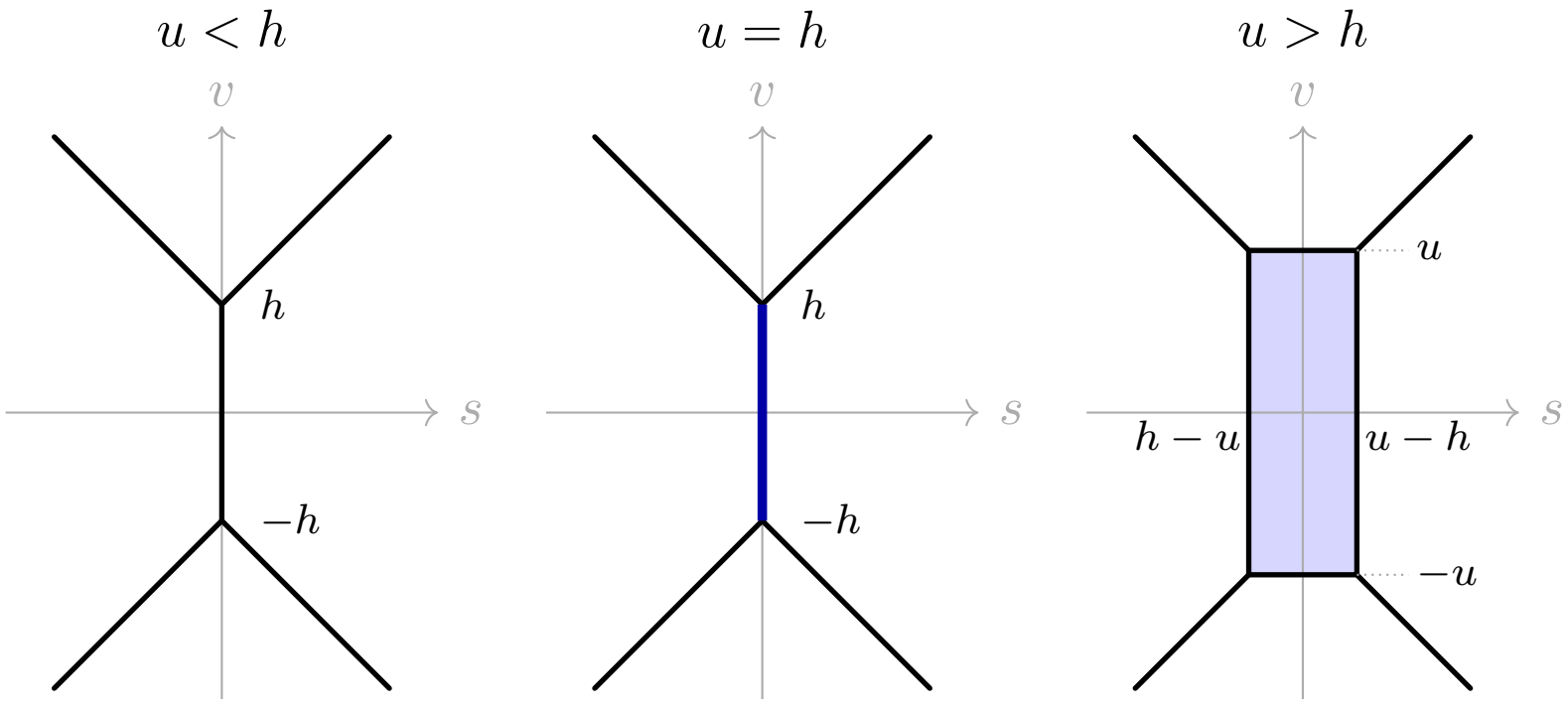
\begin{figure}[tbp]
\centering
\begin{tikzpicture}[x=.72cm,y=.72cm,
    web/.style={black,line width=1pt,line join=round,line cap=round},
    coord/.style={font=\scriptsize,inner sep=1.3pt},
    axis/.style={->,gray!65,thin},every node/.style={font=\small}]
  \foreach \offset/\col/\heading in {0/-1/{u<h},5/0/{u=h},10/1/{u>h}}{
    \begin{scope}[shift={(\offset,0)}]
      \node at (0,3.55) {$\heading$};
      \ifnum\col=1
        \fill[blue!16] (-.5,-1.5) rectangle (.5,1.5);
      \fi
      \draw[axis] (-2,0)--(2,0) node[right] {$s$};
      \draw[axis] (0,-2.65)--(0,2.65) node[above] {$v$};
      \ifnum\col=1
        \draw[web] (-.5,-1.5) rectangle (.5,1.5);
        \foreach \sx in {-1,1}
          \foreach \b in {-1,1}
            \draw[web] ({.5*\sx},{1.5*\b})--({1.55*\sx},{2.55*\b});
      \else
        \draw[web] (0,-1)--(0,1);
        \foreach \sx in {-1,1}
          \foreach \b in {-1,1}
            \draw[web] (0,\b)--({1.55*\sx},{2.55*\b});
        \ifnum\col=0
          \draw[blue!65!black,line width=1.8pt] (0,-1)--(0,1);
        \fi
      \fi
      \ifnum\col=1
        \node[coord,below left]  at (-.5,0) {$h-u$};
        \node[coord,below right] at (.5,0)  {$u-h$};
        \draw[gray!70,densely dotted] (.5,1.5)--(.98,1.5);
        \node[coord,right] at (.98,1.5) {$u$};
        \draw[gray!70,densely dotted] (.5,-1.5)--(.98,-1.5);
        \node[coord,right] at (.98,-1.5) {$-u$};
      \else
        \node[coord,right] at (.28,1)  {$h$};
        \node[coord,right] at (.28,-1) {$-h$};
      \fi
    \end{scope}
  }
\end{tikzpicture}
\caption{The 5-brane web of pure SU(2) gauge theory with vanishing discrete theta angle at fixed $h=-m_0/4>0$. The first two panels show the same web. At $u=h$, the constant term in \eqref{eq:physical-rectangle-example} attains the maximum along the highlighted segment. For $u>h$, this segment opens into a rectangular face of width $2(u-h)$ and height $2u$.}
\label{fig:physical-moduli-example}
\end{figure}

Since $\max\{s+h,-s+h\}=h+|s|$, varying $u$ below $h$ leaves both the function $f_u$ and the web unchanged. At $u=h$, the constant term first attains the maximum along the segment $s=0$, $-h\leq v\leq h$. For $u>h$, it is uniquely dominant inside the rectangle $|s|<u-h$, $|v|<u$ as in figure~\ref{fig:physical-moduli-example}. Consequently, different values of $u$ in this region give rise to distinct web configurations corresponding to different vacua on the Coulomb branch. Restricting the Coulomb branch parameter $u$ to $u\geq h$ therefore gives a unique representative for each web in this family, with $u=h$ representing the collapsed configuration. The fact that the physical Coulomb branch does not extend to $u=0$ for $m_0<0$ is well known; see, for example, \cite{Aharony:1997bh,Hayashi:2017btw,Closset:2018bjz,Jia:2021ikh}.

\begin{figure}[tbp]
\centering
\begin{tikzpicture}[x=.72cm,y=.72cm,
    web/.style={black,line width=1pt,line join=round,line cap=round},
    coord/.style={font=\scriptsize,inner sep=1.3pt},
    axis/.style={->,gray!65,thin},every node/.style={font=\small}]
  \foreach \offset/\col/\heading in {0/-1/{u<0},5/0/{u=0},10/1/{u>0}}{
    \begin{scope}[shift={(\offset,0)}]
      \node at (0,2.9) {$\heading$};
      \ifnum\col=1
        \fill[blue!16] (.5,.5)--(-1,.5)--(.5,-1)--cycle;
      \fi
      \draw[axis] (-2,0)--(2,0) node[right] {$s$};
      \draw[axis] (0,-2)--(0,2) node[above] {$v$};
      \ifnum\col=1
        \draw[web] (.5,.5)--(-1,.5)--(.5,-1)--cycle;
        \draw[web] (.5,.5)--(1.65,1.65);
        \draw[web] (-1,.5)--(-1.9,.95);
        \draw[web] (.5,-1)--(.95,-1.9);
      \else
        \draw[web] (-1.9,.95)--(0,0)--(1.65,1.65);
        \draw[web] (0,0)--(.95,-1.9);
        \ifnum\col=0
          \fill[blue!65!black] (0,0) circle[radius=2.1pt];
        \fi
      \fi
      \ifnum\col=1
        \draw[gray!75,densely dotted] (-1,.5)--(-1,0);
        \node[coord,below] at (-1,0) {$-2u$};
        \node[coord,below right] at (.5,0)  {$u$};
        \node[coord,above left]  at (0,.5)  {$u$};
        \draw[gray!75,densely dotted] (.5,-1)--(0,-1);
        \node[coord,left] at (0,-1) {$-2u$};
      \else
        \node[coord,below left] at (0,0) {$0$};
      \fi
    \end{scope}
  }
\end{tikzpicture}
\caption{The 5-brane web of the $E_0$ SCFT. The constant term in \eqref{eq:physical-moduli-example} first attains the maximum at the marked point when $u=0$. For $u>0$, the point opens into the shaded triangular face.}
\label{fig:physical-triangle-example}
\end{figure}
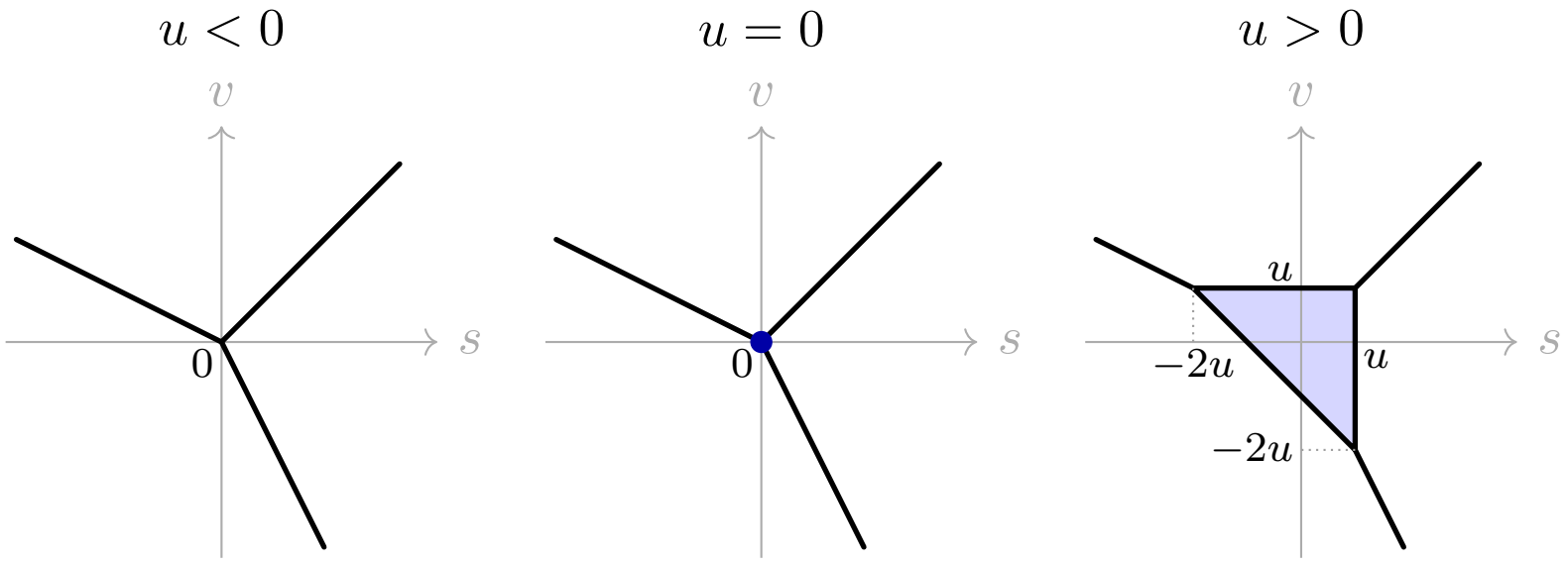

A compact face can also collapse to a point. As an example, consider the 5-brane web of the $E_0$ SCFT, geometrically engineered by local $\mathbb{P}^2$. Its Newton polygon is a triangle with vertices $(1,0)$, $(0,1)$ and $(-1,-1)$ and a single interior lattice point $(0,0)$. The corresponding tropical polynomial is
\begin{align}
 g_u(s,v)=\max\{s,\,v,\,-s-v,\,u\}.
 \label{eq:physical-moduli-example}
\end{align}
The first three terms sum to zero, so the constant term can attain the
maximum only for $u\geq0$. At $u=0$ it does so only at the origin.
For $u>0$ it dominates inside the triangle bounded by $s=u$, $v=u$
and $s+v=-u$ as in figure~\ref{fig:physical-triangle-example}.

At fixed external parameters compatible with the web, we call the interior coefficients \emph{physical Coulomb moduli} if, for every internal lattice point $(m,n)$, there is at least one point $(s,v)$ at which
$d_{m,n}+ms+nv$ attains the maximum defining the tropical polynomial.%
\footnote{We assume that every boundary monomial also attains the maximum somewhere. This holds for the theory studied in section~\ref{sec:complete}, as can be checked directly from the coefficients along each edge of the Newton polygon. \label{footnote:assumption}
} In other words, the conditions for the physical Coulomb moduli are to satisfy the following:
For every internal point $P=(m,n)$, there exists
$(s,v)\in\mathbb R^2$ such that
\begin{align}
d_{m,n}+ms+nv
\ge d_{p,q}+ps+qv
\qquad
\text{for every }Q=(p,q)\in\Delta\cap\mathbb Z^2.
\end{align}

To see why this condition removes the redundancy, suppose that a term $d_{m,n}+ms+nv$ never attains the maximum. We can then increase $d_{m,n}$ until the corresponding plane first touches the graph of $f(s,v)$, without changing the function $f(s,v)$ or the associated 5-brane web. Repeating this procedure for all such terms gives a unique set of coefficients for which every term attains the maximum somewhere, possibly in a tie. At fixed external parameters, the allowed deformations of the 5-brane web describe the Coulomb vacua of the engineered theory. The restriction on the interior coefficients removes redundant descriptions of these configurations, while retaining the vacua represented by collapsed faces.

To obtain explicit conditions on the coefficients, it suffices to consider two types of lattice configurations. Let us denote a lattice point by $P=(m,n)$ and its coefficient by $d_P=d_{m,n}$. First, compare the term at $P$ with those at $P-e$ and $P+e$, where $e$ is a primitive lattice vector and both neighbors lie in the Newton polygon. The lines where the central term equals either neighboring term are parallel. The closed strip where the central term is at least as large as both neighbors is nonempty precisely when
\begin{align} \label{eq:physical-segment}
2d_P\geq d_{P-e}+d_{P+e}.
\end{align}
In the example of figure~\ref{fig:physical-moduli-example}, taking $P=(0,0)$ and $e=(1,0)$ gives $2u\geq 2h$, while $e=(0,1)$ gives $2u\geq0$. Since $h>0$, the first inequality implies the second. At $u=h$, the two lines $s=\pm(u-h)$ coincide and the rectangular face collapses to a segment.

Next, take three lattice points $P_1,P_2,P_3$ whose closed triangle
contains exactly one further lattice point $P$, in its interior.
Then $P=(P_1+P_2+P_3)/3$. At the point in the $(s,v)$-plane where the three vertex terms are equal, the term at $P$ is at least as large as their common value precisely when
\begin{align} \label{eq:physical-triangle}
 3d_P\geq d_{P_1}+d_{P_2}+d_{P_3}.
\end{align}
When the inequality is strict, the region where the central term is at least as large as all three vertex terms is a triangle of positive area. At equality it is a single point. In the example of figure~\ref{fig:physical-triangle-example}, taking $P=(0,0)$, $P_1=(1,0)$, $P_2=(0,1)$ and $P_3=(-1,-1)$ gives $3u\geq0$ and hence $u\geq0$. At $u=0$, the triangular face collapses to the origin.

Under the boundary assumption stated in footnote~\ref{footnote:assumption}, the conditions for the physical Coulomb moduli are equivalent to the existence of a convex function $U:\Delta\to\mathbb R$ such that $U(P)=-d_P$ for all $P\in A$.%
\footnote{\label{proof}
The equivalence of the two conditions can be seen as follows. Suppose that for every $P=(m,n)\in A$, the corresponding tropical monomial attains the maximum at some $(s_P,v_P)$. Then the function
$$
 U(x,y) := \max_{P=(m,n)\in A}
 \left\{ -d_P + (x-m)s_P + (y-n)v_P \right\}
$$
is convex and satisfies $U(P)=-d_P$ for every $P\in A$. Indeed, at each $Q\in A$, every affine function in the maximum is bounded above by $-d_Q$, with equality for $P=Q$. Conversely, suppose that there exists a convex function $U:\Delta\to\mathbb R$ satisfying $U(P)=-d_P$ for all $P\in A$. For every interior lattice point $P=(m,n)$, the convexity of $U$ guarantees the existence of a pair $(s_P,v_P)$ satisfying
$$
 U(x,y) \ge U(m,n) + (x-m)s_P + (y-n)v_P
$$
for all $(x,y)\in\Delta$. In particular, if $U$ is differentiable at $P$, then $s_P=\frac{\partial U}{\partial x}(P)$ and $v_P=\frac{\partial U}{\partial y}(P)$. Restricting $(x,y)$ to the lattice points $(p,q)\in A$, we obtain
$$
 d_{m,n} + m s_P + n v_P \ge
 d_{p,q} + p s_P + q v_P,
$$
which means that the tropical monomial corresponding to $P=(m,n)$ attains the maximum at $(s_P,v_P)$. For boundary lattice points, the maximum condition holds by the assumption stated in footnote~\ref{footnote:assumption}.
}
By Definition~1.3, Theorem~1.4 and Proposition~2.5 of \cite{Mirebeau}, the existence of such a convex function is equivalent to imposing \eqref{eq:physical-segment} and \eqref{eq:physical-triangle} on all admissible configurations. See also \cite{Carlier:2001} for earlier work. We thus conclude that the physical Coulomb moduli are completely characterized by these two types of inequalities.

In the Calabi--Yau description we expect this domain to correspond to
the fixed-mass slice of the extended K\"ahler cone swept out by the
resolutions represented by the web \cite{Closset:2018bjz}. A compact
edge can shrink while the adjacent faces retain positive area, so the
domain can contain a wall between two K\"ahler chambers. Our criterion
selects coordinates for this web description. Identifying the physical Coulomb branch of a general five-dimensional theory also involves the
BPS particle masses, string tensions and Coulomb branch metric
\cite{Jefferson:2017ahm}.

\subsection{Factorization of tropical polynomials}
\label{eq:fac-trop}

In this subsection, we discuss the factorization of the tropical polynomial. We start with a simple example of a degree-2 tropical polynomial of the form
\begin{align}\label{eq:deg2-tro-ply}
f(x) = \max \{ 2x + c_2, x+c_1, c_0 \}.
\end{align}

\begin{figure}
\begin{center}
\begin{tikzpicture}[
  x=.76cm,y=.76cm,
  line cap=round,line join=round,
  every node/.style={font=\footnotesize,inner sep=2pt},
  axis/.style={
    black,line width=.65pt,
    -{Latex[length=2mm]}
  },
  term/.style={black,line width=.55pt},
  maximum/.style={black,line width=1.8pt},
  guide/.style={
    black!65,line width=.5pt,
    dash pattern=on 2.5pt off 2pt
  }
]
\foreach \panel/\offset/\intercept/\relation in {
  1/0/.8/>,
  2/5.25/0/=,
  3/10.50/-.5/<%
}{
  \begin{scope}[xshift=\offset cm]

    \draw[axis]
      (-.65,0) -- (3.95,0) node[right] {$x$};
    \draw[axis]
      (0,-2.45) -- (0,5.15) node[above] {$f(x)$};

    \draw[term] (-.65,2) -- (3.55,2);
    \draw[term]
      (-.65,{-.65+\intercept})
      -- (3.40,{3.40+\intercept});
    \draw[term] (-.20,-2.40) -- (3.40,4.80);

    \ifnum\panel=1
      \draw[guide] (1.20,2) -- (1.20,-2.45);
      \draw[guide] (2.80,3.60) -- (2.80,-2.45);

      \draw[maximum]
        (-.65,2)
        -- (1.20,2)
        -- (2.80,3.60)
        -- (3.40,4.80);

      \fill (1.20,2) circle[radius=1.6pt];
      \fill (2.80,3.60) circle[radius=1.6pt];

      \node[below=5pt] at (1.20,-2.45)
        {$c_0-c_1$};
      \node[below=5pt] at (2.80,-2.45)
        {$c_1-c_2$};
    \else
      \draw[guide] (2,2) -- (2,-2.45);

      \draw[maximum]
        (-.65,2) -- (2,2) -- (3.40,4.80);

      \fill (2,2) circle[radius=1.6pt];

      \node[below=5pt] at (2,-2.45)
        {$\dfrac{c_0-c_2}{2}$};
    \fi

    \foreach \height in {2,\intercept,-2}{
      \draw[term]
        (-.055,\height) -- (.055,\height);
    }

    \node[above left=2pt] at (0,2) {$c_0$};

    \ifnum\panel=2
      \node[above left=2pt] at (0,0) {$c_1$};
    \else
      \node[left=4pt] at (0,\intercept) {$c_1$};
    \fi

    \node[left=4pt] at (0,-2) {$c_2$};

    \node[right=3pt] at (3.55,2) {$c_0$};
    \node[right=3pt] at (3.40,{3.40+\intercept})
      {$x+c_1$};
    \node[above=4pt] at (3.30,4.95)
      {$2x+c_2$};

    \node[font=\small] at (1.70,-4.10)
      {$2c_1 \relation c_0+c_2$};

  \end{scope}
}
\end{tikzpicture}
\end{center}
\caption{Graphs of the tropical polynomial defined by $f(x) = \max \{ 2x + c_2, x+c_1, c_0 \}$. Left: the case $2c_1 > c_0+c_2$. Middle: the case $2c_1 = c_0+c_2$. Right: the case $2c_1 < c_0+c_2$.
}
\label{fig:graph-tropical}
\end{figure}
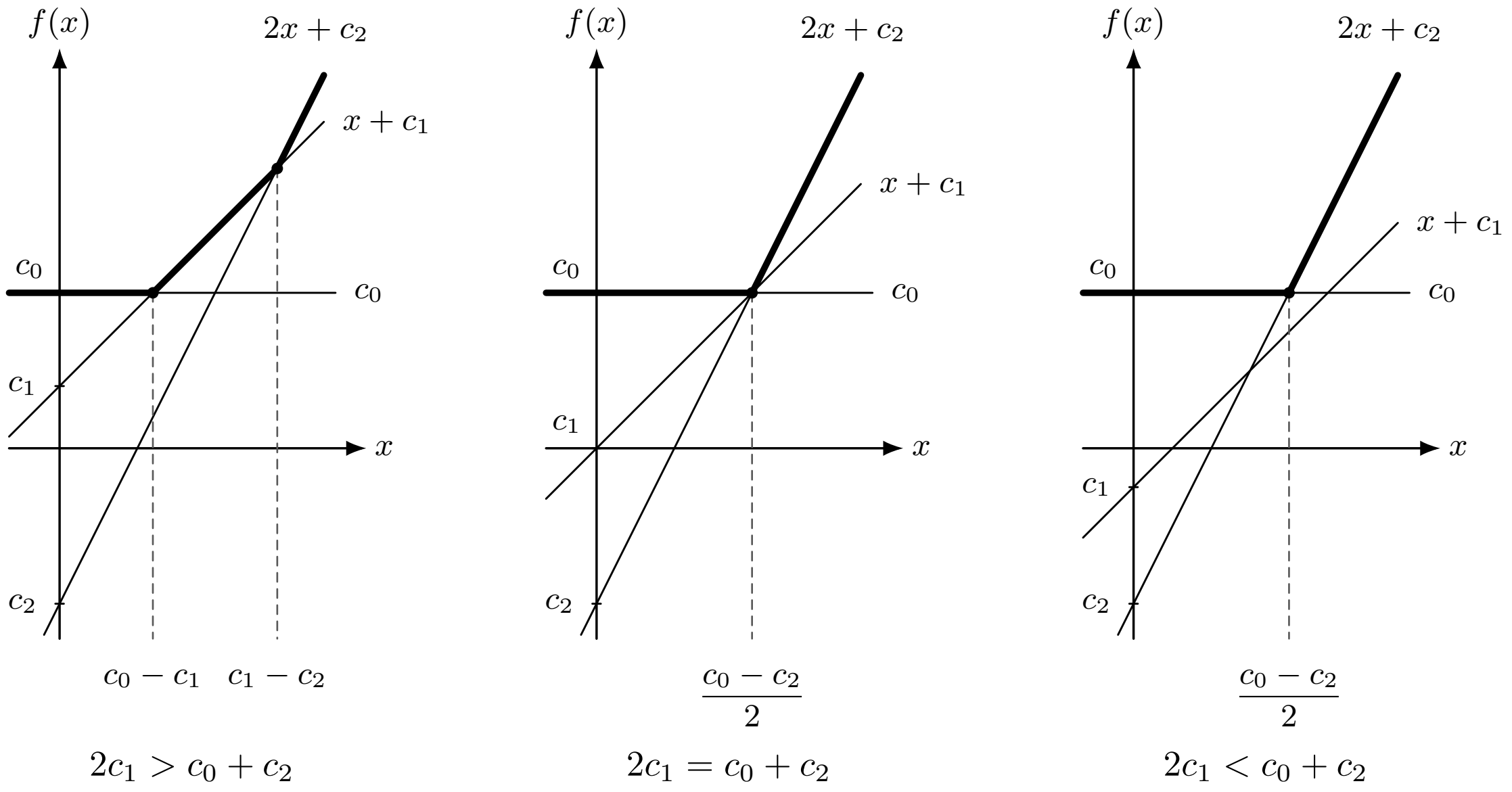

We first consider the case $2c_1>c_0+c_2$, illustrated in the left panel of figure~\ref{fig:graph-tropical}. The two distinct tropical roots are given by $x=c_1-c_2$ and $x=c_0-c_1$. The tropical polynomial can then be factorized as
\begin{align}\label{eq:fact-ge}
f(x) = c_2 + \max \{ x, c_1-c_2 \} + \max \{ x, c_0-c_1\}, \qquad 2 c_1 \ge c_0 + c_2.
\end{align}

In contrast, for $2c_1<c_0+c_2$, as illustrated in the right panel of figure~\ref{fig:graph-tropical}, the term $x+c_1$ in \eqref{eq:deg2-tro-ply} never attains the maximum, and the tropical polynomial has a double root at $x=\frac12(c_0-c_2)$. The corresponding factorization is given by
\begin{align}\label{eq:fact-le}
f(x) = c_2 + 2 \max \left\{ x,\frac12(c_0-c_2) \right\} , \qquad 2 c_1 \le c_0 + c_2.
\end{align}

In the latter case, we can increase $c_1$ to its boundary value $c_1=\frac12(c_0+c_2)$ without changing the function $f(x)$, as illustrated in the middle panel of figure~\ref{fig:graph-tropical}. At this boundary, the two roots $x=c_1-c_2$ and $x=c_0-c_1$ coincide, and both factorizations \eqref{eq:fact-ge} and \eqref{eq:fact-le} are valid.
The formulas \eqref{eq:fact-ge} and \eqref{eq:fact-le} can be written in a unified way as
\begin{align}\label{eq:fact-deg2-trop}
& f(x) = 
c_2 + \max \{ x, \tilde{c}_1-\tilde{c}_2 \} + \max \{ x, \tilde{c}_0-\tilde{c}_1\} ,
\cr
&\tilde{c}_0 := c_0, \qquad
\tilde{c}_1 := \max \left\{ c_1, \frac12(c_0+c_2) \right\}, \qquad
\tilde{c}_2 := c_2.
\end{align}

The above example illustrates the general idea behind the factorization of tropical polynomials. Consider a tropical polynomial of degree $N$,
\begin{align}
 f(x)=\max_{0\leq k\leq N}\{kx+c_k\},
\end{align}
and denote its tropical roots, counted with multiplicity, by $x_1\leq\cdots\leq x_N$. When all the tropical roots are distinct, each monomial attains the maximum uniquely on some interval, and the tropical roots are simply given by the differences of consecutive coefficients, $x_k=c_{k-1}-c_k$.

When some of the tropical roots coincide, however, certain monomials may never attain the maximum, as illustrated in figure~\ref{fig:graph-tropical}. In this case, the differences of consecutive coefficients do not necessarily give the tropical roots. To accommodate such cases, we replace the coefficients $c_k$ by $\tilde c_k$ such that every monomial attains the maximum somewhere, allowing for ties, while keeping the tropical polynomial unchanged as a function. This is analogous to the prescription for the physical Coulomb moduli discussed in section~\ref{sec:physical-coulomb-moduli}.

The general factorization formula is then given by \cite{Grigg:2007}
\begin{align}\label{eq:general-fac}
&f(x) 
= \max_{0 \le n \le N} \{ nx + c_n \}
= c_N + \sum_{k=1}^N \max\{x , \tilde{c}_{k-1} - \tilde{c}_{k} \}
\cr
&\tilde{c}_k = \max \left\{ 
c_k , \max_{0 \le i < k < j \le N}  \frac{(j-k)c_i + (k-i)c_j}{j-i}
\right\} .
\end{align}
In particular, the tropical roots are given by
\begin{align}
 x_k=\tilde c_{k-1}-\tilde c_k.
\end{align}
Note that if $x_k<x_{k+1}$, the monomial $kx+c_k$ is uniquely dominant for $x_k<x<x_{k+1}$, so that its coefficient remains unchanged:
\begin{align}
 \tilde c_k=c_k
 \qquad\text{if}\qquad
 x_k<x_{k+1}.
 \label{eq:unchanged-coefficient}
\end{align}
Furthermore, if $2 c_n \ge c_{n-1} + c_{n+1}$ $(n=1,\cdots, N-1)$ are satisfied, this factorization formula reduces simply to
\begin{align}\label{eq:factor-special-N}
f(x) 
= \max_{0 \le n \le N} \{ nx + c_n \}
= c_N + \sum_{k=1}^N \max\{x , c_{k-1} - c_{k} \}
\cr
(\text{ if} \quad 2 c_n \ge c_{n-1} + c_{n+1} \quad \text{for} \quad n=1,\cdots, N-1 ).
\end{align}
We note that the condition $2 c_n \ge c_{n-1} + c_{n+1}$ is understood in a way analogous to what we have discussed in section \ref{sec:physical-coulomb-moduli}.

Based on what we discussed above, we consider the factorization of our tropical polynomial \eqref{eq:method-tropical-curve}. First, we rewrite it in the form
\begin{align}  \label{eq:total-polynomial}
f(s,v)=\max_{0 \le m \le m_{\max}} \{ms+P_m(v)\},
\end{align}
where we have set the smallest exponent of $t$ to zero by multiplying by a tropical monomial. If the $k$-th column is empty in $A = \Delta \cap \mathbb{Z}^2$, we define $P_k(v)=-\infty$. 
For a nonempty column $k$, we assume that 
its lattice points have all integer
heights between $n_{k}$ and $n_{k}+r_k$: 
\begin{align} \label{eq:column-polynomial}
P_k(v)=\max_{n_{k} \le n \le n_{k}+r_k} \{d_{k,n}+nv\}= n_{k} v + 
\max_{0 \leq \ell \leq r_k} 
\{ \phi^{(k)}_{\ell} +(r_k-\ell)v\},
\end{align}
where we defined
\begin{align}
\phi^{(k)}_{\ell}
 = d_{k,n_{k}+r_k-\ell}
\qquad ( \ell = 0, \cdots, r_k).
\end{align}

Due to the physical Coulomb moduli condition \eqref{eq:physical-segment} with $P=(k,n_k+r_k-\ell)$ and $e=(0,1)$, we have 
\begin{align}\label{eq:Pe-k}
2\phi^{(k)}_{\ell} \ge 
\phi^{(k)}_{\ell-1}+\phi^{(k)}_{\ell+1}
\qquad 
(\ell = 1,\cdots, r_k-1). 
\end{align}
As discussed in \eqref{eq:factor-special-N}, this ensures that the tropical polynomial \eqref{eq:column-polynomial} is factorized in the form 
\begin{align} \label{eq:column-root-factorization}
P_k(v)= n_{k} v + \phi^{(k)}_{0}
       +\sum_{I=1}^{r_k}\max\bigl\{v,\tilde a_{I}^{(k)}\bigr\},
\end{align}
where we defined
\begin{align}
\tilde{a}_{I}^{(k)} = \phi^{(k)}_{I} - \phi^{(k)}_{I-1}
\qquad (I = 1, \cdots, r_k).
\end{align}
The conditions \eqref{eq:Pe-k} imply the ordering of these parameters 
\begin{align}
\tilde{a}_{1}^{(k)} \ge \cdots \ge \tilde{a}_{r_k}^{(k)}.
\end{align}

Next, we factor \eqref{eq:total-polynomial} in $s$ at fixed $v$. Using the formula \eqref{eq:general-fac}, the tropical roots are given by
\begin{align}
s_k(v)=\tilde P_{k-1}(v)-\tilde P_k(v),
\qquad
(k=1,\cdots, m_{\max}),
\end{align}
where we introduce 
\begin{align}\label{eq:Ptilde}
 \tilde P_k(v)=
 \max\!\left\{P_k(v),\
   \max_{0 \leq i<k<j\leq m_{\max}}
   \frac{(j-k)P_i(v)+(k-i)P_j(v)}{j-i}\right\}.
\end{align}
Note that these tropical roots satisfy
\begin{align}\label{eq:order-s}
s_1(v) \le s_2(v) \le \cdots \le s_{m_{\max}}(v)
\end{align}
for arbitrary $v$. 

The tropical polynomial \eqref{eq:total-polynomial} is factorized in the form
\begin{align}
 f(s,v)=P_{m_{\max}}(v)+\sum_{k=1}^{m_{\max}}\max\bigl\{s,s_k(v)\bigr\}.
 \label{eq:method-root-factorization}
\end{align}

\subsection{Face area and prepotential}\label{eq:area-prep}

In this subsection, we discuss how to compute the area of the faces that appear in the 5-brane web diagram and to find the complete prepotential. 

\subsubsection*{Compact face}

\begin{figure}[htbp]
  \centering
  \begin{tikzpicture}[
  x=0.76cm,
  y=0.76cm,
  line cap=round,
  line join=round,
  font=\small,
  web/.style={draw=black,line width=0.45pt},
  root/.style={draw=black,line width=1.35pt},
  guide/.style={draw=black!65,line width=0.4pt,dash pattern=on 2pt off 2.2pt},
  coordinate axis/.style={draw=black,line width=0.45pt,-{Stealth[length=4pt,width=3pt]}}
]
\path[fill=black!4]
  (0,0) -- (0,2) -- (1,3) -- (2.8,3) -- (2.8,1) -- (1.8,0) -- cycle;
\path[pattern=north east lines,pattern color=black!35]
  (0,0) -- (0,2) -- (1,3) -- (2.8,3) -- (2.8,1) -- (1.8,0) -- cycle;

\draw[web]
  (-3.6,-3) -- (-3.6,-2) -- (-2.6,-1) -- (-2.6,1)
  -- (-1.6,2) -- (-1.6,4) -- (-0.6,5) -- (-0.6,6);
\draw[web]
  (3.4,-3) -- (3.4,-2) -- (4.4,-1) -- (4.4,1)
  -- (5.4,2) -- (5.4,4) -- (6.4,5) -- (6.4,6);

\draw[web] (-3.6,-2) -- (-4.3,-2);
\draw[web] (-2.6,1) -- (-3.3,1);
\draw[web] (-1.6,4) -- (-2.3,4);
\draw[web] (4.4,-1) -- (5.1,-1);
\draw[web] (5.4,2) -- (6.1,2);
\draw[web] (6.4,5) -- (7.1,5);

\draw[web] (-2.6,-1) -- (-1,-1);
\draw[web] (-1.6,2) -- (0,2);
\draw[web] (-0.6,5) -- (1,5);
\draw[web] (1.8,-2) -- (3.4,-2);
\draw[web] (2.8,1) -- (4.4,1);
\draw[web] (3.8,4) -- (5.4,4);

\draw[web] (-1,-3) -- (0.8,-3);
\draw[web] (0,0) -- (1.8,0);
\draw[web] (1,3) -- (2.8,3);
\draw[web] (2,6) -- (3.8,6);

\draw[guide] (1.8,0) -- (7.35,0);
\draw[guide] (2.8,3) -- (7.35,3);

\draw[root]
  (-1.5,-3.5) -- (-1,-3) -- (-1,-1) -- (0,0)
  -- (0,2) -- (1,3) -- (1,5) -- (2,6) -- (2,6.7);
\draw[root]
  (0.8,-3.6) -- (0.8,-3) -- (1.8,-2) -- (1.8,0)
  -- (2.8,1) -- (2.8,3) -- (3.8,4) -- (3.8,6) -- (4.5,6.7);

\foreach \point in {(0,0),(1.8,0),(1,3),(2.8,3)}
  \fill[black] \point circle[radius=1.35pt];

\node[anchor=south] at (1.7,6.98) {$s=s_k(v)$};
\node[anchor=south] at (4.65,6.98) {$s=s_{k+1}(v)$};
\node[anchor=west,fill=white,inner sep=2pt] at (7.48,3)
  {$v=\tilde a_{\ell}^{(k)}$};
\node[anchor=west,fill=white,inner sep=2pt] at (7.48,0)
  {$v=\tilde a_{\ell+1}^{(k)}$};
\node[fill=white,inner sep=2.5pt] at (1.4,1.5)
  {$\mathsf{Area}_{k,n}$};

\draw[coordinate axis] (-4,-4.15) -- (-2.8,-4.15)
  node[anchor=west,inner sep=2pt] {$s$};
\draw[coordinate axis] (-4,-4.15) -- (-4,-2.95)
  node[anchor=south,inner sep=2pt] {$v$};

\end{tikzpicture}

\caption{A compact face between the tropical roots $s_k(v)$ and $s_{k+1}(v)$. The shaded region has area $\mathsf{Area}_{k,n}$; the term defining this face lies between two other powers in column $k$, so its area can be integrated between the consecutive tropical roots $v=\tilde a_{\ell+1}^{(k)}$ and $v=\tilde a_{\ell}^{(k)}$ of $P_k(v)$. The bold lines mark the two roots, while thin lines show the neighboring web. The drawing is schematic.}
\label{fig:tropical-compact-face}
\end{figure}
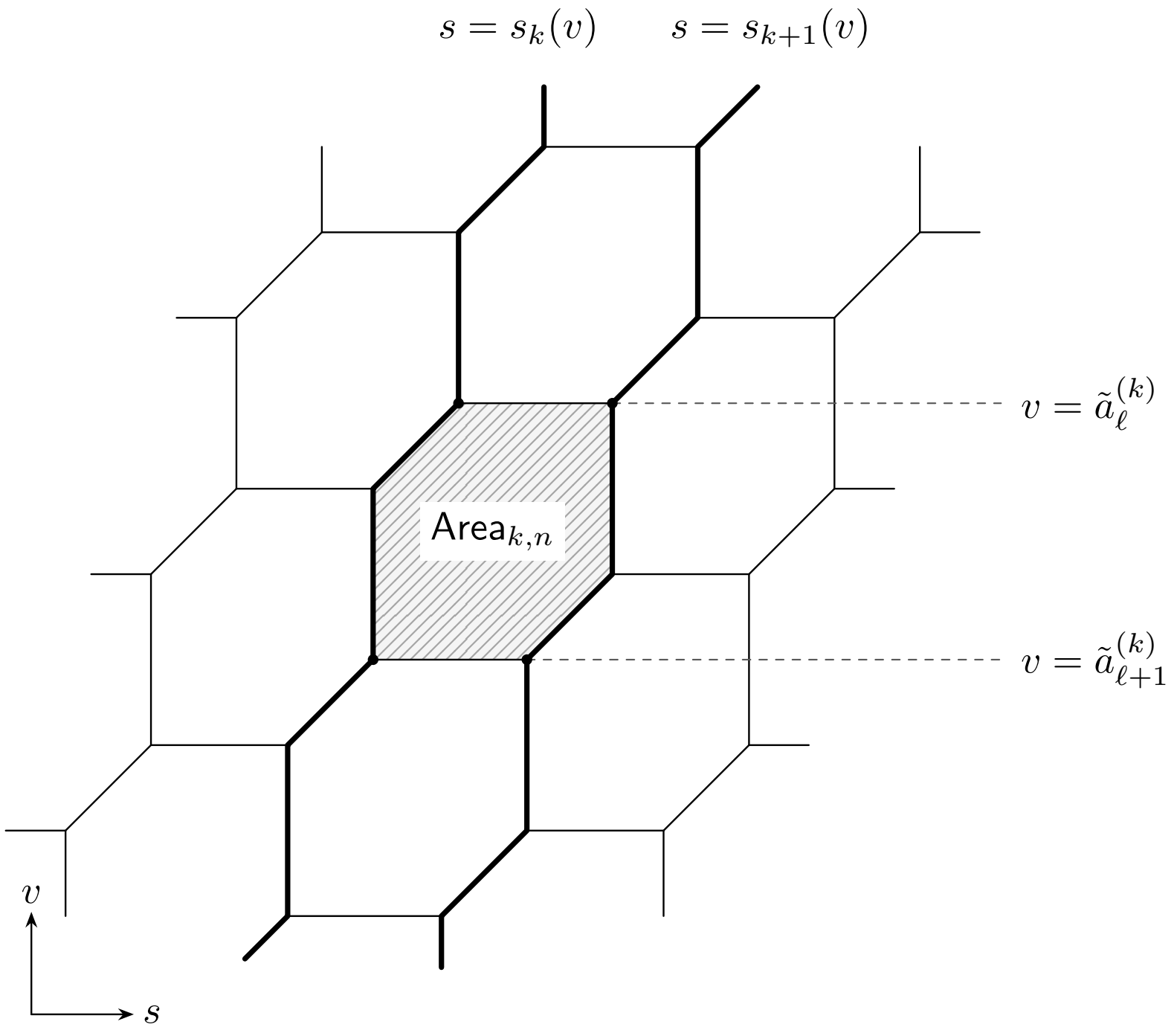

Let $D_{k, n}$ be a region where the term $d_{k,n}+ks+nv$ attains the maximum in the tropical polynomial \eqref{eq:method-tropical-curve}. That is,
\begin{align}\label{eq:defD}
D_{k,n} = \bigl\{ (s,v) \in \mathbb{R}^2 | d_{k, n} + k s + n v = f(s,v) \bigr\}.
\end{align}
For the internal lattice point $(k,n)$ in $A=\Delta \cap \mathbb{Z}^2$, $D_{k,n}$ gives a compact face. An example of such a face $D_{k,n}$ is depicted in figure \ref{fig:tropical-compact-face}. We would like to compute the area of this face.

Since 
\begin{align}
d_{k,n}+ks+n v \leq k s+P_k(v) \leq f(s,v)
\end{align}
holds by definition, $(s,v)\in D_{k,n}$ if and only if
\begin{align}
&d_{k,n}+nv=P_k(v), \label{eq:Dcond1}
\\
&ks+P_k(v)=f(s,v). \label{eq:Dcond2}
\end{align}

\subsubsection*{The horizontal width as an integrand}

We first focus on the second condition \eqref{eq:Dcond2}. Suppose we consider a slice at a certain value of $v$. Due to the expression \eqref{eq:method-root-factorization} for the tropical curve, the condition \eqref{eq:Dcond2} is equivalent to 
\begin{align}
s_k(v) \le s \le s_{k+1}(v)
\end{align}
if $s_k(v)<s_{k+1}(v)$, since in this case $\tilde P_k(v)=P_k(v)$ by \eqref{eq:unchanged-coefficient}.
For example, in the case of figure \ref{fig:tropical-compact-face}, the region $D_{k,n}$ lies between the two thick lines representing $s=s_k(v)$ and $s=s_{k+1}(v)$. 

If $s_k(v)=s_{k+1}(v)$ for a chosen $v$, the slice is a single point or empty. 
Thus, for arbitrary $v$, the horizontal width, which is the length of the set of $s$ satisfying the second equality in \eqref{eq:Dcond2}, is given by
\begin{align}\label{eq:integrand}
\Delta_k(v) := s_{k+1}(v)- s_k(v)
 =2\tilde P_k(v)-\tilde P_{k-1}(v)-\tilde P_{k+1}(v).
\end{align}
This gives the integrand of the integral formula for the area.

\subsubsection*{Integral region}

Next, we focus on the first condition \eqref{eq:Dcond1}. Due to the expression \eqref{eq:column-root-factorization}, we find that this condition is translated to 
\begin{align}\label{eq:interval}
\tilde{a}^{(k)}_{\ell+1} \le v \le \tilde{a}^{(k)}_{\ell},
\end{align}
where we relabeled
\begin{align}
n = n_k + r_k - \ell.
\end{align}

Throughout the interval \eqref{eq:interval}, the horizontal slice of $D_{k,n}$ has width $\Delta_k(v)$. Outside it, another term in the same column is strictly larger. We therefore obtain
\begin{align} \label{eq:method-face-area}
 \mathsf{Area}_{k, n}
 &=\int_{\tilde a_{\ell+1}^{(k)}}^{\tilde a_{\ell}^{(k)}}
     \Delta_k(v) \,dv ,
 \qquad 0\leq \ell \leq r_k .
\end{align}
This formula is extended to the end points $\ell=0, r_k$ by introducing
\begin{align}
 \tilde a_0^{(k)}:=+\infty,\qquad
 \tilde a_{r_k+1}^{(k)}:=-\infty .
\end{align}

\subsubsection*{The magnetic period and the face area}
The same area arises from the magnetic period in the tropical limit. For a compact face $D_{k,n}$ of positive area, choose its magnetic cycle $B_{k,n}$
on the smooth Seiberg--Witten curve as a lift whose scaled logarithmic
projection tends once around the face boundary, counterclockwise in the
$(s,v)$-plane. Along this lift write
$\log t=\beta s+i\theta_t$ and $\log w=\beta v+i\theta_w$, continuing
the phases along the path. For a lift with bounded phase variation as
$\beta\to\infty$, the phase term in
\begin{align}
 -2\pi\,\operatorname{Im}\oint_{B_{k,n}}\lambda_{\mathrm{SW}}
 =\beta^2\oint_{B_{k,n}}v\,ds-\oint_{B_{k,n}}\theta_w\,d\theta_t
\end{align}
is subleading. With the normalization of \eqref{eq:period-normalization},
the leading magnetic period therefore gives
\begin{align}
 \lim_{\beta\to\infty}\frac{2\pi}{\beta^2}
       \operatorname{Im}\oint_{B_{k,n}}\lambda_{\mathrm{SW}}
 =-\oint_{\partial D_{k,n}}v\,ds
 =\oint_{\partial D_{k,n}}s\,dv
 =\mathsf{Area}_{k,n}.
\end{align}

The relation between the periods associated with the edges and faces of a tropical curve and the geometry of the corresponding web was also discussed in \cite{Gadde:2013wq}.

\subsubsection*{Evaluation of the integrals}
In general, the integrand $\Delta_k(v)$ is a complicated piecewise-linear function of $v$. A direct evaluation of the integral would require identifying all the points at which its slope changes within the integration interval. However, this can be avoided by exploiting the factorization of tropical polynomials. As seen from \eqref{eq:integrand} and \eqref{eq:Ptilde}, the integrand $\Delta_k(v)$ can be expressed as a difference of two tropical polynomials in $v$, up to an overall rational factor. Applying the factorization formula \eqref{eq:general-fac}, we can systematically rewrite the integrand as a linear combination of linear functions and terms of the form $\max\{v,c\}$.

We introduce the notation $\relu{x}$:
\begin{align}
\relu{x}=
\begin{cases}
x,&x<0,\\
0,&x\geq0 .
\end{cases}
\end{align}
Integrating both sides of the identity $\mathrm{max}\{x,c\}=c-\relu{c-x}$, we obtain
\begin{align}
\int \mathrm{max} \{x,c\} dx
&= cx + \frac12 \relu{c-x}^2 + C,
\end{align}
which leads to the required definite integral
\begin{align}
\label{eq:second-formula}
\int^a_b \mathrm{max} \{x,c\} dx
&= (a-b)c + \frac12 \relu{c-a}^2 - \frac12 \relu{c-b}^2
\end{align}

This formula allows us to evaluate the integral without dividing the integration interval into subintervals according to the different linear pieces of the integrand. When either integration limit is infinite, we introduce a common cutoff for all terms and remove it after summing their contributions. The resulting integral is finite due to the compactness of the face.

\subsubsection*{Reconstructing the prepotential}

In the 5-brane web description, a D3-brane wrapping a
compact face gives rise to a monopole string whose tension is given by the area of the face \cite{Aharony:1997bh,Jefferson:2017ahm}. From the gauge theory perspective, the monopole string
tension is given by a first derivative of the prepotential with respect to the corresponding Coulomb branch parameter \cite{Closset:2018bjz}.

For instance, in the weak-coupling region of a linear quiver gauge theory with SU gauge groups, the heights of the color D5-branes associated with each gauge node differ from the traceless Coulomb moduli by a common shift determined by the bifundamental masses. Consequently, the interior coefficients $\phi_\ell^{(k)}$ are related to the standard Coulomb coordinates associated with the simple coroots by
\begin{align}
 \phi_\ell^{(k)}
 = \sum_{I=1}^{\ell} a_I^{(k)}
 + \text{terms depending only on the external parameters}.
\end{align}
Such shifts do not affect derivatives with respect to the Coulomb moduli at fixed external parameters. For the SU($N$) gauge theory studied in section~\ref{sec:complete}, this identification is verified beyond the weak-coupling region by evaluating the electric periods in appendix~\ref{app:electric-periods}. 

Whenever the interior coefficients $\phi_\ell^{(k)}$ agree, up to shifts depending only on the external parameters, with the Coulomb coordinates conjugate to the corresponding monopole string tensions, the reconstruction equations take the form
\begin{align} \label{eq:area-pde}
 \frac{\partial\mathcal F}{\partial\phi_{\ell}^{(k)}}
 =\mathsf{Area}_{k,n_k+r_k-\ell}.
\end{align}
By solving these equations, we obtain the complete prepotential up to a function of the external parameters.

\subsubsection*{Summary of the process}

Finally, we summarize the procedure for obtaining the complete prepotential.
\begin{enumerate}
\item Start with the Seiberg--Witten curve associated with the 5-brane web.
\item Take the tropical limit of the polynomial defining the Seiberg--Witten curve to obtain the tropical polynomial defining the tropical curve.
\item Determine the physical Coulomb moduli by imposing \eqref{eq:physical-segment} and \eqref{eq:physical-triangle} on all admissible configurations.
\item Factorize $P_k(v)$ in $v$ and $f(s,v)$ in $s$ to obtain the tropical roots $\tilde a_I^{(k)}$ and $s_k(v)$, respectively.
\item Use tropical factorization to express the horizontal width $\Delta_k(v)$ in \eqref{eq:integrand} in terms of linear functions and $\max\{v,c\}$.
\item Compute the areas of the compact faces in \eqref{eq:method-face-area} using the integration formula \eqref{eq:second-formula}.
\item Obtain the complete prepotential by solving \eqref{eq:area-pde} up to a function of the external parameters.
\end{enumerate}

\section[Complete prepotential for SU(N) gauge theory]{Complete prepotential for SU($N$) gauge theory}
\label{sec:complete}
In this section, we compute the complete prepotential for SU$(N)_0$ gauge theory with $2N$ fundamental hypermultiplets by applying the method discussed in the previous section. By considering the flavor-decoupling limits, we also find the complete prepotential for SU$(N)$ gauge theories with fewer flavors.

\subsection{Seiberg--Witten curve and parameters}

We start with the Seiberg--Witten curve for SU$(N)$ gauge theory with $2N$ flavors with vanishing Chern--Simons level, which is known to be given in the form 
\begin{align} \label{eq:sw-curve}
\mathsf{F}(t,w)=0
\end{align}
with 
\begin{align} \label{eq:ordinary-exterior}
\mathsf{F}(t,w)
= & \sum_{m=0}^2 \sum_{n=0}^N C_{m,n} t^m w^n
=\mathsf{P}_2(w) t^2 +\mathsf{P}_1(w) \, t +\, \mathsf{P}_0(w),
\cr
\mathsf{P}_2(w)&= \prod_{f=1}^{N}(w-e^{\beta m_f}),
\cr 
\mathsf{P}_1(w)&= \sum_{n=0}^{N} C_{1,n} w^n ,
\cr
\mathsf{P}_0(w)&= e^{-\frac{\beta}{2}(m_0+S)} 
\prod_{f=N+1}^{2N}(w-e^{\beta m_f}).
\end{align}
Here, $m_0$ denotes the instanton mass parameter, while $m_f$ ($f=1,2,\cdots,2N$) denote the flavor masses. We write
\begin{align}\label{eq:def-S}
S:=\sum_{f=1}^{2N} m_f.
\end{align}

The coefficients at the two ends of the middle column are given by \cite{Bao:2011rc}
\begin{align} \label{eq:boundary-coefficients}
 C_{1,N}&= - \left\{ 1 + \exp\left[-\frac{\beta}{2}(m_0+S)\right] \right\} ,
 \notag\\
 C_{1,0}&=(-1)^{N+1}
       \left\{1+\exp\left[-\frac{\beta}{2}(m_0-S)\right]\right\}.
\end{align}
Following the prescription of \cite{Bao:2011rc}, we identify $e^{\beta m_0/2}$ with the geometric mean of the ratios of the two asymptotic $t$-coordinates of the NS5-branes at $w\to\infty$ and $w\to0$, with the ordering of the two roots fixed by continuation from weak coupling. In our normalization, the two asymptotic factorizations are given by
\begin{align} \label{eq:asymptotic-factorizations}
 \lim_{w\to\infty}w^{-N}\mathsf F(t,w)
 & =(t-1)\left(t-e^{-\frac{\beta}{2}(m_0+S)}\right),
 \notag\\
 (-1)^{N}\mathsf F(t,0)
 &= e^{\beta \sum_{f=1}^N m_f} 
 \left(t-e^{-\beta \sum_{f=1}^{N} m_f}\right)
   \left(t-
    e^{\beta[-\frac12(m_0+S)+\sum_{f=N+1}^{2N}m_f]}\right).
\end{align}
The coefficients of the linear terms in $t$ reproduce the two boundary coefficients in \eqref{eq:boundary-coefficients}.

\subsubsection*{Coordinate transformation}
\label{sec:width}

It is useful to move one exterior polynomial to the other side
of the curve. Away from the zeroes of $\mathsf P_2$, the
birational change $t'=\mathsf P_2(w)t$ gives
\begin{align}
 (t')^2+\mathsf P_1(w)t'+\mathsf P_0(w)\mathsf P_2(w)=0.
 \label{eq:transformed-curve}
\end{align}
Indeed, multiplying \eqref{eq:sw-curve} by $\mathsf P_2$
and substituting $\mathsf P_2t=t'$ gives this equation
without changing $\mathsf P_1$.
The exterior coefficients are thus replaced by
$(\mathsf P_2,\mathsf P_0)\mapsto(1,\mathsf P_0\mathsf P_2)$.
This describes the corresponding rearrangement of external branes by Hanany--Witten transitions. The Seiberg--Witten 1-form \eqref{eq:SW1-form} is given in the new coordinate as 
\begin{align}
\lambda_{\mathrm{SW}}
 &=\frac{1}{2\pi i} \log w \, d \log t' 
- \frac{1}{2\pi i} \log w d \log \mathsf P_2(w). 
\end{align}
The second term depends only on $w$. In the weak-coupling region, the electric $A$-cycles can be chosen to encircle individual branch cuts without enclosing any singularities of this term. Its integrals over these cycles therefore vanish. For the magnetic $B$-cycles, the contributions cancel between the two sheets, since the same path in the $w$-plane is traversed in opposite directions. These properties are preserved under continuous deformations of the cycles avoiding the singularities. We may therefore omit the second term in computing the electric and magnetic periods considered below.

To simplify notation, we relabel $t'\to t$ and $\mathsf P_0 \mathsf P_2 \to \mathsf P_0$ and define
\begin{align}\label{eq:transformed-curve-2}
\mathsf{F} (t,w) &= t^2 +\mathsf P_1(w) t + \mathsf P_0(w),
\\
\mathsf P_1(w) &= \sum_{n=0}^{N} C_{1,n} w^n ,
\cr
\mathsf P_0(w) 
&= \sum_{n=0}^{2N} C_{0,n} w^n 
= e^{-\frac{\beta}{2}(m_0+S)} 
\prod_{f=1}^{2N}(w-e^{\beta m_f}),
\cr
\label{eq:transformed-1form}
\lambda_{\mathrm{SW}} &
= \frac{1}{2 \pi i} \log w \, d\log t,
\end{align}
while $C_{1,0}$ and $C_{1,N}$ are still given by \eqref{eq:boundary-coefficients}.
This should not be confused with the original definition \eqref{eq:ordinary-exterior}.  
We use \eqref{eq:transformed-curve-2} for the tropical computation
from the next subsection onward.

\subsection{Tropical limit and parameters}
\label{sec:three-column-tropical}

Now, we consider the tropical limit. 
The tropicalization of \eqref{eq:transformed-curve-2} is given in the form
\begin{align} \label{eq:transformed-tropical}
 f(s,v) =\max\bigl\{2s,s+P_1(v),P_0(v)\bigr\},
\end{align}
with
\begin{align} \label{eq:tropical-columns}
P_1(v)=\max_{0\leq n\leq N}\{nv+d_{1,n}\},
\cr
P_0(v)=\max_{0\leq n\leq 2N}\{nv+d_{0,n}\},
\end{align}
Here, $t,w,C_{m,n}$ are replaced by $s,v,d_{m,n}$, respectively. In addition, sums and products are replaced by tropical sums and tropical products. 
The tropical polynomial $P_m$ is the tropical limit of the polynomial $\mathsf P_m$.

Using the explicit expression for $\mathsf P_0$ in terms of the mass parameters $m_0$ and $m_f$ in \eqref{eq:transformed-curve-2}, we can also write its tropical limit as
\begin{align} \label{eq:P0-factorized}
P_0(v) &=-\frac12(m_0+S)+\sum_{f=1}^{2N}\max\{v,m_f\}.
\end{align}
This tropical polynomial in the factorized form can be expanded in terms of the variable $v$ as 
\begin{align} \label{eq:exterior-columns}
 P_0(v)
 &= \max_{0\leq n\leq2N}\bigl\{nv+\tilde\chi_{2N-n}(m)\bigr\} -\frac12(m_0+S) ,
\end{align}
where we define the tropical characters of the flavor group by
\begin{align}
 \tilde\chi_k(m)
 &=\max_{1\leq f_1<\cdots<f_k\leq2N}
       \sum_{i=1}^{k}m_{f_i},
 \qquad 1\leq k\leq2N .
 \label{eq:tropical-flavor-characters}
\end{align}
Here $\tilde\chi_0(m)=0$ and $\tilde\chi_{2N}(m)=S$.
When no argument is shown, $\tilde\chi_k$ denotes
$\tilde\chi_k(m)$.

The tropical characters introduced here are invariant under flavor permutations and satisfy
\begin{align}
 2\tilde\chi_k-\tilde\chi_{k-1}-\tilde\chi_{k+1}\geq0,
 \qquad 1\leq k\leq2N-1 .
 \label{eq:character-concavity}
\end{align}
This follows immediately from the observation that $\tilde\chi_k-\tilde\chi_{k-1}$ is the $k$-th largest flavor mass, counted with multiplicity.

We also rewrite $P_1(v)$ as 
\begin{align} \label{eq:full-face-functions}
P_1(v)
 &=\max_{0\leq n \leq N} \bigl\{ nv+\phi_{N-n}\bigr\} ,
\end{align}
where we define
\begin{align} \label{eq:coulomb-coordinates}
 &\phi_\ell=d_{1,N-\ell} \qquad (0 \le \ell \le N).
\end{align}
In particular, this definition means
\begin{align}\label{eq:def-phi0-N}
\phi_0 = d_{1,N} = \max \left\{ 0, -\frac12 (m_0+S) \right\}, 
\cr
\phi_N = d_{1,0} = \max \left\{ 0, -\frac12 (m_0-S) \right\},
\end{align}
which is obtained by taking the tropical limit of \eqref{eq:boundary-coefficients}.
The remaining $N-1$ variables $\phi_\ell$ ($1 \le \ell \le N-1$) are Coulomb moduli, on which we impose conditions in the next subsection.

\subsection{Physical Coulomb moduli}
\label{sec:physical}

In this subsection, we find physical Coulomb moduli by imposing the conditions \eqref{eq:physical-segment} and \eqref{eq:physical-triangle} on all the possible combinations. 

\begin{figure}[htbp]
\centering
\begin{tikzpicture}[
  x=.60cm,y=.32cm,
  line cap=round,line join=round,
  boundary/.style={
    black,line width=.65pt
  },
  continuation/.style={
    black,line width=.65pt,
    dash pattern=on .3pt off 2.3pt
  },
  coordinate label/.style={
    font=\fontsize{7}{8.5}\selectfont,
    inner sep=2pt
  },
  base label/.style={
    font=\fontsize{7}{8.5}\selectfont,
    anchor=north,inner sep=1.5pt,yshift=-2pt
  },
  selected label/.style={
    font=\fontsize{7}{8.5}\selectfont,
    text=red!80!black,anchor=west,inner sep=1pt
  },
  marked label/.style={
    font=\fontsize{7}{8.5}\selectfont,
    text=red!80!black,anchor=west,inner sep=1pt
  },
  blue arrow/.style={
    blue,line width=.75pt,
    -{Triangle[length=1.1mm,width=.8mm]},
    shorten <=1.95pt,shorten >=1.95pt
  },
  blue triangle/.style={
    blue,line width=.75pt
  }
]

\def\shownN{12}

\foreach \panel/\offset in {1/0,2/6,3/12,4/18}{
  \begin{scope}[shift={(\offset,0)}]

    \coordinate (O\panel) at (0,0);
    \coordinate (T\panel) at (0,{2*\shownN});
    \coordinate (M\panel) at (1,\shownN);
    \coordinate (R\panel) at (2,0);
    \coordinate (P\panel) at (1,4);

    \draw[boundary]
      (T\panel)--(R\panel)--(O\panel);

    \draw[boundary]
      (0,0)--(0,1.3);
    \draw[continuation]
      (0,1.3)--(0,2.7);
    \draw[boundary]
      (0,2.7)--(0,5.3);
    \draw[continuation]
      (0,5.3)--(0,6.7);
    \draw[boundary]
      (0,6.7)--(0,9.3);
    \draw[continuation]
      (0,9.3)--(0,10.7);
    \draw[boundary]
      (0,10.7)--(0,{\shownN+.3});
    \draw[continuation]
      (0,{\shownN+.3})--(0,{2*\shownN-1.3});
    \draw[boundary]
      (0,{2*\shownN-1.3})--(T\panel);

    \ifnum\panel=1
      \draw[blue arrow] (P\panel)--(1,5);
      \draw[blue arrow] (P\panel)--(1,3);
    \fi

    \ifnum\panel=2
      \draw[blue arrow] (P\panel)--(0,8);
      \draw[blue arrow] (P\panel)--(2,0);
    \fi

    \ifnum\panel=3
      \draw[blue triangle]
        (0,7)--(1,5)--(2,0)--cycle;
    \fi

    \ifnum\panel=4
      \draw[blue triangle]
        (0,9)--(1,3)--(2,0)--cycle;
    \fi

    \foreach \height in {
      0,1,3,4,5,7,8,9,11,\shownN,
      {2*\shownN-1},{2*\shownN}
    }{
      \fill (0,{\height}) circle[radius=1.25pt];
    }

    \foreach \height in {0,1,3,5,7,8,9,11,\shownN}{
      \fill (1,\height) circle[radius=1.25pt];
    }

    \fill (2,0) circle[radius=1.25pt];

    \foreach \height in {2,6,10}{
      \foreach \shift in {-.36,0,.36}{
        \fill[black]
          (1,{\height+\shift}) circle[radius=.40pt];
      }
    }

    \fill[red!80!black]
      (P\panel) circle[radius=1.8pt];

    \ifnum\panel=1
      \fill[red!80!black]
        (1,5) circle[radius=1.8pt];
      \fill[red!80!black]
        (1,3) circle[radius=1.8pt];

      \node[marked label]
        at (2.25,5) {$P+e\,(1,n+1)$};
      \node[marked label]
        at (2.25,3) {$P-e\,(1,n-1)$};
    \fi

    \ifnum\panel=2
      \fill[red!80!black]
        (0,8) circle[radius=1.8pt];
      \fill[red!80!black]
        (2,0) circle[radius=1.8pt];

      \node[marked label,anchor=east]
        at (-.25,8) {$P+e\,(0,2n)$};
      \node[marked label]
        at (2.25,.45) {$P-e$};
    \fi

    \ifnum\panel=3
      \fill[red!80!black]
        (0,7) circle[radius=1.8pt];
      \fill[red!80!black]
        (1,5) circle[radius=1.8pt];
      \fill[red!80!black]
        (2,0) circle[radius=1.8pt];

      \node[marked label,anchor=east]
        at (-.25,7) {$P_1(0,2n-1)$};
      \node[marked label]
        at (2.25,5) {$P_2(1,n+1)$};
      \node[marked label]
        at (2.25,.45) {$P_3$};
    \fi

    \ifnum\panel=4
      \fill[red!80!black]
        (0,9) circle[radius=1.8pt];
      \fill[red!80!black]
        (1,3) circle[radius=1.8pt];
      \fill[red!80!black]
        (2,0) circle[radius=1.8pt];

      \node[marked label,anchor=east]
        at (-.25,9) {$P_1(0,2n+1)$};
      \node[marked label]
        at (2.25,3) {$P_2(1,n-1)$};
      \node[marked label]
        at (2.25,.45) {$P_3$};
    \fi

    \node[coordinate label,anchor=south]
      at (0,{2*\shownN+.15}) {$(0,2N)$};

    \node[coordinate label,anchor=west]
      at (1.35,\shownN) {$(1,N)$};

    \node[selected label]
      at (2.25,4) {$P(1,n)$};

    \node[base label] at (0,0) {$(0,0)$};
    \node[base label] at (1,0) {$(1,0)$};

    \ifnum\panel=1
      \node[base label] at (2,0) {$(2,0)$};
    \else
      \node[base label,text=red!80!black]
        at (2,0) {$(2,0)$};
    \fi

  \end{scope}
}
\end{tikzpicture}
\caption{The lattice configurations defining the physical Coulomb-moduli conditions.}
\label{fig:physCB-cond}
\end{figure}
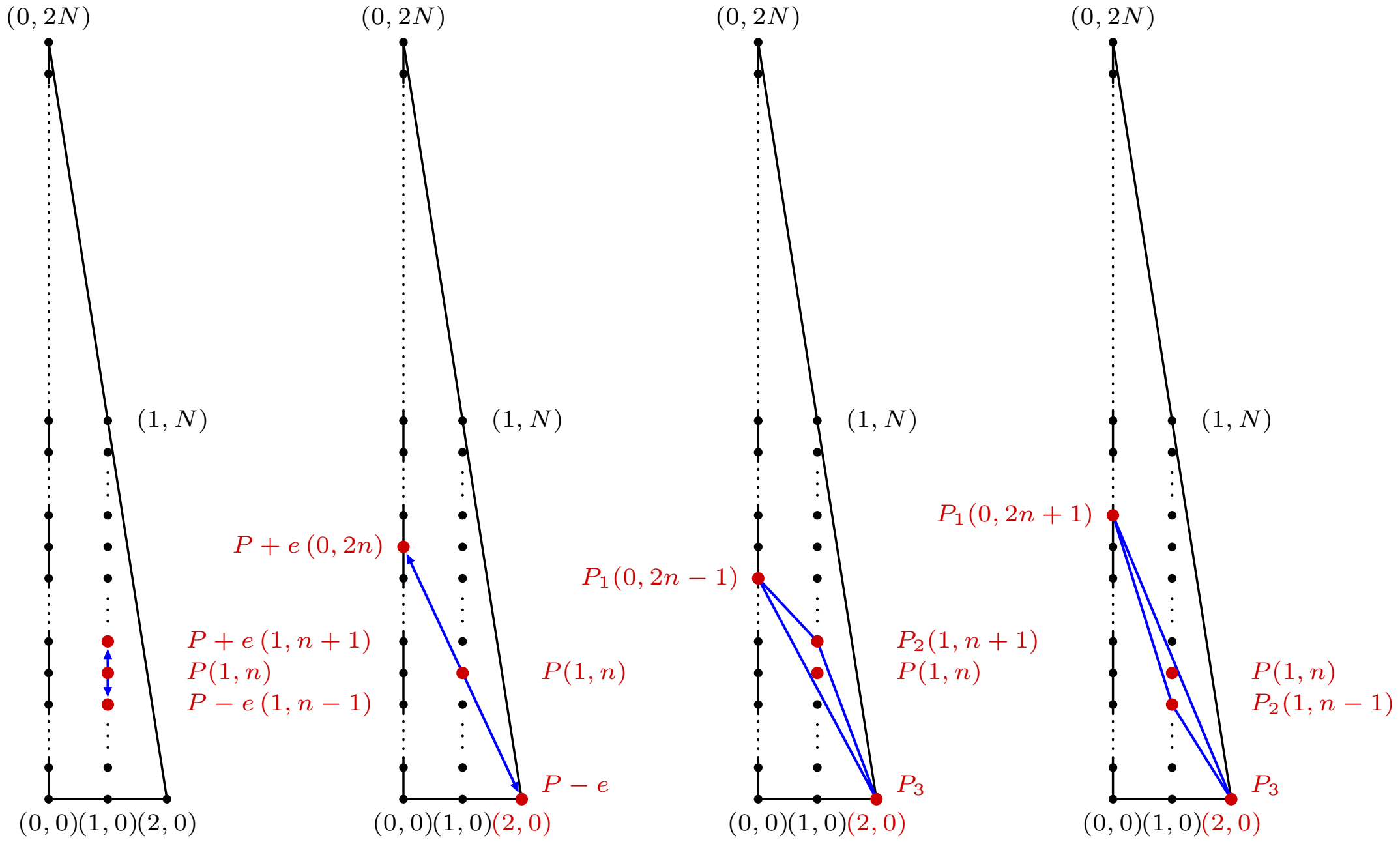

If we fix an internal point%
\footnote{For boundary lattice points, \eqref{eq:physical-segment} follows directly from \eqref{eq:character-concavity} and \eqref{eq:def-phi0-N}, while \eqref{eq:physical-triangle} does not apply since no boundary point can lie in the interior of a triangle contained in the Newton polygon. Thus, the boundary assumption in footnote~\ref{footnote:assumption} is satisfied.}
$P=(1,n)$ ($n=1,2,\cdots, N-1$), all possible primitive vectors $e$ such that both $P+e$ and $P-e$ are included in the Newton polygon are $e = \pm (0,1)$ or $e = \pm (1,-n)$, as depicted in the left half in figure \ref{fig:physCB-cond}. The right half of figure~\ref{fig:physCB-cond} shows all admissible triangles whose lattice points consist precisely of their three vertices and the interior point $P$.

Writing the corresponding conditions, we find
\begin{align}\label{eq:4cond-from-fig}
2d_{1,n} &\ge d_{1,n-1}+d_{1,n+1},
\cr
2d_{1,n} &\ge d_{2,0}+d_{0,2n},
\cr
3d_{1,n} &\ge d_{0,2n-1} + d_{1,n+1} + d_{2,0},
\cr
3d_{1,n} &\ge d_{0,2n+1} + d_{1,n-1} + d_{2,0}.
\end{align}
The physical Coulomb moduli are given by imposing all these inequalities for $1\leq n\leq N-1$. 
Here, the coefficients that appear in the above can be written explicitly as 
\begin{align}\label{eq:d210i}
d_{2,0} = 0,
\qquad
d_{1,n} = \phi_{N-n},
\qquad
d_{0,n} = -\frac12(m_0+S)+\tilde{\chi}_{2N-n},
\end{align}
which can be read off from \eqref{eq:transformed-tropical}, \eqref{eq:coulomb-coordinates} and \eqref{eq:exterior-columns}, respectively.
By substituting \eqref{eq:d210i} into \eqref{eq:4cond-from-fig} and by relabeling $\ell=N-n$, we find
\begin{align}
2 \phi_{\ell} &\ge \phi_{\ell+1} + \phi_{\ell-1},
\label{eq:phys-CB-SUN-1}
\\
2 \phi_{\ell} &\ge -\frac12 (m_0+S) + \tilde{\chi}_{2\ell},
\label{eq:phys-CB-SUN-2}
\\
3 \phi_{\ell} &\ge -\frac12 (m_0+S) + \tilde{\chi}_{2\ell+1} + \phi_{\ell-1},
\label{eq:phys-CB-SUN-3}
\\
3 \phi_{\ell} &\ge -\frac12 (m_0+S) + \tilde{\chi}_{2\ell-1} + \phi_{\ell+1}.
\label{eq:phys-CB-SUN-4}
\end{align}

\subsubsection*{Local structure}
Here, we focus on the last two conditions \eqref{eq:phys-CB-SUN-3} and \eqref{eq:phys-CB-SUN-4}. In order to see the local structure generating these inequalities, we consider the dual brane webs to the triangles $P_1 P_2 P_3$ depicted in the two rightmost panels of figure \ref{fig:physCB-cond}. 

\begin{figure}
    \centering
    \begin{tikzpicture}[
  x=.92cm,y=1.725cm,
  line cap=round,line join=round,
  lattice/.style={draw=black!27,line width=.65pt},
  web/.style={black,line width=.9pt},
  root/.style={red!80!black,line width=1.20pt},
  guide/.style={
    black!65,line width=.5pt,
    dash pattern=on 2.6pt off 2.1pt
  },
  every node/.style={font=\small,inner sep=2pt}
]
\foreach \panel/\offset/\rise/\px/\py/\firstrow/\secondrow in
  {1/0/0/3.42/.93/7/5,2/7.75/.30/.86/.068/9/3}{
  \begin{scope}[shift={(\offset,\rise)}]

    \begin{scope}[
      shift={(\px,\py)},
      x=.60cm,y=.32cm,
      shift={(-1,-4)}
    ]
      \coordinate (P)  at (1,4);
      \coordinate (P1) at (0,\firstrow);
      \coordinate (P2) at (1,\secondrow);
      \coordinate (P3) at (2,0);

      \draw[lattice] (P1)--(P2)--(P3)--cycle;

      \foreach \vertex in {P1,P2,P3}{
        \draw[lattice] (P)--(\vertex);
      }

      \foreach \vertex in {P1,P2,P3,P}{
        \fill[black!42] (\vertex) circle[radius=1.50pt];
      }
    \end{scope}

    \ifnum\panel=1
      \coordinate (L) at (3,1);
      \coordinate (R) at (4,1);
      \coordinate (V) at (0,0);

      \draw[web]
        (L)--++(1.12,.56)
        (R)--++(1.30,.26)
        (V)--++(-1.26,-.36);

      \draw[guide] (V)--++(1.15,0)
        node[right,red!80!black] {$r_2^{(\ell)}$};

      \draw[guide] (R)--++(.90,0)
        node[right,red!80!black] {$\tilde a_\ell$};
    \else
      \coordinate (L) at (0,0);
      \coordinate (R) at (1,0);
      \coordinate (V) at (5,1);

      \draw[web]
        (L)--++(-1.20,-.20)
        (R)--++(-1.14,-.38)
        (V)--++(1.17,.26);

      \draw[guide] (V)--++(1.0,0)
        node[right,red!80!black] {$r_1^{(\ell)}$};

      \draw[guide] (R)--++(.90,0)
        node[right,red!80!black] {$\tilde a_{\ell+1}$};
    \fi

    \draw[web] (L)--(V)--(R);
    \draw[root] (L)--(R);

    \fill[red!80!black]
      (V) circle[radius=1.55pt];

    \fill[red!80!black]
      (L) circle[radius=1.06pt]
      (R) circle[radius=1.06pt];

  \end{scope}
}
\end{tikzpicture}
\caption{Local structures related to the physical Coulomb moduli conditions.}
\label{fig:local}
\end{figure}
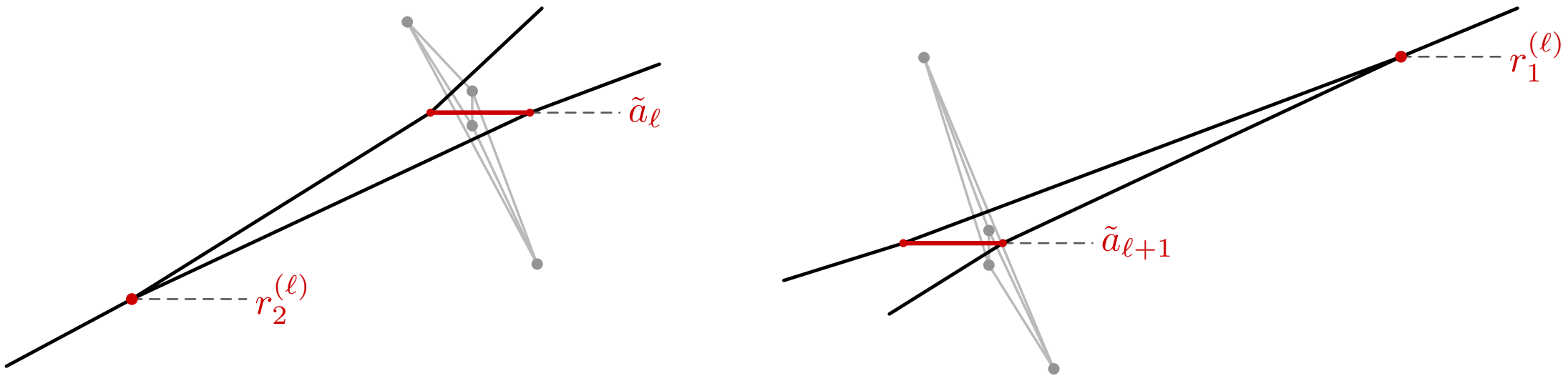

Here, we consider only the four monomials corresponding to the three vertices of each triangle and its interior lattice point. As depicted in figure~\ref{fig:local}, the region where the interior monomial attains the maximum is triangular. The range of the $v$-coordinate for each region is $r_2^{(\ell)} \le v \le \tilde{a}_{\ell}$ and $\tilde{a}_{\ell+1} \le v \le r_1^{(\ell)}$, respectively. Here, we define
\begin{align} \label{eq:coefficient-differences}
 \tilde a_I=\phi_I-\phi_{I-1},\qquad 1\leq I\leq N
\end{align}
and
\begin{align}\label{eq:def-r12}
r_1^{(\ell)}&:=2\phi_\ell - \tilde{\chi}_{2\ell-1} + \frac{1}{2}(m_0+S),
\cr
r_2^{(\ell)} &:= \tilde{\chi}_{2\ell+1} - 2\phi_\ell  - \frac{1}{2}(m_0+S).
\end{align}

In terms of these, the conditions \eqref{eq:phys-CB-SUN-3} and \eqref{eq:phys-CB-SUN-4} are rewritten as
\begin{align}
 r_1^{(\ell)}\geq\tilde a_{\ell+1},\qquad
 r_2^{(\ell)}\leq\tilde a_\ell.
 \label{eq:physical-root-bounds}
\end{align}
These inequalities are precisely the conditions for the two local regions in figure~\ref{fig:local} to be nonempty.

\subsection{Factorization of tropical polynomials}
\label{sec:three-column-factorization}

Following the discussion in section \ref{eq:fac-trop}, we introduce $\tilde{P}_k(v)$ defined in \eqref{eq:Ptilde} as
\begin{align}
\tilde P_0=P_0,\qquad
\tilde P_1=\max\left\{P_1,\frac{P_0}{2}\right\},\qquad
\tilde P_2=0
\end{align}
and rewrite the tropical polynomial \eqref{eq:transformed-tropical} as
\begin{align} \label{eq:trop-poly-modif}
 f(s,v) =\max\bigl\{2s + \tilde{P}_2(v), s + \tilde{P}_1(v), \tilde{P}_0(v)\bigr\}.
\end{align}

The two roots in $s$ are therefore
\begin{align}
s_-(v)
& = \tilde{P}_0(v) - \tilde{P}_1(v)
  = P_0(v) -\max\left\{P_1(v),\frac{P_0(v)}2\right\},\notag\\
s_+(v)
& = \tilde{P}_1(v) - \tilde{P}_2(v)
=\max\left\{P_1(v),\frac{P_0(v)}2\right\},
 \label{eq:three-column-s-roots}
\end{align}
where $s_-(v) \le s_+(v)$ is satisfied for all $v$.
When $2P_1\geq P_0$, the roots are
$s_+=P_1$ and $s_-=P_0-P_1$.
When this inequality is reversed, they coincide at
$P_0/2$. 
The factorization of the tropical polynomial \eqref{eq:trop-poly-modif} in $s$ is written using these by
\begin{align}
 f(s,v)=\max\bigl\{s,s_-(v)\bigr\}
             +\max\bigl\{s,s_+(v)\bigr\}.
\end{align}

Here, we also discuss the factorization of the tropical polynomial $P_1(v)$ using $\tilde a_I=\phi_I-\phi_{I-1}$ in \eqref{eq:coefficient-differences}. 
In particular, 
\begin{align}
&\tilde a_1=\phi_1-\phi_0
= \phi_1 - \max \left\{ 0, -\frac12 (m_0+S) \right\} ,
\cr
&\tilde a_{N}=\phi_N-\phi_{N-1}
= \max \left\{ 0, -\frac12 (m_0-S) \right\} - \phi_{N-1} .
\end{align}
These definitions imply that 
\begin{align}\label{eq:phi-at}
\phi_\ell = \phi_0 + \sum_{I=1}^\ell \tilde{a}_I,
\qquad 1\leq \ell \leq N.
\end{align}
From the inequality in \eqref{eq:phys-CB-SUN-1}, we find
\begin{align}\label{eq:order-atilde}
\tilde a_1\geq\cdots\geq\tilde a_N.
\end{align}

Factorizing $P_1(v)$ using \eqref{eq:column-root-factorization}, we find that its tropical roots are precisely the coefficient differences $\tilde a_I$. Indeed,
\begin{align} \label{eq:middle-column}
 P_1(v)
 =\max_{0\leq n \leq N}\bigl\{nv+\phi_{N-n}\bigr\}
 =\phi_0+\sum_{I=1}^{N}\max\{v,\tilde a_I\}.
\end{align}

\subsubsection*{Electric periods and tropical roots}
\label{sec:electric-cycle-interpretation}

Here, we comment on the distinction between $\tilde a_I$ and $a_I$, the latter of which are defined by the tropical limit of the A-cycle integrals of the Seiberg--Witten 1-form as in \eqref{eq:period-normalization}. They coincide for $I=2,\ldots,N-1$, but may differ at the two endpoints $I=1,N$. For $m_0\geq |S|$, including the weak-coupling region, they also coincide at the endpoints:
\begin{align}\label{eq:weak-a}
&\tilde a_1 = a_1 = \phi_1,
\qquad
\tilde a_N = a_N = -\phi_{N-1}
\qquad (m_0\geq |S|).
\end{align}
However, for $m_0<|S|$, they differ at one or both endpoints. For arbitrary $m_0$, the tropical roots are given by \eqref{eq:coefficient-differences}, namely,
\begin{align}\label{eq:atilde-m0-arb}
\tilde a_1 = \phi_1-\phi_0,
\qquad
\tilde a_I=\phi_I-\phi_{I-1}\quad(2\leq I\leq N-1),
\qquad
\tilde a_N = \phi_N-\phi_{N-1}.
\end{align}
In contrast, as we show in appendix~\ref{app:electric-periods} by evaluating the A-cycle integrals, the relations between $a_I$ and $\phi_\ell$ at weak coupling continue to hold throughout the physical parameter region. Namely,
\begin{align}\label{eq:a-m0-arb}
a_1 = \phi_1,
\qquad
a_I=\phi_I-\phi_{I-1}\quad(2\leq I\leq N-1),
\qquad
a_N = -\phi_{N-1}.
\end{align}
Since $a_1-\tilde a_1=\phi_0\geq0$ and $\tilde a_N-a_N=\phi_N\geq0$ by \eqref{eq:def-phi0-N}, the ordering \eqref{eq:order-atilde} implies
\begin{align}\label{eq:ordering}
a_1 \ge \cdots \ge a_N.
\end{align}
Moreover, the $a_I$ are traceless, whereas the $\tilde a_I$ need not be:
\begin{align}
\sum_{I=1}^N a_I =0,\qquad
\sum_{I=1}^N \tilde a_I = -\phi_0+\phi_N.
\end{align}

\subsection{Face area and prepotential}
\label{sec:areas}

We now compute the area of the $\ell$-th face from the top, which we denote as $\mathsf{Area}_\ell$ ($\ell=1,\cdots, N-1$). As discussed in \eqref{eq:method-face-area}, it is given by
\begin{align} \label{eq:geometric-area}
\mathsf{Area}_\ell
 = \int_{\tilde a_{\ell+1}}^{\tilde a_\ell} \Delta(v) dv,
\qquad
\Delta(v) = \max\bigl\{2P_1(v),P_0(v)\bigr\} - P_0(v) .
\end{align}

\subsubsection*{Simplifying the integrand}

The integrand of \eqref{eq:geometric-area} can be simplified from the fact that the integral region is 
\begin{align}\label{eq:v-range}
\tilde a_{\ell+1}\leq v\leq\tilde a_\ell.
\end{align}
First, $P_1(v)$ in \eqref{eq:middle-column} reduces to
\begin{align}
 P_1(v)&=(N-\ell)v+\phi_\ell,
\end{align}
where we use \eqref{eq:phi-at}.
Then, with this expression, the first term in the integrand can be written as follows
\begin{align}\label{eq:1st-term}
\max\bigl\{2P_1(v),P_0(v)\bigr\}
= \max \left\{ 2P_1(v) ,
\max_{0\leq k\leq2N}\bigl\{(2N-k)v+\tilde\chi_{k} -\frac12(m_0+S) \bigr\} 
\right\},
\end{align}
where we replaced $n$ by $2N-k$ in $P_0(v)$ in \eqref{eq:exterior-columns}. 
In the following, we show that most of the terms labeled by $k$ in \eqref{eq:1st-term} cannot exceed $2P_1(v)$. 

For an even mass index $k=2\ell'$, $1 \leq \ell'\leq N-1$, direct subtraction gives
\begin{align}
&2P_1(v)-
 \left[(2N-2\ell')v+\tilde\chi_{2\ell'}-\frac12(m_0+S)\right]
 \notag\\
&\quad=
\begin{cases}
 2\phi_{\ell'}-\tilde\chi_{2\ell'}+\frac12(m_0+S)
       +2\displaystyle\sum_{I=\ell'+1}^{\ell}(\tilde a_I-v),&\ell'\leq \ell,\\[2mm]
 2\phi_{\ell'}-\tilde\chi_{2\ell'}+\frac12(m_0+S)
       +2\displaystyle\sum_{I=\ell+1}^{\ell'}(v-\tilde a_I),&\ell'\geq \ell .
\end{cases}
 \label{eq:even-elimination}
\end{align}
Both sums are nonnegative by the ordering of $\tilde{a}_I$ \eqref{eq:order-atilde} and the range of $v$ \eqref{eq:v-range}, and the first three terms are together nonnegative by one of the physical Coulomb moduli conditions 
\eqref{eq:phys-CB-SUN-2}. At $\ell'=0$ and $\ell'=N$, the boundary
coefficients must instead be kept explicitly:
\begin{align}
 &2P_1(v)-\left[2Nv-\frac12(m_0+S)\right]
 =\frac12|m_0+S|+2\sum_{I=1}^{\ell}(\tilde a_I-v)\geq0,
 \notag\\
 &2P_1(v)-\left[S-\frac12(m_0+S)\right]
 =\frac12|m_0-S|+2\sum_{I=\ell+1}^{N}(v-\tilde a_I)\geq0.
 \label{eq:outer-brackets}
\end{align}
Thus none of the even-index mass terms changes the maximum
with $2P_1(v)$.

For an odd mass index $k=2\ell'+1$ with $\ell+1 \le \ell' \le N-1$,
\begin{align}
&2P_1(v)-
 \left[(2N-2\ell'-1)v+\tilde\chi_{2\ell'+1}-\frac12(m_0+S)\right]
 \notag\\
&=\left[3\phi_{\ell'}-\phi_{\ell'-1} -\tilde\chi_{2\ell'+1}
                    +\frac12(m_0+S)\right]
  +(v-\tilde a_{\ell'})+2\sum_{I=\ell+1}^{\ell'}(v-\tilde a_I)\geq0.
 \label{eq:odd-upper-propagation}
\end{align}
The first term is non-negative due to one of the physical Coulomb moduli conditions \eqref{eq:phys-CB-SUN-3} while the other terms are non-negative due to the ordering of $\tilde{a}_I$ \eqref{eq:order-atilde} and the range of $v$ \eqref{eq:v-range}.
Similarly, for $0 \le \ell'\le \ell-2$, the corresponding subtraction is
\begin{align}
&2P_1(v)-
 \left[(2N-1-2\ell')v+\tilde\chi_{2\ell'+1}-\frac12(m_0+S)\right]
 \notag\\
&=\left[3\phi_{\ell'+1}-\phi_{\ell'+2}
             -\tilde\chi_{2\ell'+1}+\frac12(m_0+S)\right]
  +(\tilde a_{\ell'+2}-v)+2\sum_{I=\ell'+2}^{\ell}(\tilde a_I-v)\geq0 .
 \label{eq:odd-lower-propagation}
\end{align}
The first term is non-negative due to one of the physical Coulomb moduli conditions \eqref{eq:phys-CB-SUN-4} while the other terms are non-negative due to the ordering of $\tilde{a}_I$ \eqref{eq:order-atilde} and the range of $v$ \eqref{eq:v-range}.
Thus, for a fixed $\ell$, the odd term with index $k=2\ell'+1$ can affect the value of the maximum only if $\ell'=\ell$ or $\ell'=\ell-1$.

After eliminating the mass terms as above, only three contributions remain in the maximum:
\begin{align} \label{eq:three-contributions}
\max\{2P_1,P_0\}
&=\max\left\{\begin{aligned}
 &(2N-2\ell)v+2\phi_\ell,\\
 &(2N-2\ell+1)v+\tilde\chi_{2\ell-1}-\frac12(m_0+S),\\
 &(2N-2\ell-1)v+\tilde\chi_{2\ell+1}-\frac12(m_0+S)
 \end{aligned}\right\}
\cr
& = (2N-2\ell-1)v+\tilde\chi_{2\ell-1}-\frac12(m_0+S)
\cr
& \qquad + \max \{ 2v, v+r_1^{(\ell)} , r_1^{(\ell)} + r_2^{(\ell)}\},
\end{align}
where we use the notation \eqref{eq:def-r12}.
Since
\begin{align}
r_1^{(\ell)}-r_2^{(\ell)}
=2 \left( 2\phi_\ell+\frac12(m_0+S)-\tilde\chi_{2\ell}
\right)
 +(2\tilde\chi_{2\ell}-\tilde\chi_{2\ell-1}-\tilde\chi_{2\ell+1})  \ge 0
\end{align}
due to \eqref{eq:phys-CB-SUN-2} and  \eqref{eq:character-concavity}, 
we can factorize \eqref{eq:three-contributions} as
\begin{align}
 \max\{2P_1,P_0\}
 =(2N-2\ell-1)v+\tilde\chi_{2\ell-1}-\frac12(m_0+S)+\max\{v,r_1^{(\ell)}\}+\max\{v,r_2^{(\ell)}\}.
 \label{eq:factorized-maximum}
\end{align}
All in all, the integrand in \eqref{eq:geometric-area} gives
\begin{align}\label{eq:integrand-simp}
\Delta(v) ={}&(2N-2\ell-1)v+\tilde\chi_{2\ell-1}
+\max\{v,r_1^{(\ell)}\}+\max\{v,r_2^{(\ell)}\}
- \sum_{f=1}^{2N}\max\{v,m_f\},
\end{align}
where we use the factorized expression \eqref{eq:P0-factorized} for $P_0(v)$.

\subsubsection*{Evaluating the area integral}

Now, we compute the area \eqref{eq:geometric-area} with the simplified expression for the integrand \eqref{eq:integrand-simp}. Using the integral formula \eqref{eq:second-formula}, we compute
\begin{align} \label{eq:integrate-each-maximum}
& \int_{\tilde a_{\ell+1}}^{\tilde a_\ell}\max\{v,r_i^{(\ell)}\}\,dv
 =r_i^{(\ell)}(\tilde a_\ell-\tilde a_{\ell+1})
 +\frac12\left[
 \relu{r_i^{(\ell)}-\tilde a_\ell}^2
                 -\relu{r_i^{(\ell)}-\tilde a_{\ell+1}}^2\right],
\cr               
& \int_{\tilde a_{\ell+1}}^{\tilde a_\ell} \max\{v,m_f \}\,dv
 = m_f (\tilde a_\ell-\tilde a_{\ell+1})
 +\frac12 \left[
 \relu{m_f-\tilde a_\ell}^2
                 -\relu{m_f-\tilde a_{\ell+1}}^2\right].
\end{align}
Thus, we find the area
\begin{align}
 \mathsf{Area}_\ell={}&
 \frac{2N-2\ell-1}{2}(\tilde a_\ell^2-\tilde a_{\ell+1}^2)
 +(\tilde\chi_{2\ell+1}-S)(\tilde a_\ell-\tilde a_{\ell+1})
 \notag\\
 &+\frac12\sum_{i=1}^{2}
 \left(\relu{r_i^{(\ell)}-\tilde a_\ell}^2
             -\relu{r_i^{(\ell)}-\tilde a_{\ell+1}}^2\right)
 \notag\\
 &-\frac12\sum_{f=1}^{2N}
 \left(\relu{m_f-\tilde a_\ell}^2
             -\relu{m_f-\tilde a_{\ell+1}}^2\right) ,
 \label{eq:area-before-rearrangement}
\end{align}
where we used $r_1^{(\ell)}+r_2^{(\ell)}=\tilde\chi_{2\ell+1}-\tilde\chi_{2\ell-1}$ from the definition \eqref{eq:def-r12} and 
$S = \sum_{f=1}^{2N} m_f$ as defined in \eqref{eq:def-S}.

Using the physical Coulomb moduli conditions \eqref{eq:physical-root-bounds} leading to $\relu{r_1^{(\ell)}-\tilde a_{\ell+1}}=0$ and $\relu{r_2^{(\ell)}-\tilde a_\ell}=r_2^{(\ell)}-\tilde a_\ell$, together with the identity $\relu{x}^2 = x^2 - \relu{-x}^2$, the result simplifies to
\begin{align}\label{eq:AreaJ}
\mathsf{Area}_\ell={}&(\tilde a_\ell-\tilde a_{\ell+1})
 \left[2\phi_\ell+\frac12(m_0+S)-\ell(\tilde a_\ell+\tilde a_{\ell+1})\right]
\cr
&+\frac12\relu{r_1^{(\ell)}-\tilde a_\ell}^2
 +\frac12\relu{\tilde a_{\ell+1}-r_2^{(\ell)}}^2
\cr
&+\frac12\sum_{f=1}^{2N}
 \left(\relu{\tilde a_\ell-m_f}^2-\relu{\tilde a_{\ell+1}-m_f}^2\right).
\end{align}

\subsubsection*{Deriving the prepotential by integrating the areas}
\label{sec:integration}
Since the $\ell$-th area is the derivative of the prepotential with respect to $\phi_\ell$ as in \eqref{eq:area-pde}, we find
\begin{align}
\frac{\partial \mathcal{F}}{\partial \phi_\ell}
={}&(2 \phi_\ell - \phi_{\ell-1} - \phi_{\ell+1})
 \left[2\phi_\ell+\ell(\phi_{\ell-1} - \phi_{\ell+1}) +\frac12(m_0+S)\right]
\cr
&+\frac12\relu{\phi_{\ell-1}+\phi_\ell+\frac12(m_0+S)-\tilde\chi_{2\ell-1}}^2
\cr
&
 +\frac12\relu{
\phi_\ell+\phi_{\ell+1}+\frac12(m_0+S)-\tilde\chi_{2\ell+1} 
 }^2
\cr
&+\frac12\sum_{f=1}^{2N}
 \left(\relu{\phi_\ell - \phi_{\ell-1} - m_f}^2
 -\relu{\phi_{\ell+1}-\phi_\ell-m_f}^2\right),
\end{align}
where we rewrite \eqref{eq:AreaJ} in terms of the coefficients $\phi_{\ell-1}$, $\phi_\ell$ and $\phi_{\ell+1}$. 
Integrating this in terms of $\phi_\ell$, we find 
\begin{align}
\mathcal F={}&
 \frac43\phi_\ell^3
 +(\ell-1)\phi_\ell^2\phi_{\ell-1}
 -(\ell+1)\phi_\ell^2\phi_{\ell+1}
 -\ell\phi_\ell\phi_{\ell-1}^2
 +\ell\phi_\ell\phi_{\ell+1}^2
 \notag\\
&
 +\frac12(m_0+S)
 \left[\phi_\ell^2-\phi_\ell(\phi_{\ell-1}+\phi_{\ell+1})\right]
 \notag\\
&+\frac16
 \relu{\phi_{\ell-1}+\phi_\ell+\frac12(m_0+S)
       -\tilde\chi_{2\ell-1}}^3
 \notag\\
&+\frac16
 \relu{\phi_\ell+\phi_{\ell+1}+\frac12(m_0+S)
       -\tilde\chi_{2\ell+1}}^3
 \notag\\
&+\frac16\sum_{f=1}^{2N}
 \left(
 \relu{\phi_\ell-\phi_{\ell-1}-m_f}^3
 +\relu{\phi_{\ell+1}-\phi_\ell-m_f}^3
 \right)
 \notag\\
&+\mathcal C_\ell
 (\phi_1,\ldots,\phi_{\ell-1},
  \phi_{\ell+1},\ldots,\phi_{N-1}),
\end{align}
where we have used $\int\relu{x}^2dx=\relu{x}^3/3$. 
Here, the integration constant $\mathcal{C}_\ell$ can depend on $\phi_{\ell'}$ ($\ell' \neq \ell$). In order for this expression to hold consistently for $\ell=1,2,\cdots, N-1$, we finally find that the complete prepotential should be of the form
\begin{align}
\mathcal F={}&
 \frac43\sum_{\ell=1}^{N-1}\phi_\ell^3
 +\sum_{\ell=1}^{N}
 \left[(\ell-1)\phi_\ell^2\phi_{\ell-1}-\ell\phi_\ell\phi_{\ell-1}^2\right]\notag\\
 &+\frac14(m_0+S)\sum_{I=1}^{N} (\phi_I-\phi_{I-1})^2
 +\frac16 \sum_{I=1}^{N}\sum_{f=1}^{2N}\relu{\phi_I-\phi_{I-1}-m_f}^3
 \notag\\
 &+\frac16 \sum_{\ell=0}^{N-1}
 \relu{\phi_\ell+\phi_{\ell+1}+\frac12(m_0+S)-\tilde\chi_{2\ell+1}}^3 ,
 \label{eq:original-primitive}
\end{align}
up to a constant that does not depend on any of $\phi_\ell$.

\subsection{The prepotential in invariant Coulomb coordinates}
\label{sec:invariant-coordinates}
We rewrite \eqref{eq:original-primitive} in the variables of \cite{Mignosa:2023bbt} with a minor modification, which are given by
\begin{align}
 z&=\frac14(m_0+S),\qquad s=\frac14(m_0-S),\qquad
 y_f=m_f-\frac{S}{2N},\notag\\
 \Phi_\ell&=\phi_\ell+\frac{N-\ell}{N}z+\frac{\ell}{N}s,
 \qquad 0\leq \ell\leq N .
 \label{eq:invariant-parameters}
\end{align}
These parametrizations are useful to manifest the Weyl symmetry of the expected global symmetry SU($2N$) $\times$ SU($2$) $\times$ SU($2$) at the UV fixed point. The $y_f$ are traceless mass parameters for SU($2N$), while $z$ and $s$ are mass parameters for the two SU($2$) factors.  
For $1\leq \ell\leq N-1$, $\Phi_\ell$ are the invariant Coulomb
moduli \cite{Mitev:2014jza}, which are invariant under the global symmetry transformations. For $\ell=0,N$, they give
\begin{align}
 \Phi_0=\phi_0+z=|z|,\qquad
 \Phi_{N}=\phi_N+s=|s|.
 \label{eq:invariant-endpoints}
\end{align}
These endpoints are fixed mass-dependent coefficients, not
additional Coulomb moduli. In particular, they are not set to zero.

The mass change of variables gives
\begin{align}
 m_f=y_f+\frac{z-s}{N},\qquad \sum_{f=1}^{2N}y_f=0 .
 \label{eq:invariant-masses}
\end{align}
Using the same character notation for the shifted masses, define
\begin{align}
 \tilde\chi_k(y)
 &=\max_{1\leq f_1<\cdots<f_k\leq2N}
       \sum_{i=1}^{k}y_{f_i},
 \qquad 1\leq k\leq2N,
 \label{eq:invariant-flavor-characters}\\
 &=\tilde\chi_k(m)-\frac{kS}{2N}
  =\tilde\chi_k(m)-\frac{k(z-s)}{N}.
 \label{eq:character-shift}
\end{align}
The second line follows because every sum over $k$ distinct
flavors is shifted by the same amount. In particular,
$\tilde\chi_0(y)=\tilde\chi_{2N}(y)=0$.

Using these conventions, the complete prepotential is rewritten as
\begin{align}
6\mathcal F={}&
8\sum_{\ell=1}^{N-1}\Phi_\ell^3
+6\sum_{\ell=1}^{N}
\left[(\ell-1)\Phi_\ell^2\Phi_{\ell-1}-\ell\Phi_\ell\Phi_{\ell-1}^2\right]\notag\\
&+\sum_{I=1}^{N}\sum_{f=1}^{2N}
\relu{\Phi_I-\Phi_{I-1}-y_f}^{3}
+\sum_{\ell=0}^{N-1}
\relu{\Phi_\ell+\Phi_{\ell+1}-\tilde\chi_{2\ell+1}(y)}^{3}.
\label{eq:integrated-primitive}
\end{align}
This expression makes the Weyl symmetries associated with the global symmetry SU$(2N) \times$ SU(2) $\times$ SU(2) at the UV fixed point manifest.\footnote{For $N=2$, this is a subgroup of the enhanced symmetry with the Lie algebra $\mathfrak{so}(10)$, rather than the full enhanced symmetry.} That is, the complete prepotential is invariant under
\begin{align}
y_f \leftrightarrow y_g,
\qquad
z \leftrightarrow -z,
\qquad
s \leftrightarrow -s.
\end{align}

Finally, we express the conditions for the physical Coulomb moduli in the same coordinates. For $1\leq \ell\leq N-1$, equations
\eqref{eq:phys-CB-SUN-1}-\eqref{eq:phys-CB-SUN-4} become
\begin{align}
2 \Phi_{\ell} &\ge \Phi_{\ell+1} + \Phi_{\ell-1},
\label{eq:invariant-positivity-1}
\\
2\Phi_\ell &\geq \tilde\chi_{2\ell}(y) .
\label{eq:invariant-positivity-2}
\\
 3\Phi_\ell &\geq \tilde\chi_{2\ell-1}(y)+\Phi_{\ell+1}, 
\label{eq:invariant-positivity-3}
\\
 3\Phi_\ell &\geq \tilde\chi_{2\ell+1}(y)+\Phi_{\ell-1} .
\label{eq:invariant-positivity-4}
\end{align}
Both the prepotential and these conditions use only symmetric
characters and complete flavor sums. Flavor permutations therefore
preserve the expression and its stated domain.

\subsection{Comparison with Mignosa's conjecture}
\label{sec:comparison}
For the SU$(N)_0$ theory with $2N$ fundamental hypermultiplets,
Mignosa conjectured the following complete prepotential
\cite{Mignosa:2023bbt}, written here in our conventions:
\begin{align}
6\mathcal F={}&
 8\sum_{\ell=1}^{N-2}\Phi_\ell^3
 +6\sum_{\ell=2}^{N-1}(\ell-1)\Phi_\ell^2\Phi_{\ell-1}
 -6\sum_{\ell=2}^{N-1}\ell\Phi_\ell\Phi_{\ell-1}^2
 +(8-2N)\Phi_{N-1}^3\notag\\
 &-6z^2\Phi_1
 -3\left(\sum_{f=1}^{2N}y_f^2+2s^2\right)\Phi_{N-1}
 \notag\\
 &+\sum_{f=1}^{2N}
 \left[\relu{\Phi_1+z-y_f}^3+\relu{\Phi_1-z-y_f}^3\right]
 \notag\\
 &+\sum_{f=1}^{2N}
 \left[\relu{\Phi_{N-1}+s+y_f}^3+\relu{\Phi_{N-1}-s+y_f}^3\right]
 \notag\\
 &+\sum_{\ell=1}^{N-2}\sum_{f=1}^{2N}
                         \relu{\Phi_{\ell+1}-\Phi_\ell-y_f}^3
 \notag\\
 &+\sum_{\ell=1}^{N-2}
 \sum_{1\leq f_1<\cdots<f_{2\ell+1}\leq2N}
 \relu{\Phi_\ell+\Phi_{\ell+1}-\sum_{i=1}^{2\ell+1}y_{f_i}}^3 .
 \label{eq:complete-invariant}
\end{align}

We first rewrite \eqref{eq:complete-invariant} using $\Phi_0=|z|$ and $\Phi_N=|s|$ defined in \eqref{eq:invariant-endpoints}. Since $\sum_{f=1}^{2N}y_f=0$, the sum of any $2N-1$ flavor masses is equal to minus the remaining mass. Using this fact together with the identity $\relu{-x}^3=\relu{x}^3-x^3$, we can incorporate the endpoint contributions into the sums and obtain
\begin{align}
6\mathcal F={}&
 8\sum_{\ell=1}^{N-1}\Phi_\ell^3
 +6\sum_{\ell=1}^{N}
 \left[(\ell-1)\Phi_\ell^2\Phi_{\ell-1}-\ell\Phi_\ell\Phi_{\ell-1}^2\right]\notag\\
 &+\sum_{\ell=0}^{N-1}\sum_{f=1}^{2N}
 \relu{\Phi_{\ell+1}-\Phi_\ell-y_f}^3\notag\\
 &+\sum_{\ell=0}^{N-1}
 \sum_{1\leq f_1<\cdots<f_{2\ell+1}\leq2N}
 \relu{\Phi_\ell+\Phi_{\ell+1}-\sum_{i=1}^{2\ell+1}y_{f_i}}^3
 +\mathcal C,
 \label{eq:mignosa-uniform-endpoints}
\end{align}
where $\mathcal C$ collects the terms independent of the Coulomb moduli.

We now compare \eqref{eq:mignosa-uniform-endpoints} with our result \eqref{eq:integrated-primitive}. Their Coulomb-dependent terms agree term by term except for the last sum in each expression. It remains to show that these two sums agree on the physical Coulomb branch.

For each $0\leq\ell\leq N-1$, the following inequality holds for all choices of $2\ell+1$ distinct flavor indices $1\leq f_1<\cdots<f_{2\ell+1}\leq 2N$ excluding one choice corresponding to the $2\ell+1$ largest flavor masses $y_f$:
\begin{align}
 \Phi_\ell+\Phi_{\ell+1}
 &\geq \frac12\left(\tilde\chi_{2\ell}(y)+\tilde\chi_{2\ell+2}(y)\right)
 \notag\\
 &\geq \tilde\chi_{2\ell}(y)
 +\left(\tilde\chi_{2\ell+2}(y)-\tilde\chi_{2\ell+1}(y)\right)
 \notag\\
 &\geq \sum_{i=1}^{2\ell+1}y_{f_i}.
 \label{eq:subset-positive}
\end{align}
The first inequality follows from \eqref{eq:invariant-positivity-2}, which also holds at the endpoints since $\Phi_0=|z|$, $\Phi_N=|s|$ and $\tilde\chi_0(y)=\tilde\chi_{2N}(y)=0$. The second follows from the concavity of $\tilde\chi_k(y)$, as in \eqref{eq:character-concavity}. The last follows because at least one of the selected masses is no larger than the $(2\ell+2)$-th largest mass, given by $\tilde\chi_{2\ell+2}(y)-\tilde\chi_{2\ell+1}(y)$.

Hence, only the chosen $2\ell+1$ largest masses can contribute. If another choice attains the same maximum, all the corresponding terms vanish. We thus obtain
\begin{align}\label{eq:simplify-antisym}
 \sum_{1\leq f_1<\cdots<f_{2\ell+1}\leq2N}
 \relu{\Phi_\ell+\Phi_{\ell+1}-\sum_{i=1}^{2\ell+1}y_{f_i}}^3
 =\relu{\Phi_\ell+\Phi_{\ell+1}-\tilde\chi_{2\ell+1}(y)}^3 .
\end{align}
Substituting this identity into \eqref{eq:mignosa-uniform-endpoints} reproduces \eqref{eq:integrated-primitive} up to the mass-dependent integration constant. The argument also applies for $N=2$, when the two endpoint contributions depend on the same Coulomb modulus.

\subsection{Complete prepotentials from flavor decoupling}
\label{sec:cs}

In this subsection, we derive the complete prepotentials for SU($N$) gauge theories with fewer than $2N$ fundamental hypermultiplets and, for $N\geq3$, various Chern--Simons levels by taking appropriate decoupling limits of the theory with $2N$ flavors.

To facilitate the analysis of these limits, we first rewrite the complete prepotential \eqref{eq:complete-invariant} in terms of the original gauge theory parameters. We apply \eqref{eq:simplify-antisym} only to the last term of \eqref{eq:complete-invariant} and then use the change of variables \eqref{eq:invariant-parameters} together with \eqref{eq:a-m0-arb}. Using the identity $\relu{-x}^3=\relu{x}^3-x^3$ where necessary and collecting terms, we obtain, up to a function of the masses,
\begin{align}
6\mathcal F={}&
 \sum_{1\leq I<J\leq N}(a_I-a_J)^3
 +\tfrac32(m_0+S)\sum_{I=1}^{N}a_I^2
 -N\sum_{I=1}^{N}a_I^3\notag\\
 &+\sum_{I=1}^{N}\sum_{f=1}^{2N}\relu{a_I-m_f}^3\notag\\
 &+\sum_{f=1}^{2N}\left[
 \relu{a_1+\tfrac12(m_0+S)-m_f}^3
 +\relu{-a_{N}+\tfrac12(m_0-S)+m_f}^3\right]\notag\\
 &+\sum_{\ell=1}^{N-2}
 \relu{\phi_\ell+\phi_{\ell+1}+\tfrac12(m_0+S)-\tilde\chi_{2\ell+1}(m)}^3 .
 \label{eq:complete-phi}
\end{align}

Let $n_1,n_2$ be nonnegative integers with $n_1+n_2\leq 2N$. Sending the masses of $n_1$ fundamental hypermultiplets to $+\infty$ and those of $n_2$ fundamental hypermultiplets to $-\infty$ gives an SU($N$) gauge theory with $N_f$ flavors and, for $N\geq 3$, Chern--Simons level $\kappa$ given in our conventions by \cite{Intriligator:1997pq,Brandhuber:1997ua,Aharony:1997bh}
\begin{align}\label{eq:flavor-count}
 N_f=2N-n_1-n_2,\qquad
 \kappa=\frac{n_1-n_2}{2}\quad (N\geq3).
\end{align}
For $N\geq3$, this construction covers all pairs $(N_f,\kappa)$ satisfying $N_f+2|\kappa|\leq 2N$ and $\kappa+N_f/2\in\mathbb Z$.

The relation for $\kappa$ can also be read off directly from the Seiberg--Witten curve. In \eqref{eq:transformed-curve-2}, each factor $w-e^{\beta m_f}$ becomes independent of $w$ up to an overall normalization as $m_f\to+\infty$, whereas it tends to $w$ as $m_f\to-\infty$. Thus, after relabeling the remaining flavors, the exterior polynomial takes the form
\begin{align*}
 \mathsf P_0(w)\propto w^{n_2}\prod_{f=1}^{N_f}(w-e^{\beta m_f}).
\end{align*}
Identifying $m=n_2$ in equation~(15) of \cite{Brandhuber:1997ua}, we obtain $\kappa=N-n_2-N_f/2$, in agreement with \eqref{eq:flavor-count}.

Without loss of generality, we label the masses sent to $+\infty$ by $m_\alpha^+=m_{N_f+\alpha}$ ($1\leq\alpha\leq n_1$) and those sent to $-\infty$ by $m_\gamma^-=m_{N_f+n_1+\gamma}$ ($1\leq\gamma\leq n_2$). We write $S'=\sum_{f=1}^{N_f}m_f$. In taking the limit, we keep fixed the instanton mass parameter of the daughter theory,
\begin{align}
 m_0'=m_0-\sum_\alpha m_\alpha^+ +\sum_\gamma m_\gamma^-,
\end{align}
as well as the Coulomb moduli $a_I$ and the remaining flavor masses $m_f$. The combinations appearing in \eqref{eq:complete-phi} then satisfy
\begin{align}
 \tfrac12(m_0+S)
 &=\tfrac12(m_0'+S')+\sum_\alpha m_\alpha^+,\notag\\
 \tfrac12(m_0-S)
 &=\tfrac12(m_0'-S')-\sum_\gamma m_\gamma^- .
 \label{eq:limiting-combinations}
\end{align}

We now take the decoupling limit of \eqref{eq:complete-phi}, dropping terms independent of the Coulomb moduli. Among the decoupled flavors, only those with positive masses contribute to the second line. Using $\sum_I a_I=0$, we find that their contributions cancel the divergent quadratic terms in the first line and leave an additional $n_1\sum_{I=1}^N a_I^3$.

By \eqref{eq:limiting-combinations}, only the finite masses can contribute to the first term in the brackets in the third line when $n_1=0$. When $n_1=1$, only the positive heavy mass can contribute, while for $n_1\geq2$ the term vanishes. The second term follows by reversing the signs of the flavor masses and replacing $a_1$ by $-a_N$ and $n_1$ by $n_2$.

For the last line, we use the fact that $\tilde\chi_k(m)$ is the sum of the $k$ largest masses. Thus, in the decoupling limit,
\begin{align}
 -\tfrac12(m_0+S)+\tilde\chi_k(m)
 \longrightarrow
 \begin{cases}
 -\tfrac12(m_0'+S')+\tilde\chi'_{k-n_1}(m),&0\leq k-n_1\leq N_f,\\
 -\infty,&\text{otherwise},
 \end{cases}
 \label{eq:character-decoupling}
\end{align}
where $\tilde\chi'_k(m)$ is defined as in \eqref{eq:tropical-flavor-characters} with $2N$ replaced by $N_f$ and $\tilde\chi'_0(m)=0$.

Collecting these contributions, we obtain
\begin{align}
6\mathcal F^{(n_1,n_2)}={}&
 \sum_{1\leq I<J\leq N}(a_I-a_J)^3
 +\tfrac32(m_0'+S')\sum_{I=1}^{N}a_I^2
 +(n_1-N)\sum_{I=1}^{N}a_I^3\notag\\
 &+\sum_{I=1}^{N}\sum_{f=1}^{N_f}\relu{a_I-m_f}^3+\mathcal{F}_1^{(n_1)}+\mathcal{F}_2^{(n_2)}
 \cr
 &+\sum_{\substack{1\leq \ell\leq N-2\\0\leq2\ell+1-n_1\leq N_f}}
 \relu{\phi_\ell+\phi_{\ell+1}+\tfrac12(m_0'+S')
                         -\tilde\chi_{2\ell+1-n_1}'(m)}^3 ,
 \label{eq:complete-descendant}
\end{align}
where
\begin{align}
\mathcal{F}_1^{(n_1)}=\begin{cases}
 \displaystyle\sum_{f=1}^{N_f}
       \relu{a_1+\frac12(m_0'+S')-m_f}^3,&n_1=0,\\[2mm]
 \relu{a_1+\frac12(m_0'+S')}^3,&n_1=1,\\
 0,&n_1\geq2 ,
 \end{cases}
\end{align}
and
\begin{align}
 \mathcal{F}_2^{(n_2)}=\begin{cases}
 \displaystyle\sum_{f=1}^{N_f}
       \relu{-a_{N}+\frac12(m_0'-S')+m_f}^3,&n_2=0,\\[2mm]
 \relu{-a_{N}+\frac12(m_0'-S')}^3,&n_2=1,\\
 0,&n_2\geq2 .
 \end{cases}
\end{align}

The physical Coulomb moduli of the resulting theory are obtained by taking the same limit of \eqref{eq:phys-CB-SUN-1}--\eqref{eq:phys-CB-SUN-4}, using \eqref{eq:character-decoupling} together with
\begin{align}
\phi_0 \longrightarrow
\begin{cases}
\max\{ 0, -\frac12 (m_0'+S') \}, & n_1=0,\\
0, &\text{otherwise}.
\end{cases}
\cr
\phi_N  \longrightarrow
\begin{cases}
\max\{ 0, -\frac12 (m_0'-S') \},&n_2=0,\\
0,&\text{otherwise}.
\end{cases}
\end{align}

As a consistency check, we take the weak-coupling limit $m_0'\to+\infty$ with the Coulomb moduli and the remaining flavor masses held fixed. In this limit, \eqref{eq:complete-descendant} reduces to
\begin{align} \label{eq:red-IMS}
6\mathcal F^{(n_1,n_2)}={}&
 \sum_{1\leq I<J\leq N}(a_I-a_J)^3
 +\tfrac32 m_0' \sum_{I=1}^{N}a_I^2
 +\kappa \sum_{I=1}^{N}a_I^3
 -\frac12 \sum_{I=1}^{N}\sum_{f=1}^{N_f} \left| a_I-m_f \right|^3
\end{align}
up to terms independent of the Coulomb moduli, where we have used $\relu{x}^3=\tfrac12(x^3-|x|^3)$ and \eqref{eq:flavor-count}. For $N=2$, the Chern--Simons term is absent since $a_1^3+a_2^3=0$. This reproduces the IMS prepotential of the corresponding SU($N$) gauge theory \cite{Intriligator:1997pq}.

\section{Conclusion and discussion}
\label{sec:conclusion}

In this paper, we have developed a systematic method for computing the complete prepotential of five-dimensional $\mathcal{N}=1$ superconformal field theories from tropical curves. Starting from the Seiberg--Witten curve, we obtain the corresponding 5-brane web as a tropical curve in the five-dimensional decompactification limit. By exploiting the factorization properties of tropical polynomials, we express the areas of compact faces of the 5-brane web as one-dimensional integrals of piecewise-linear functions. Integrating the resulting monopole string tensions with respect to the Coulomb moduli then yields the complete prepotential up to terms independent of the Coulomb moduli. This approach allows us to treat different phases related by flop transitions in a unified manner, without having to identify and analyze each phase separately.

An essential ingredient of our approach is the identification of the physical Coulomb moduli, which specify the domain of the complete prepotential. We have proposed a prescription for determining this domain directly from the tropical polynomial. 
Namely, we require that every tropical monomial attain the maximum somewhere in the $(s,v)$-plane, allowing for ties. 
This condition removes redundant parametrizations of the same 5-brane web while retaining configurations in which compact faces degenerate to segments or points. We have shown, using the results of \cite{Mirebeau}, that the physical Coulomb moduli can be characterized by the two types of linear inequalities \eqref{eq:physical-segment} and \eqref{eq:physical-triangle}.

As an application, we have derived the complete prepotential for five-dimensional $\mathcal{N}=1$ SU$(N)_0$ gauge theory with $2N$ fundamental hypermultiplets. The inequalities characterizing the physical Coulomb moduli play a crucial role in simplifying the area integrals, allowing us to obtain a closed-form expression for arbitrary $N$. Upon rewriting the result in terms of the invariant Coulomb moduli, we have shown that it agrees with the complete prepotential conjectured by Mignosa \cite{Mignosa:2023bbt}, up to terms independent of the Coulomb moduli. In particular, we have derived the complete prepotential directly from the geometry of the 5-brane web, without assuming the enhanced global symmetry of the UV fixed point.

Furthermore, by taking appropriate decoupling limits of the fundamental hypermultiplets, we have obtained explicit expressions for the complete prepotentials of SU($N$) gauge theories with fewer flavors and, for $N\geq3$, various Chern--Simons levels. These expressions include non-perturbative contributions beyond the IMS prepotential. We have also determined the corresponding physical Coulomb moduli and verified that the complete prepotentials reduce to the expected IMS prepotentials at weak coupling.

We have also clarified the relation between the tropical roots and the Coulomb moduli defined by the electric periods of the Seiberg--Witten curve in appendix~\ref{app:electric-periods}. In particular, we have shown how the two sets of parameters can differ beyond the weak-coupling region and how this difference is accounted for by the endpoint coefficients of the tropical polynomial.

Although we have focused on SU($N$) gauge theories in section~\ref{sec:complete}, the method developed in section~\ref{sec:tropical} is considerably more general. In particular, the computation of face areas relies only on the tropical polynomial and does not require a Lagrangian description of the theory. The area formula is therefore applicable to more general linear quiver gauge theories as well as to non-Lagrangian theories whose 5-brane webs admit the tropical description considered in this paper. Reconstructing the complete prepotential additionally requires identifying the Coulomb coordinates conjugate to the corresponding monopole string tensions. It would be interesting to apply our method to these theories and investigate how the enhanced global symmetries and dualities among different gauge theory descriptions are reflected in the resulting complete prepotentials.

It would also be interesting to establish the relation between the coefficients of tropical polynomials and the electric periods of Seiberg--Witten curves for more general 5-brane webs, extending the analysis of appendix~\ref{app:electric-periods}.

A natural extension of our approach is to consider 5-brane webs involving orientifold planes or 7-branes. In such cases, the coefficients of the Seiberg--Witten curve can be subject to additional constraints, and it would be important to understand how these constraints modify the characterization of the physical Coulomb moduli and the reconstruction of the prepotential. Recently, a combinatorial method for computing prepotentials from generalized toric polygons associated with 5-brane webs involving 7-branes was developed in \cite{Arguz:2026qno}. It would be interesting to understand the relation between this approach and ours.

Another direction is to extend our approach to periodic 5-brane webs associated with circle compactifications of six-dimensional theories. Such an extension would require a suitable generalization of the tropical polynomial description to accommodate the periodic structure of the web. We hope that the framework developed in this paper will provide a useful starting point for these investigations.


\acknowledgments{We appreciate Hirotaka Hayashi, Sung-Soo Kim, Kimyeong Lee,  Xiaobin Li, Andrey Losev, Vyacheslav Lysov, and Tomoki Nosaka for fruitful discussions. We also appreciate Junkai Wang for sharing Mathematica code, which we used at an early stage of this research. We also thank SIMIS for organizing the international workshop ``Exact Methods in Strings and QFTs'', where part of this work was presented. F.Y.~is supported by a start-up research grant RK21121 from Huzhou Normal University. We used ChatGPT-6.3 Astra to help work through technical details in appendix \ref{app:electric-periods} and footnote \ref{proof}, to check the literature, and to edit the manuscript.
}

\appendix

\section{Electric periods and tropical roots}
\label{app:electric-periods}

In this appendix, we derive \eqref{eq:a-m0-arb} by computing the electric periods in the tropical limit,
\begin{align}
 a_I=\lim_{\beta\to\infty}\frac1\beta\operatorname{Re}\oint_{A_I}\lambda_{\mathrm{SW}},
 \qquad 1\leq I\leq N .
 \label{eq:period-normalization}
\end{align}
We use the Seiberg--Witten curve \eqref{eq:transformed-curve-2} and the Seiberg--Witten 1-form \eqref{eq:transformed-1form}.

\subsubsection*{Circles on the weakly coupled curve}

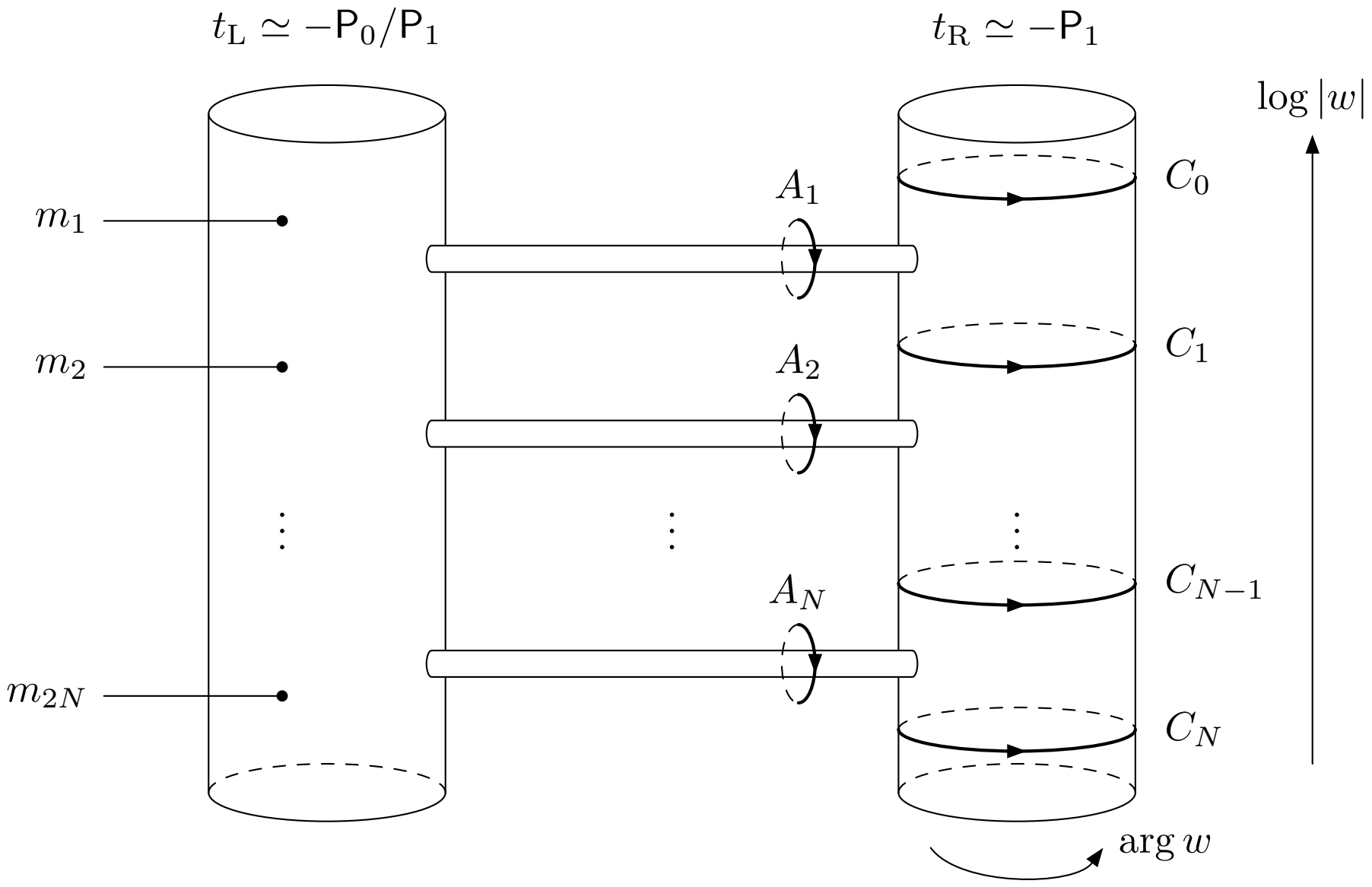
\begin{figure}[htbp]
\centering
\begin{tikzpicture}[
  x=1cm,y=1cm,
  line cap=round,line join=round,
  every node/.style={font=\small},
  >={Triangle[length=1.65mm,width=1.18mm]},
  pics/cycle tip/.style={code={
    \fill (-.85mm,-.62mm)
       -- (.85mm,0)
       -- (-.85mm,.62mm)
       -- cycle;
  }}
]

\foreach \col in {0,6}{
  \draw (\col,5.9) ellipse (1.03 and .25);
  \draw (\col-1.03,5.9) -- (\col-1.03,0)
        (\col+1.03,5.9) -- (\col+1.03,0);
  \draw (\col-1.03,0)
        arc (180:360:1.03 and .25);
  \draw[dashed] (\col-1.03,0)
        arc (180:0:1.03 and .25);
}

\node at (0,6.65)
  {$t_{\rm L}\simeq-\mathsf P_0/\mathsf P_1$};
\node at (6,6.65)
  {$t_{\rm R}\simeq-\mathsf P_1$};

\foreach \level/\idx in {4.64/1,3.12/2,1.12/N}{
  \fill[white]
    (.91,\level-.115) rectangle (5.09,\level+.115);

  \draw (.91,\level+.115)
        -- (5.09,\level+.115)
        arc (90:-90:.045 and .115)
        -- (.91,\level-.115)
        arc (270:90:.045 and .115)
        -- cycle;

  \begin{scope}[shift={(4.10,\level)}]
    \draw[dashed]
      (0,.34) arc (90:270:.145 and .34);
    \draw[thick]
      (0,-.34) arc (-90:90:.145 and .34);
    \pic[rotate=-90] at (.145,0) {cycle tip};

    \node[above] at (0,.34) {$A_{\idx}$};
  \end{scope}
}

\foreach \level/\idx in {4.97/1,3.70/2,.84/{2N}}{
  \draw (-1.94,\level) -- (-.39,\level);
  \fill (-.39,\level) circle (1.4pt);
  \node[left] at (-1.94,\level) {$m_{\idx}$};
}

\foreach \level/\idx in
  {5.35/0,3.89/1,1.82/{N-1},.55/N}{
  \begin{scope}[shift={(6,\level)}]
    \draw[dashed]
      (-1.03,0) arc (180:0:1.03 and .19);
    \draw[thick]
      (-1.03,0) arc (180:360:1.03 and .19);
    \pic[rotate=0] at (0,-.19) {cycle tip};

    \node[right] at (1.15,0) {$C_{\idx}$};
  \end{scope}
}

\foreach \col in {-.39,3,6}{
  \node[inner sep=0pt] at (\col,2.38) {$\vdots$};
}

\draw[->]
  (8.57,.25) -- (8.57,5.72)
  node[above] {$\log|w|$};

\draw[->]
  (5.25,-.48)
  .. controls (5.5,-.82) and (6.5,-.82)
  .. (6.75,-.48)
  node[right] {$\arg w$};

\end{tikzpicture}
\caption{The two sheets at weak coupling, drawn as cylinders with the angular direction of $w$ around each cylinder. The $N$ color tubes connect the sheets. Flavor punctures are indicated on the left. On the right, the portion between $C_{I-1}$ and $C_I$ has a third boundary at the waist of the $I$th tube.}
\label{fig:electric-cylinder-cycles}
\end{figure}

To identify the electric cycles $A_I$, we first take $m_0$ sufficiently large and positive while keeping $\beta$ finite and the flavor masses and Coulomb branch parameters $C_{1,n}$ ($1\leq n\leq N-1$) fixed. Solving the SW curve for $t$, we find
\begin{align}
 t_{\rm R}(w)&=-\frac12\left(\mathsf P_1(w)+\sqrt{\mathsf P_1(w)^2-4\mathsf P_0(w)}\right)
 \simeq-\mathsf P_1(w),\notag\\
 t_{\rm L}(w)&=-\frac12\left(\mathsf P_1(w)-\sqrt{\mathsf P_1(w)^2-4\mathsf P_0(w)}\right)
 \simeq-\frac{\mathsf P_0(w)}{\mathsf P_1(w)} .
 \label{eq:electric-sheets}
\end{align}
Here we label the two sheets by the sign convention $\sqrt{\mathsf P_1(w)^2-4\mathsf P_0(w)}\to\mathsf P_1(w)$ as $m_0\to+\infty$. The approximations hold away from the zeros of $\mathsf P_1$, where $|\mathsf P_1(w)|^2\gg 4|\mathsf P_0(w)|$. For generic Coulomb branch parameters, the discriminant $\mathsf P_1^2-4\mathsf P_0$ has two simple zeros near each zero of $\mathsf P_1$ at sufficiently weak coupling. We connect each pair of branch points by a branch cut. Gluing the two sheets along each cut gives a tube, as depicted in figure~\ref{fig:electric-cylinder-cycles}. These $N$ tubes represent the color branes on which the SU$(N)$ gauge theory is realized. We number the cuts in order of decreasing $|w|$ and take $A_I$ to encircle the $I$-th cut counterclockwise on the right sheet.

We assume that the zeros of $\mathsf P_1$ have distinct absolute values. At sufficiently weak coupling we can then choose $R_0>R_1>\cdots>R_N>0$ so that $|w|=R_\ell$ encloses precisely the last $N-\ell$ cuts. We denote by $C_\ell$ the counterclockwise contour along this circle on the right sheet. We will use two adjacent circles, $C_{I-1}$ and $C_I$, to evaluate the integral along $A_I$.

A color brane visible at weak coupling may shrink in a flop transition, making it difficult to identify the corresponding electric cycle directly in the resulting web. In contrast, as we will see below, each compact face of positive area has an edge along which we can place $C_\ell$, allowing us to evaluate the electric periods uniformly across different phases.

\subsubsection*{Deforming the electric cycles}

At weak coupling the annulus between $C_{I-1}$ and $C_I$ contains only the $I$-th branch cut of the SW curve. The flavor punctures at $(t,w)=(0,e^{\beta m_f})$ lie on the left sheet and hence do not obstruct the deformation of $A_I$ on the right sheet.

\begin{figure}[htbp]
\centering
\begin{tikzpicture}[
  line cap=round,line join=round,
  pathline/.style={
    draw=blue!55!black,line width=1pt,line cap=butt
  },
  electric/.style={
    draw=red!65!black,line width=1pt,line cap=butt
  }
]

\def\FlatArrow#1#2#3#4{
  \begin{scope}[
    shift={({#1},{#2})},rotate={#3}
  ]
    \path[draw=none,fill=#4]
      (0mm,-.575mm)
      -- (1.65mm,0mm)
      -- (0mm,.575mm)
      -- cycle;
  \end{scope}
}

\def\CircleArrow#1#2#3#4{
  \FlatArrow
    {#1*cos(#2)}{#1*sin(#2)}
    {(#2)+90*(#3)}{#4}
}

\draw[black!45,thin]
  (-4,0)--(0,0);

\draw[black!55,thin,line cap=butt]
  (4.2,0)--(4.685,0);
\FlatArrow{4.685}{0}{0}{black!55}
\node[right,black] at (4.85,0)
  {$\mathrm{Re}\,w$};

\draw[black!45,thin,line cap=butt]
  (0,-3.95)--(0,3.815);
\FlatArrow{0}{3.815}{90}{black!45}
\node[above,black] at (0,3.98)
  {$\mathrm{Im}\,w$};

\def\outerR{3.45}
\def\innerR{1.46}

\pgfmathsetmacro{\outerAngle}{asin(.21/\outerR)}
\pgfmathsetmacro{\innerAngle}{asin(.21/\innerR)}
\pgfmathsetmacro{\outerOffset}{atan(.165/\outerR)}
\pgfmathsetmacro{\innerOffset}{atan(.165/\innerR)}

\pgfmathsetmacro{\outerBaseOne}{55-\outerOffset}
\pgfmathsetmacro{\outerBaseTwo}{233-\outerOffset}
\pgfmathsetmacro{\innerBaseOne}{-98+\innerOffset}
\pgfmathsetmacro{\innerBaseTwo}{-278+\innerOffset}

\coordinate (outerTop) at (\outerAngle:\outerR);
\coordinate (outerBottom) at (-\outerAngle:\outerR);
\coordinate (innerTop) at (\innerAngle:\innerR);
\coordinate (innerBottom) at (-\innerAngle:\innerR);

\draw[pathline]
  (outerTop)
  arc[
    start angle=\outerAngle,
    end angle={360-\outerAngle},
    radius=\outerR
  ]
  -- (innerBottom)
  arc[
    start angle={-\innerAngle},
    end angle={-360+\innerAngle},
    radius=\innerR
  ]
  -- cycle;

\CircleArrow{\outerR}{\outerBaseOne}{1}{blue!55!black}
\CircleArrow{\outerR}{\outerBaseTwo}{1}{blue!55!black}
\CircleArrow{\innerR}{\innerBaseOne}{-1}{blue!55!black}
\CircleArrow{\innerR}{\innerBaseTwo}{-1}{blue!55!black}

\FlatArrow{2.415}{.21}{0}{blue!55!black}
\FlatArrow{2.495}{-.21}{180}{blue!55!black}

\node[above right] at (48:\outerR)
  {$C_{I-1}$};
\node[above right] at (63:\innerR)
  {$-C_I$};

\draw[black!75,line width=.75pt] (0,0)
  \foreach \n in {1,...,14}{
    .. controls +(.05,.068) and +(-.05,.068) .. ++(.15,0)
    .. controls +(.05,-.068) and +(-.05,-.068) .. ++(.15,0)
  };

\fill (0,0) circle (1.6pt)
  node[below left] {$0$};

\fill (outerTop) circle (1.7pt)
  node[above right] {$P_{I-1}$};
\fill (outerBottom) circle (1.7pt)
  node[below right] {$P'_{I-1}$};
\fill (innerTop) circle (1.7pt)
  node[above left,xshift=-5pt] {$P_I$};
\fill (innerBottom) circle (1.7pt)
  node[below left,xshift=-5pt] {$P'_I$};

\begin{scope}[shift={(-2.30,.84)}]
  \pgfmathsetmacro{\electricOffset}{atan(.165/.61)}
  \pgfmathsetmacro{\electricBase}{107-\electricOffset}

  \draw[electric]
    (0,0) circle (.61);

  \CircleArrow{.61}{\electricBase}{1}{red!65!black}

  \draw[line width=1.25pt]
    (-.28,-.19)--(.28,.19);

  \fill
    (-.28,-.19) circle (1.7pt)
    (.28,.19) circle (1.7pt);

  \node[above right] at (57:.61)
    {$A_I$};
\end{scope}

\end{tikzpicture}
\caption{Deformation of $A_I$ in the $w$-plane on the right sheet. The straight segment joins the two branch points of the SW curve associated with $A_I$. The wavy line denotes the branch cut of $\log w$. The two sides of this cut are drawn apart for clarity. The deformed contour follows $P_{I-1}\to P'_{I-1}\to P'_I\to P_I\to P_{I-1}$. The limiting values of $\arg w$ on the lower and upper sides are $2\pi$ and $0$, respectively.}
\label{fig:electric-cut-annulus}
\end{figure}
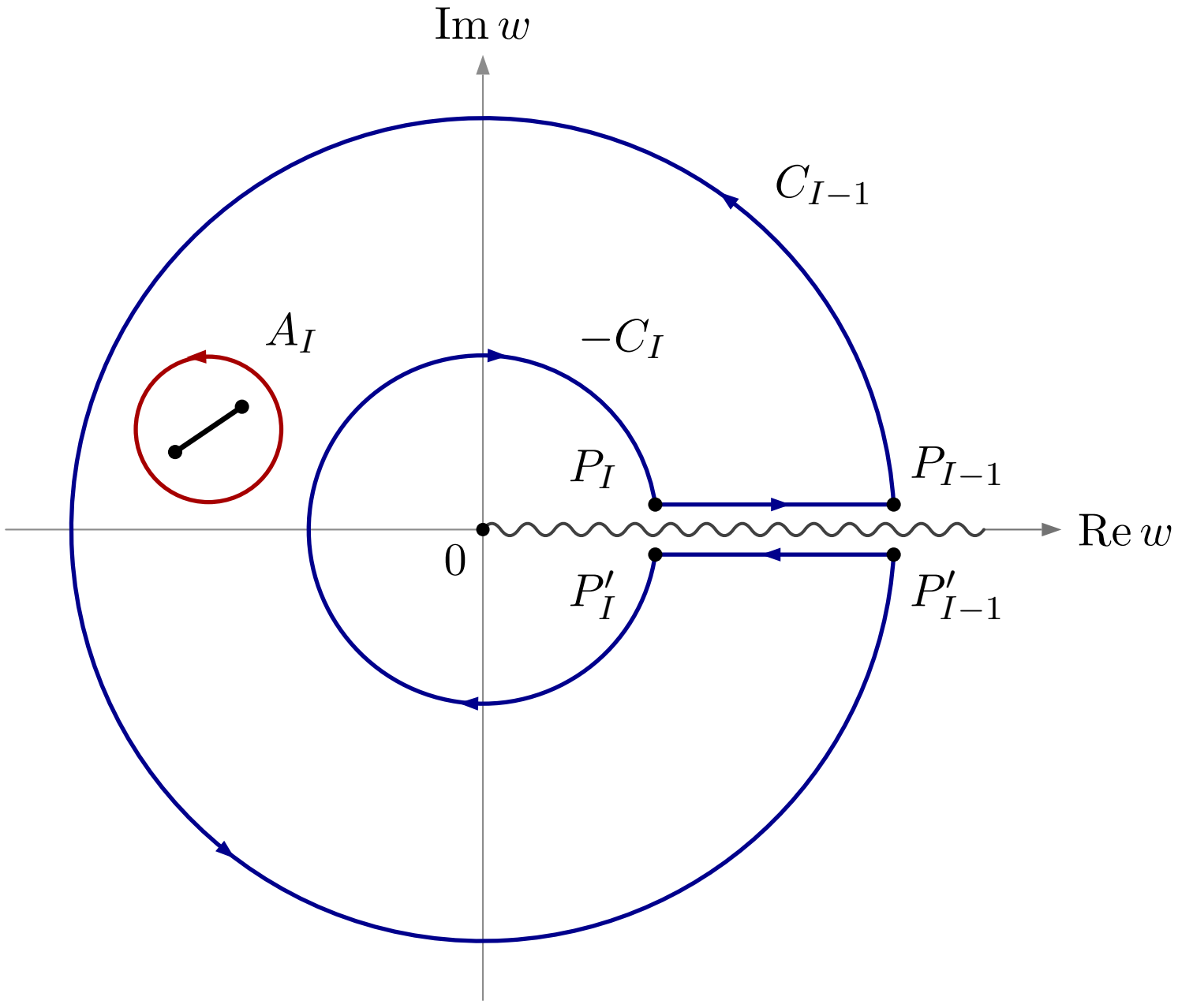

To use the original SW 1-form $\lambda_{\rm SW}=(2\pi i)^{-1}\log w\,d\log t$, we choose a cut for $\log w$ along a ray that avoids the $I$-th branch cut and $A_I$. In figure~\ref{fig:electric-cut-annulus} we take this ray to be the positive real axis, with $0<\arg w<2\pi$. For each $\ell$, let $P_\ell$ and $P'_\ell$ denote the limiting points of $C_\ell$ on the upper and lower sides of the cut, respectively. Thus $C_\ell$ runs counterclockwise from $P_\ell$ to $P'_\ell$.

We remove the disk bounded by $A_I$ and cut the annulus along the ray. On the resulting region $\lambda_{\rm SW}$ is single-valued and holomorphic. We can therefore deform $A_I$ into the contour shown in figure~\ref{fig:electric-cut-annulus} and write
\begin{align}
 \oint_{A_I}\lambda_{\rm SW}
 =\left(\int_{C_{I-1}}+\int_{P'_{I-1}}^{P'_I}
 +\int_{-C_I}+\int_{P_I}^{P_{I-1}}\right)\lambda_{\rm SW}.
 \label{eq:electric-four-paths}
\end{align}

Along the two radial paths, $t$ has the same boundary values on both sides of the cut, whereas $\log w$ on the lower side exceeds its value on the upper side by $2\pi i$. We therefore obtain
\begin{align}
 \operatorname{Re}\left(
 \int_{P'_{I-1}}^{P'_I}+\int_{P_I}^{P_{I-1}}
 \right)\lambda_{\rm SW}
=\operatorname{Re}\int_{P_{I-1}}^{P_I}d\log t
=\log|t(P_I)|-\log|t(P_{I-1})|.
 \label{eq:electric-connector}
\end{align}

Parametrizing $C_\ell$ by $w=R_\ell e^{i\theta}$ with $0<\theta<2\pi$, we can write the real part of the SW 1-form along $C_\ell$ as
\begin{align}
 \operatorname{Re}\lambda_{\rm SW}
 =\frac{1}{2\pi}\log R_\ell\,d\arg t
 +\frac{1}{2\pi}\theta\,d\log|t| .
\end{align}
Denoting the winding number of $t$ along $C_\ell$ by $k_\ell:=\frac{1}{2\pi}\int_{C_\ell}d\arg t$, we find by integration by parts
\begin{align}
 \operatorname{Re}\int_{C_\ell}\lambda_{\rm SW}
 &=k_\ell\log R_\ell+\log|t(P_\ell)|
 -\frac{1}{2\pi}\int_{C_\ell}\log|t|\,d\theta .
 \label{eq:electric-circular-integral}
\end{align}

The boundary terms in \eqref{eq:electric-circular-integral} cancel the radial contributions in \eqref{eq:electric-connector}, giving
\begin{align}
 \operatorname{Re}\oint_{A_I}\lambda_{\rm SW}
 &=\mathcal I(C_{I-1})-\mathcal I(C_I),
 \label{eq:electric-circle-difference}
\end{align}
where we have defined
\begin{align}
 \mathcal I(C_\ell)
 :=k_\ell\log R_\ell-\frac{1}{2\pi}\int_{C_\ell}\log|t|\,d\theta
=-\frac{1}{2\pi}\int_{C_\ell}
 \log\left|\frac{t}{w^{k_\ell}}\right|\,d\theta .
 \label{eq:electric-circle-average}
\end{align}
In particular, if $t\simeq c w^{k_\ell}$ along $C_\ell$, then $\mathcal I(C_\ell)\simeq-\log|c|$, independently of the radius.

\subsubsection*{Period integrals in the tropical limit}

We now relax the weak-coupling assumption and consider the large-$\beta$ regime.

We first consider a nondegenerate configuration, meaning that each interior monomial is uniquely dominant somewhere. For $1\leq \ell\leq N-1$, we choose $(s_\ell,v_\ell)$ such that
\begin{align}
 d_{1,N-\ell}+s_\ell+(N-\ell)v_\ell
 >d_{m,n}+ms_\ell+nv_\ell,
 \qquad (m,n)\ne(1,N-\ell).
 \label{eq:electric-dominance}
\end{align}
We impose these inequalities at the desired value of $m_0$. By \eqref{eq:exterior-columns} and \eqref{eq:def-phi0-N}, increasing $m_0$ at fixed flavor masses and Coulomb branch parameters leaves the left-hand side unchanged and cannot increase any of the competing terms. Thus the inequalities hold throughout the deformation.

At fixed $v_\ell$, increasing $s$ from $s_\ell$ brings us to the edge where $2s=s+\phi_\ell+(N-\ell)v_\ell$. Thus, irrespective of the phase, the $\ell$-th compact face has an edge lying on the line
\begin{align}
 s-(N-\ell)v=\phi_\ell .
 \label{eq:electric-tropical-edge}
\end{align}

We choose the radius of the integration contour $C_\ell$ to be $R_\ell=e^{\beta v_\ell}$. At the point on the edge \eqref{eq:electric-tropical-edge} with $v=v_\ell$, the two dominant terms of the SW curve give $t^2+C_{1,N-\ell}tw^{N-\ell}\simeq0$. The solution corresponding to this edge satisfies
\begin{align}
 t=-C_{1,N-\ell}w^{N-\ell}\bigl(1+O(e^{-\beta\delta_\ell})\bigr),
 \qquad \delta_\ell>0,
 \label{eq:electric-adapted-root}
\end{align}
uniformly on $|w|=R_\ell$ throughout the deformation for sufficiently large $\beta$. Since the edge \eqref{eq:electric-tropical-edge} borders the region where $2s$ is dominant, this is the solution with the larger $|t|$ and is continuously connected to $t_{\rm R}(w)$ at weak coupling.

On the same circle, the discriminant of the SW curve behaves as
\begin{align}
 \mathsf P_1(w)^2-4\mathsf P_0(w)
 =C_{1,N-\ell}^2w^{2(N-\ell)}
 \bigl(1+O(e^{-\beta\delta_\ell})\bigr).
 \label{eq:electric-discriminant}
\end{align}
By the argument principle, precisely $2(N-\ell)$ branch points lie inside this circle. Since the discriminant remains nonzero on each of these circles throughout the deformation, no branch point can cross them. Thus, the $N-1$ circles continue to separate the $N$ pairs of branch points.

It follows from \eqref{eq:electric-adapted-root} that the winding number of $t$ along $C_\ell$ is $k_\ell=N-\ell$. Using \eqref{eq:electric-circle-average}, we therefore obtain
\begin{align}
 \lim_{\beta\to\infty}\frac{\mathcal I(C_\ell)}{\beta}
 &=-\lim_{\beta\to\infty}\frac{1}{\beta}\log|C_{1,N-\ell}|=-\phi_\ell ,
 \qquad 1\leq \ell\leq N-1 .
 \label{eq:electric-local-period}
\end{align}

For the two remaining contours, we take $R_0\to\infty$ and $R_N\to0$ at weak coupling and follow the same marked punctures as $m_0$ decreases. Dividing the SW curve by $w^{2N}$ at infinity and evaluating it directly at zero, we find
\begin{align}
 \left(\frac{t}{w^N}-1\right)
 \left(\frac{t}{w^N}-e^{-\frac{\beta}{2}(m_0+S)}\right)&=0
 &&(w\to\infty),\label{eq:cycle-upper-punctures}\\
 \left(t-(-1)^N\right)
 \left(t-(-1)^N e^{-\frac{\beta}{2}(m_0-S)}\right)&=0
 &&(w\to0).\label{eq:cycle-lower-punctures}
\end{align}
At weak coupling, $t_{\rm R}\simeq-\mathsf P_1$ selects the first factor in each equation. The corresponding roots, $t/w^N\to1$ and $t\to(-1)^N$, are independent of $m_0$. Since $t$ winds $N$ times along $C_0$ and has zero winding along $C_N$, \eqref{eq:electric-circle-average} gives, already at finite $\beta$,
\begin{align}
 \lim_{R_0\to\infty}\mathcal I(C_0)=-\log|1|=0,\qquad
 \lim_{R_N\to0}\mathcal I(C_N)=-\log|(-1)^N|=0 .
 \label{eq:electric-endpoint-periods}
\end{align}

The integration contours in figure~\ref{fig:electric-cut-annulus} can thus be continuously followed from weak coupling, with the two sides of the slit deformed together. Here we avoid singular configurations by taking small detours in the complex $m_0$-plane if necessary. Hence \eqref{eq:electric-circle-difference} remains valid. Combining \eqref{eq:electric-local-period}, \eqref{eq:electric-endpoint-periods} and \eqref{eq:coefficient-differences}, we obtain
\begin{align}
 a_1&=\phi_1=\tilde a_1+\phi_0,\notag\\
 a_I&=\phi_I-\phi_{I-1}=\tilde a_I,\qquad 2\leq I\leq N-1,\notag\\
 a_N&=-\phi_{N-1}=\tilde a_N-\phi_N .
 \label{eq:period-root-relation}
\end{align}
This proves \eqref{eq:a-m0-arb}. The above results extend by continuity to degenerate configurations in which one or more compact faces have zero area, as well as to the walls $m_0\pm S=0$.

\subsubsection*{Local interpretation of the endpoint shifts}

We conclude this appendix with a few comments on the geometric origin of the shifts $a_1=\tilde a_1+\phi_0$ and $a_N=\tilde a_N-\phi_N$ in \eqref{eq:period-root-relation}. The electric cycles follow the punctures selected at weak coupling, whereas the tropical roots depend on the ordering of the external 5-branes in the web.

Let $p_1$ and $p_2$ denote the two punctures above $w=\infty$ at which $t/w^N$ tends to $e^{-\frac{\beta}{2}(m_0+S)}$ and $1$, respectively, as in \eqref{eq:cycle-upper-punctures}. At weak coupling, the external 5-brane on the right corresponds to $p_2$. As $m_0+S$ changes sign, the ordering of the two external 5-branes is reversed. Although the two punctures meet at $m_0+S=0$ for real $m_0$, we can continuously follow them through this exchange without collision by taking a small detour in the complex $m_0$-plane.

Compactifying the $w$-plane to a Riemann sphere, we can picture the SW curve as two spheres connected by $N$ tubes, as suggested by figure~\ref{fig:electric-cylinder-cycles}. Since no branch point can cross $|w|=R_1$, as discussed below \eqref{eq:electric-discriminant}, only a branch point associated with $A_1$ can reach $w=\infty$. We thus interpret the exchange of the two punctures as taking place through the first tube.

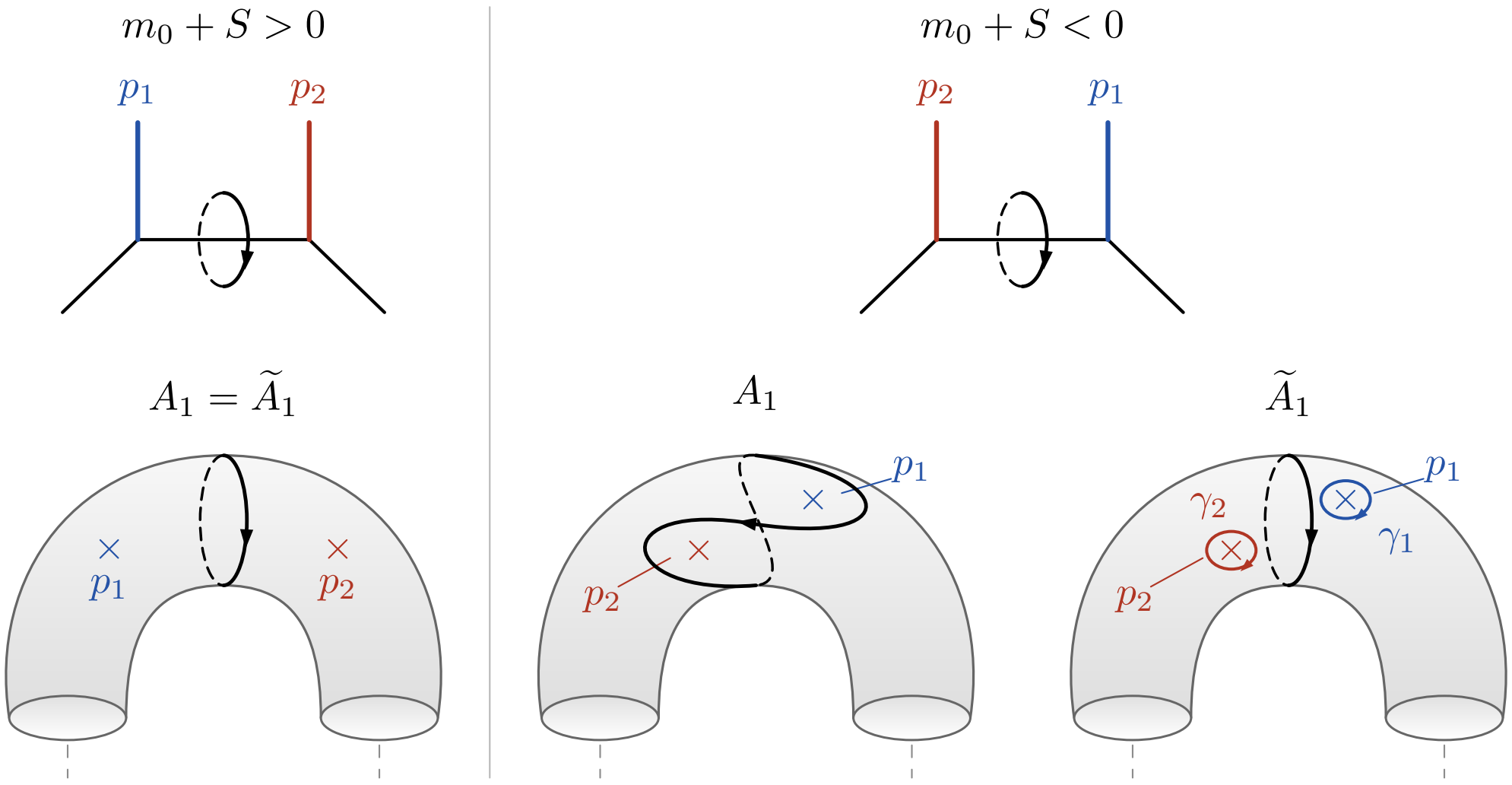
\begin{figure}[htbp]
\centering
\begin{tikzpicture}[
  x=1.13cm,y=1.13cm,
  line cap=round,line join=round,
  every node/.style={font=\small},
  continuation/.style={black!45,dashed},
  visiblecycle/.style={black,line width=.9pt},
  hiddenpart/.style={
    black,densely dashed,line width=.65pt
  }
]
\definecolor{firstpuncture}{RGB}{37,83,167}
\definecolor{secondpuncture}{RGB}{176,53,35}

\def\FlatArrow#1#2#3#4#5{
  \begin{scope}[
    shift={({#1},{#2})},rotate=#3,scale=#5
  ]
    \path[draw=none,fill=#4]
      (0mm,-.575mm)
      -- (1.65mm,0mm)
      -- (0mm,.575mm)
      -- cycle;
  \end{scope}
}

\def\TorusSurfacePath{
  (-1.65,0)
  .. controls (-1.82,1.13) and (-1.10,2.02) .. (0,2.02)
  .. controls (1.10,2.02) and (1.82,1.13) .. (1.65,0)
  .. controls (1.65,-.22) and (.75,-.22) .. (.75,0)
  .. controls (.75,.75) and (.48,1.02) .. (0,1.02)
  .. controls (-.48,1.02) and (-.75,.75) .. (-.75,0)
  .. controls (-.75,-.22) and (-1.65,-.22) .. (-1.65,0)
  -- cycle
}

\def\HalfTorus{
  \path[shade,top color=black!3,bottom color=black!14]
    \TorusSurfacePath;

  \draw[black!60,line width=.60pt]
    (-1.65,0)
    .. controls (-1.82,1.13) and (-1.10,2.02) .. (0,2.02)
    .. controls (1.10,2.02) and (1.82,1.13) .. (1.65,0);

  \draw[black!60,line width=.60pt]
    (-.75,0)
    .. controls (-.75,.75) and (-.48,1.02) .. (0,1.02)
    .. controls (.48,1.02) and (.75,.75) .. (.75,0);

  \foreach \rim in {-1.20,1.20}{
    \path[shade,top color=black!12,bottom color=white]
      (\rim,0) ellipse [x radius=.45,y radius=.17];

    \draw[black!60,line width=.56pt]
      (\rim,0) ellipse [x radius=.45,y radius=.17];

    \draw[continuation]
      (\rim,-.21)--(\rim,-.46);
  }
}

\def\Meridian{
  \draw[hiddenpart]
    (0,2.02) arc (90:270:.18 and .50);

  \draw[visiblecycle]
    (0,2.02) arc (90:-90:.18 and .50);

  \pgfmathsetmacro{\ArrowAngle}{
    atan2(-.50*cos(-8),.18*sin(-8))
  }
  \FlatArrow
    {.18*cos(-8)}{1.52+.50*sin(-8)}
    {\ArrowAngle}{black}{1}
}

\def\MarkedPoint#1#2#3#4{
  \node[inner sep=0pt,text=#4]
    at (#1,#2) {$\times$};
  \node[inner sep=1pt,text=#4]
    at (#1,{#2-.30}) {$p_{#3}$};
}

\def\SmallLoop#1#2#3#4{
  \begin{scope}[shift={(#1,#2)}]
    \draw[#4,line width=.75pt]
      (0,0) ellipse (.19 and .145);

    \pgfmathsetmacro{\ArrowAngle}{
      atan2(-.145*cos(-40),.19*sin(-40))
    }
    \FlatArrow
      {.19*cos(-40)}{.145*sin(-40)}
      {\ArrowAngle}{#4}{.70}

    \ifnum#3=1
      \node[#4,inner sep=1pt]
        at (.40,-.32) {$\gamma_{#3}$};
    \else
      \node[#4,inner sep=1pt]
        at (-.17,.34) {$\gamma_{#3}$};
    \fi
  \end{scope}
}

\foreach \dx/\leftid/\rightid/\lc/\rc/\sign in
  {0/1/2/firstpuncture/secondpuncture/>,
   6.15/2/1/secondpuncture/firstpuncture/<}{
  \begin{scope}[shift={(\dx,0)}]
    \node at (0,5.32) {$m_0+S\sign 0$};

    \draw[thick]
      (-1.24,3.12)--(-.66,3.68)
      --(.66,3.68)--(1.24,3.12);

    \draw[very thick,\lc]
      (-.66,3.68)--(-.66,4.58)
      node[above] {$p_{\leftid}$};

    \draw[very thick,\rc]
      (.66,3.68)--(.66,4.58)
      node[above] {$p_{\rightid}$};

    \draw[hiddenpart]
      (0,4.04) arc (90:270:.19 and .36);

    \draw[visiblecycle]
      (0,4.04) arc (90:-90:.19 and .36);

    \pgfmathsetmacro{\ArrowAngle}{
      atan2(-.36*cos(-14),.19*sin(-14))
    }
    \FlatArrow
      {.19*cos(-14)}{3.68+.36*sin(-14)}
      {\ArrowAngle}{black}{1}
  \end{scope}
}

\draw[black!28]
  (2.05,5.47)--(2.05,-.46);

\HalfTorus
\Meridian
\MarkedPoint{-.88}{1.30}{1}{firstpuncture}
\MarkedPoint{.88}{1.30}{2}{secondpuncture}
\node at (0,2.50) {$A_1=\widetilde A_1$};

\foreach \dx in {4.10,8.20}{
  \begin{scope}[shift={(\dx,0)}]
    \HalfTorus

    \node[firstpuncture,inner sep=0pt]
      at (.44,1.68) {$\times$};
    \node[secondpuncture,inner sep=0pt]
      at (-.44,1.29) {$\times$};

    \node[firstpuncture,inner sep=1pt]
      at (1.20,1.91) {$p_1$};
    \draw[firstpuncture,thin]
      (1.04,1.84)--(.66,1.73);

    \node[secondpuncture,inner sep=1pt]
      at (-1.18,.91) {$p_2$};
    \draw[secondpuncture,thin]
      (-1.06,1.01)--(-.66,1.23);
  \end{scope}
}

\begin{scope}[shift={(4.10,0)}]
  \node at (0,2.50) {$A_1$};

  \draw[hiddenpart]
    (0,2.02)
    .. controls (-.44,2.08) and (.44,1.056) ..
    (0,1.02);

  \draw[visiblecycle]
    (0,2.02)
    .. controls (1.10,1.87) and (1.16,1.32) ..
    (0,1.49)
    .. controls (-1.18,1.70) and (-1.10,.93) ..
    (0,1.02);

  \pgfmathsetmacro{\ArrowAngle}{
    atan2(1.49-1.32,0-1.16)
  }
  \FlatArrow{0}{1.49}{\ArrowAngle}{black}{1}
\end{scope}

\begin{scope}[shift={(8.20,0)}]
  \node at (0,2.50) {$\widetilde A_1$};
  \Meridian
  \SmallLoop{.44}{1.68}{1}{firstpuncture}
  \SmallLoop{-.44}{1.29}{2}{secondpuncture}
\end{scope}

\end{tikzpicture}
\caption{The first color brane and the corresponding tube of the SW curve on either side of $m_0+S=0$. The crosses mark the punctures associated with the two external 5-branes. Dashed arcs lie on the back of the tube. The lower middle and lower right panels show the same tube after the exchange. The continued cycle $A_1$ keeps $p_2$ on the side of the right opening, whereas the local cycle $\widetilde A_1$ has $p_1$ on that side. The small loops are positively oriented in $z=1/w$ (clockwise in this view), giving $[A_1]-[\widetilde A_1]=[\gamma_1]-[\gamma_2]$.}
\label{fig:electric-puncture-cycles}
\end{figure}

Let $\widetilde A_1$ denote the cycle around the waist of the first tube in figure~\ref{fig:electric-puncture-cycles}. At weak coupling, $A_1$ and $\widetilde A_1$ coincide. Following the exchange, $A_1$ keeps $p_2$ on the side of the right opening, whereas $\widetilde A_1$ has $p_1$ on that side.

Let $\gamma_1$ and $\gamma_2$ be small positively oriented loops around $p_1$ and $p_2$ in the local coordinate $z=1/w$. To compare the two cycles, deform each towards the right opening. Both give the same contribution from $C_1$. The remaining loop around the puncture is counterclockwise in $w$ and hence clockwise in $z$. For $m_0+S<0$, these loops contribute $-[\gamma_2]$ to $[A_1]$ and $-[\gamma_1]$ to $[\widetilde A_1]$. Thus, on the punctured SW curve, we have
\begin{align}
 [A_1]-[\widetilde A_1]
 &=\begin{cases}
 0,&m_0+S>0,\\
 [\gamma_1]-[\gamma_2],&m_0+S<0 .
 \end{cases}
 \label{eq:cycle-puncture-difference}
\end{align}
Applying the same computation as in \eqref{eq:electric-circle-difference} to $\widetilde A_1$, with the puncture corresponding to the rightmost external 5-brane, gives $\phi_1-\phi_0=\tilde a_1$ in the tropical limit. The shift $a_1-\tilde a_1=\phi_0$ thus corresponds to the separation of the two external 5-branes when their ordering is reversed.

The same argument applies to the two punctures above $w=0$ in \eqref{eq:cycle-lower-punctures}. Since no branch point can cross $|w|=R_{N-1}$, their exchange involves only the tube associated with $A_N$. The opposite sign of the shift $a_N-\tilde a_N=-\phi_N$ follows from the relative sign of the two contributions in \eqref{eq:electric-circle-difference}.

\bibliographystyle{JHEP}
\bibliography{ref}

@article{Seiberg:1996bd,
    author = "Seiberg, Nathan",
    title = "{Five-dimensional SUSY field theories, nontrivial fixed points and string dynamics}",
    eprint = "hep-th/9608111",
    archivePrefix = "arXiv",
    reportNumber = "RU-96-69",
    doi = "10.1016/S0370-2693(96)01215-4",
    journal = "Phys. Lett. B",
    volume = "388",
    pages = "753--760",
    year = "1996"
}

@article{Intriligator:1997pq,
    author = "Intriligator, Kenneth A. and Morrison, David R. and Seiberg, Nathan",
    title = "{Five-dimensional supersymmetric gauge theories and degenerations of Calabi-Yau spaces}",
    eprint = "hep-th/9702198",
    archivePrefix = "arXiv",
    reportNumber = "RU-96-99, IASSNS-HEP-96-112",
    doi = "10.1016/S0550-3213(97)00279-4",
    journal = "Nucl. Phys. B",
    volume = "497",
    pages = "56--100",
    year = "1997"
}

@article{Closset:2018bjz,
    author = "Closset, Cyril and Del Zotto, Michele and Saxena, Vivek",
    title = "{Five-dimensional SCFTs and gauge theory phases: an M-theory/type IIA perspective}",
    eprint = "1812.10451",
    archivePrefix = "arXiv",
    primaryClass = "hep-th",
    reportNumber = "YITP-SB-18-41",
    doi = "10.21468/SciPostPhys.6.5.052",
    journal = "SciPost Phys.",
    volume = "6",
    number = "5",
    pages = "052",
    year = "2019"
}

@article{Hayashi:2019jvx,
    author = "Hayashi, Hirotaka and Kim, Sung-Soo and Lee, Kimyeong and Yagi, Futoshi",
    title = "{Complete prepotential for 5d $ \mathcal{N} $ = 1 superconformal field theories}",
    eprint = "1912.10301",
    archivePrefix = "arXiv",
    primaryClass = "hep-th",
    reportNumber = "KIAS-1962",
    doi = "10.1007/JHEP02(2020)074",
    journal = "JHEP",
    volume = "02",
    pages = "074",
    year = "2020"
}

@article{Mignosa:2023bbt,
    author = "Mignosa, Francesco",
    title = "{Complete prepotentials of 5d higher rank theories}",
    eprint = "2309.11426",
    archivePrefix = "arXiv",
    primaryClass = "hep-th",
    doi = "10.1007/JHEP04(2024)148",
    journal = "JHEP",
    volume = "04",
    pages = "148",
    year = "2024"
}

@article{Aharony:1997ju,
    author = "Aharony, Ofer and Hanany, Amihay",
    title = "{Branes, superpotentials and superconformal fixed points}",
    eprint = "hep-th/9704170",
    archivePrefix = "arXiv",
    reportNumber = "RU-97-25, IASSNS-HEP-97-38",
    doi = "10.1016/S0550-3213(97)00472-0",
    journal = "Nucl. Phys. B",
    volume = "504",
    pages = "239--271",
    year = "1997"
}

@article{Aharony:1997bh,
    author = "Aharony, Ofer and Hanany, Amihay and Kol, Barak",
    title = "{Webs of (p,q) five-branes, five-dimensional field theories and grid diagrams}",
    eprint = "hep-th/9710116",
    archivePrefix = "arXiv",
    reportNumber = "IASSNS-HEP-97-113, RU-97-81, SU-ITP-97-40",
    doi = "10.1088/1126-6708/1998/01/002",
    journal = "JHEP",
    volume = "01",
    pages = "002",
    year = "1998"
}

@article{Leung:1997tw,
    author = "Leung, Naichung Conan and Vafa, Cumrun",
    title = "{Branes and toric geometry}",
    eprint = "hep-th/9711013",
    archivePrefix = "arXiv",
    reportNumber = "HUTP-97-A090",
    doi = "10.4310/ATMP.1998.v2.n1.a4",
    journal = "Adv. Theor. Math. Phys.",
    volume = "2",
    pages = "91--118",
    year = "1998"
}

@article{Jefferson:2017ahm,
    author = "Jefferson, Patrick and Kim, Hee-Cheol and Vafa, Cumrun and Zafrir, Gabi",
    title = "{Towards classification of 5d SCFTs: Single gauge node}",
    eprint = "1705.05836",
    archivePrefix = "arXiv",
    primaryClass = "hep-th",
    doi = "10.21468/SciPostPhys.14.5.122",
    journal = "SciPost Phys.",
    volume = "14",
    number = "5",
    pages = "122",
    year = "2023"
}

@article{Kol:1997fv,
    author = "Kol, Barak",
    title = "{5-D field theories and M theory}",
    eprint = "hep-th/9705031",
    archivePrefix = "arXiv",
    reportNumber = "SU-ITP-97-22",
    doi = "10.1088/1126-6708/1999/11/026",
    journal = "JHEP",
    volume = "11",
    pages = "026",
    year = "1999"
}

@article{Maeda:2006we,
    author = "Maeda, Takashi and Nakatsu, Toshio",
    title = "{Amoebas and instantons}",
    eprint = "hep-th/0601233",
    archivePrefix = "arXiv",
    reportNumber = "OU-HET-554",
    doi = "10.1142/S0217751X07034970",
    journal = "Int. J. Mod. Phys. A",
    volume = "22",
    pages = "937--984",
    year = "2007"
}

@article{Hayashi:2017btw,
    author = "Hayashi, Hirotaka and Kim, Sung-Soo and Lee, Kimyeong and Yagi, Futoshi",
    title = "{Discrete theta angle from an O5-plane}",
    eprint = "1707.07181",
    archivePrefix = "arXiv",
    primaryClass = "hep-th",
    reportNumber = "KIAS-P17052",
    doi = "10.1007/JHEP11(2017)041",
    journal = "JHEP",
    volume = "11",
    pages = "041",
    year = "2017"
}

@article{Brandhuber:1997ua,
    author = "Brandhuber, A. and Itzhaki, N. and Sonnenschein, J. and Theisen, S. and Yankielowicz, S.",
    title = "{On the M theory approach to (compactified) 5-D field theories}",
    eprint = "hep-th/9709010",
    archivePrefix = "arXiv",
    reportNumber = "TAUP-2449-97, LMU-TPW-97-22",
    doi = "10.1016/S0370-2693(97)01249-5",
    journal = "Phys. Lett. B",
    volume = "415",
    pages = "127--134",
    year = "1997"
}

@article{Kim:2012gu,
    author = "Kim, Hee-Cheol and Kim, Sung-Soo and Lee, Kimyeong",
    title = "{5-dim Superconformal Index with Enhanced En Global Symmetry}",
    eprint = "1206.6781",
    archivePrefix = "arXiv",
    primaryClass = "hep-th",
    reportNumber = "KIAS-P12033",
    doi = "10.1007/JHEP10(2012)142",
    journal = "JHEP",
    volume = "10",
    pages = "142",
    year = "2012"
}

@article{Tachikawa:2015mha,
    author = "Tachikawa, Yuji",
    title = "{Instanton operators and symmetry enhancement in 5d supersymmetric gauge theories}",
    eprint = "1501.01031",
    archivePrefix = "arXiv",
    primaryClass = "hep-th",
    reportNumber = "IPMU-15-0002, UT-15-01",
    doi = "10.1093/ptep/ptv040",
    journal = "PTEP",
    volume = "2015",
    number = "4",
    pages = "043B06",
    year = "2015"
}

@article{Yonekura:2015ksa,
    author = "Yonekura, Kazuya",
    title = "{Instanton operators and symmetry enhancement in 5d supersymmetric quiver gauge theories}",
    eprint = "1505.04743",
    archivePrefix = "arXiv",
    primaryClass = "hep-th",
    doi = "10.1007/JHEP07(2015)167",
    journal = "JHEP",
    volume = "07",
    pages = "167",
    year = "2015"
}

@article{Bergman:2013aca,
    author = "Bergman, Oren and Rodr{\'\i}guez-G{\'o}mez, Diego and Zafrir, Gabi",
    title = "{5-Brane Webs, Symmetry Enhancement, and Duality in 5d Supersymmetric Gauge Theory}",
    eprint = "1311.4199",
    archivePrefix = "arXiv",
    primaryClass = "hep-th",
    doi = "10.1007/JHEP03(2014)112",
    journal = "JHEP",
    volume = "03",
    pages = "112",
    year = "2014"
}

@article{Zafrir:2014ywa,
    author = "Zafrir, Gabi",
    title = "{Duality and enhancement of symmetry in 5d gauge theories}",
    eprint = "1408.4040",
    archivePrefix = "arXiv",
    primaryClass = "hep-th",
    doi = "10.1007/JHEP12(2014)116",
    journal = "JHEP",
    volume = "12",
    pages = "116",
    year = "2014"
}

@article{Mitev:2014jza,
    author = "Mitev, Vladimir and Pomoni, Elli and Taki, Masato and Yagi, Futoshi",
    title = "{Fiber-Base Duality and Global Symmetry Enhancement}",
    eprint = "1411.2450",
    archivePrefix = "arXiv",
    primaryClass = "hep-th",
    reportNumber = "DESY-14-212, HU-Mathematik-2014-32, HU-EP-14-48, KIAS-P14066",
    doi = "10.1007/JHEP04(2015)052",
    journal = "JHEP",
    volume = "04",
    pages = "052",
    year = "2015"
}

@article{Bhardwaj:2019ngx,
    author = "Bhardwaj, Lakshya",
    title = "{Dualities of 5d gauge theories from S-duality}",
    eprint = "1909.05250",
    archivePrefix = "arXiv",
    primaryClass = "hep-th",
    doi = "10.1007/JHEP07(2020)012",
    journal = "JHEP",
    volume = "07",
    pages = "012",
    year = "2020"
}

@article{Bao:2011rc,
    author = "Bao, Ling and Pomoni, Elli and Taki, Masato and Yagi, Futoshi",
    title = "{M5-Branes, Toric Diagrams and Gauge Theory Duality}",
    eprint = "1112.5228",
    archivePrefix = "arXiv",
    primaryClass = "hep-th",
    doi = "10.1007/JHEP04(2012)105",
    journal = "JHEP",
    volume = "04",
    pages = "105",
    year = "2012"
}

@article{Bergman:2014kza,
    author = "Bergman, Oren and Zafrir, Gabi",
    title = "{Lifting 4d dualities to 5d}",
    eprint = "1410.2806",
    archivePrefix = "arXiv",
    primaryClass = "hep-th",
    doi = "10.1007/JHEP04(2015)141",
    journal = "JHEP",
    volume = "04",
    pages = "141",
    year = "2015"
}

@article{Katz:1997eq,
    author = "Katz, S. and Mayr, P. and Vafa, C.",
    title = "{Mirror symmetry and exact solution of 4-D N=2 gauge theories: 1.}",
    eprint = "hep-th/9706110",
    archivePrefix = "arXiv",
    reportNumber = "HUTP-97-A025, OSU-M-97-5, IASSNS-HEP-97-65",
    doi = "10.4310/ATMP.1997.v1.n1.a2",
    journal = "Adv. Theor. Math. Phys.",
    volume = "1",
    pages = "53--114",
    year = "1998"
}

@book{GKZ,
    author = "Gelfand, I. and Kapranov, M. and Zelevinsky, A.",
    title = "{Discriminants, Resultants and Multidimensional Determinants}",
    publisher = {Birkh\"auser},
    address = "Boston",
    year = "1994"
}

@article{Mirebeau,
    author = "Mirebeau, J.-M.",
    title = "{Adaptive, anisotropic and hierarchical cones of discrete convex functions}",
    doi = "10.1007/s00211-015-0732-7",
    eprint = "1402.1561",
    archivePrefix = "arXiv",
    journal = "Numerische Mathematik",
    volume = "132",
    pages = "807--853",
    year = "2016"
}

@article{Witten:1997sc,
    author = "Witten, Edward",
    title = "{Solutions of four-dimensional field theories via M-theory}",
    eprint = "hep-th/9703166",
    archivePrefix = "arXiv",
    reportNumber = "IASSNS-HEP-97-19",
    doi = "10.1016/S0550-3213(97)00416-1",
    journal = "Nucl. Phys. B",
    volume = "500",
    pages = "3--42",
    year = "1997"
}

@article{Arias-Tamargo:2024fjt,
    author = "Arias-Tamargo, Guillermo and Franco, Sebasti{\'a}n and Rodr{\'\i}guez-G{\'o}mez, Diego",
    title = "{The geometry of GTPs and 5d SCFTs}",
    eprint = "2403.09776",
    archivePrefix = "arXiv",
    primaryClass = "hep-th",
    doi = "10.1007/JHEP07(2024)159",
    journal = "JHEP",
    volume = "07",
    pages = "159",
    year = "2024"
}

@article{Feng:2005gw,
    author = "Feng, Bo and He, Yang-Hui and Kennaway, Kristian D. and Vafa, Cumrun",
    title = "{Dimer models from mirror symmetry and quivering amoebae}",
    eprint = "hep-th/0511287",
    archivePrefix = "arXiv",
    reportNumber = "HUTP-05-A0049",
    doi = "10.4310/ATMP.2008.v12.n3.a2",
    journal = "Adv. Theor. Math. Phys.",
    volume = "12",
    number = "3",
    pages = "489--545",
    year = "2008"
}

@article{DeWolfe:1999hj,
    author = "DeWolfe, Oliver and Hanany, Amihay and Iqbal, Amer and Katz, Emanuel",
    title = "{Five-branes, seven-branes and five-dimensional E(n) field theories}",
    eprint = "hep-th/9902179",
    archivePrefix = "arXiv",
    reportNumber = "MIT-CTP-2831",
    doi = "10.1088/1126-6708/1999/03/006",
    journal = "JHEP",
    volume = "03",
    pages = "006",
    year = "1999"
}

@article{Gaiotto:2015una,
    author = "Gaiotto, Davide and Kim, Hee-Cheol",
    title = "{Duality walls and defects in 5d $ \mathcal{N}=1 $ theories}",
    eprint = "1506.03871",
    archivePrefix = "arXiv",
    primaryClass = "hep-th",
    doi = "10.1007/JHEP01(2017)019",
    journal = "JHEP",
    volume = "01",
    pages = "019",
    year = "2017"
}

@article{Carlier:2001,
    author  = "Carlier, Guillaume and Lachand-Robert, Thomas and Maury, Bertrand",
    title   = "{A numerical approach to variational problems subject to convexity constraint}",
    journal = "Numerische Mathematik",
    volume  = "88",
    number  = "2",
    pages   = "299--318",
    year    = "2001",
    doi     = "10.1007/s002110000235"
}

@article{Grigg:2007,
    author = "Grigg, Nathan and Manwaring, Nathan",
    title = "{An Elementary Proof of the Fundamental Theorem of Tropical Algebra}",
    year = "2007",
    eprint = "0707.2591",
    archivePrefix = "arXiv",
}

@article{Hanany:1996ie,
  author = {Hanany, Amihay and Witten, Edward},
  title = {{Type IIB superstrings, BPS monopoles, and three-dimensional gauge dynamics}},
  doi = {10.1016/S0550-3213(97)00157-0},
  eprint = {hep-th/9611230},
  archivePrefix = {arXiv},
  journal = {Nucl. Phys. B},
  volume = {492},
  pages = {152--190},
  year = {1997}
}

@misc{Mikhalkin:2004amoebas,
  author = {Mikhalkin, Grigory},
  title = {{Amoebas of algebraic varieties and tropical geometry}},
  eprint = {math/0403015},
  archivePrefix = {arXiv},
  year = {2004}
}

@article{Gadde:2013wq,
    author = "Gadde, Abhijit and Gukov, Sergei and Putrov, Pavel",
    title = "{Walls, Lines, and Spectral Dualities in 3d Gauge Theories}",
    eprint = "1302.0015",
    archivePrefix = "arXiv",
    primaryClass = "hep-th",
    reportNumber = "CALT-68-2905",
    doi = "10.1007/JHEP05(2014)047",
    journal = "JHEP",
    volume = "05",
    pages = "047",
    year = "2014"
}

@article{Jia:2021ikh,
    author = "Jia, Qiang and Yi, Piljin",
    title = "{Aspects of 5d Seiberg-Witten theories on $\mathbb{S}^1$}",
    eprint = "2111.09448",
    archivePrefix = "arXiv",
    primaryClass = "hep-th",
    reportNumber = "KIAS-P21044",
    doi = "10.1007/JHEP02(2022)125",
    journal = "JHEP",
    volume = "02",
    pages = "125",
    year = "2022"
}

@article{Arguz:2026qno,
    author = {Arg{\"u}z, H{\"u}lya and Bourget, Antoine and Bousseau, Pierrick and Grimminger, Julius F. and Schafer-Nameki, Sakura},
    title = "{5d SCFTs and Intersection Theory of Generalized Toric Threefolds}",
    eprint = "2611.00366",
    archivePrefix = "arXiv",
    primaryClass = "hep-th",
    month = "10",
    year = "2026"
}

\end{document}